\documentclass[a4paper,11pt]{article}
\pdfoutput=1
\usepackage{jheppub}
\usepackage{xcolor}
\colorlet{mdtRed}{red!50!black}

\hypersetup{colorlinks=true,
linkcolor=gray,
urlcolor=mdtRed
}
\usepackage[utf8]{inputenc}

\usepackage{fancybox}
\usepackage{float}
\usepackage{amsfonts}
\usepackage{amsmath}
\usepackage{amsbsy}
\usepackage{graphicx}
\usepackage{amssymb}
\usepackage{amsthm}
\usepackage{bm}
\usepackage{comment}
\usepackage{epsfig}
\usepackage{latexsym}
\usepackage{pdflscape}
\usepackage{color}
\usepackage{mathrsfs}

\usepackage{slashed}
\usepackage{tikz}
\usetikzlibrary{arrows.meta,decorations.markings}

\tikzset{
  mid arrow/.style={
    postaction={
      decorate,
      decoration={
        markings,
        mark=at position 0.5 with {\arrow{Stealth[length=6pt,width=6pt]}}
      }
    }
  }
}

\usepackage{cancel}
\usepackage{xcolor}
\usepackage{braket}
\usepackage{empheq}
\usepackage{graphicx} 
\usepackage{braket}
\usepackage{tikz}
\usepackage{tikz-3dplot}
\tdplotsetmaincoords{20}{110}
\usetikzlibrary{decorations.pathreplacing,calc}
\usetikzlibrary{decorations.pathmorphing}
\usepackage{silence}
\usepackage{subcaption}
\usepackage{setspace}

\definecolor{blue5}{rgb}{0, 0, 0.66666}
\definecolor{red4}{rgb}{0.8, 0, 0}
\definecolor{green4}{rgb}{0, 0.5, 0}
\definecolor{navyblue}{rgb}{0, 0.2745, 0.67843}
\definecolor{cornflowerblue}{rgb}{0.388235, 0.6941176, 0.898039}
\usetikzlibrary{decorations.text,decorations.pathmorphing}

\makeatletter
\def\@fpheader{\relax}
\makeatother

\usepackage{orcidlink}

\newcommand{\beq}{\begin{eqnarray}}
\newcommand{\eeq}{\end{eqnarray}}
\newcommand{\bea}{\begin{eqnarray}}
\newcommand{\eea}{\end{eqnarray}}
\newcommand{\be}{\begin{equation}}
\newcommand{\ee}{\end{equation}}
\newcommand{\bq}{\begin{equation}}
\newcommand{\eq}{\end{equation}}

\def\t{\tau}

\def\6{\partial}

\def\rd{\rm d}

\def\6{\partial}

\def\t{\tau}

\title{Cosmological correlators from Euclidean wormholes}

\author[a]{Panos Betzios\orcidlink{0000-0002-5350-9404},}
\author[b]{Paul Ghiringhelli\orcidlink{0009-0003-3991-3149},}
\author[c]{Ioannis D.~Gialamas\orcidlink{0000-0002-2957-5276},}
\author[b]{Olga Papadoulaki\orcidlink{0000-0001-5302-2930}}
\affiliation[a]{\href{https://www.ugent.be/we/physics-astronomy/en}{Department of Physics and Astronomy},
Ghent University, \\ Krijgslaan, 281-S9, 9000 Gent, Belgium}
\affiliation[b]{\href{https://www.cpht.polytechnique.fr/?q=en}{CPHT, CNRS, École polytechnique, Institut Polytechnique de Paris},  91120 Palaiseau, France}
\affiliation[c]{\href{https://kbfi.ee/high-energy-and-computational-physics/?lang=en}{Laboratory of High Energy and Computational Physics}, National Institute of Chemical Physics and Biophysics, 
R{\"a}vala pst.~10, Tallinn, 10143, Estonia}
 
\emailAdd{panos.betzios@ugent.be}
\emailAdd{paul.ghiringhelli@polytechnique.edu}
\emailAdd{ioannis.gialamas@kbfi.ee}
\emailAdd{olga.papadoulaki@polytechnique.edu}

\abstract{We study cosmological correlation functions in the ``wineglass'' wormhole proposal for the birth of the universe, in which the smooth Euclidean cap of the no-boundary geometry is replaced by a Euclidean half-wormhole that opens up into an asymptotically Euclidean anti-de Sitter (EAdS) region. Focusing on a massless probe scalar on an analytic wineglass background, we determine the quantum state prepared by the Euclidean geometry and find a positive definite late-time power spectrum, which we compare with that of the no-boundary proposal. Positivity guarantees the stability of the background under these perturbations. Using WKB matching along the complex contour, we show that short wavelength modes approach the Euclidean/Bunch--Davies vacuum, while departures are confined to the lowest harmonics. For the homogeneous mode, the EAdS normalizability condition breaks the shift symmetry of the massless field and selects a unique zero mode of positive and finite norm. This yields an $O(4)$-invariant Fock space and cures the infrared problem that the massless field faces in de Sitter space.}

\keywords{Euclidean wormholes, Inflation, Cosmological correlators, Quantum cosmology}

\begin{document}
\maketitle

\section{Introduction}
\label{sec:in}

Cosmic inflation, a brief epoch of accelerated expansion preceding the hot Big Bang~\cite{Guth:1980zm,Linde:1981mu,Albrecht:1982wi,Starobinsky:1980te}, is the leading framework for understanding the initial conditions of our universe. Besides explaining why the observable universe is so large, so flat and so homogeneous, it provides a compelling mechanism for the origin of cosmic structure. Quantum fluctuations of the fields present during inflation are stretched by the expansion to astronomical sizes, where they freeze and later seed the temperature anisotropies of the cosmic microwave background (CMB) and the large-scale distribution of galaxies~\cite{Mukhanov:1981xt,MUKHANOV1992203,baumann2012tasilecturesinflation}. The resulting prediction, a nearly scale-invariant and nearly Gaussian spectrum of primordial perturbations, is in excellent agreement with observations~\cite{Planck:2018jri}.

These predictions rest on an assumption that is easy to overlook: one has to specify the quantum state in which the fluctuations begin. The standard choice is the Bunch--Davies vacuum~\cite{Bunch:1978yq}. It is singled out by demanding that fluctuations whose wavelength is much shorter than the Hubble radius, the length scale set by the expansion rate, behave as in the ordinary vacuum of flat spacetime. For most of the scales that we observe this is a mild assumption, because inflation stretches any pre-existing structure far beyond our horizon. The exception is the longest wavelengths. The largest observable scales left the Hubble radius first, close to the onset of inflation. If inflation did not last much longer than the minimum needed to explain the size and flatness of the universe, these scales may still carry an imprint of whatever preceded it. It is intriguing in this respect that the CMB displays a number of mild anomalies on the largest angular scales, such as a low quadrupole and a lack of correlations at large angular separations~\cite{Copi:2010na,Schwarz:2015cma,Planck:2019evm}. Their statistical significance is limited by cosmic variance, since only a handful of independent modes fit on the largest scales of the sky. Nevertheless, they motivate models in which curvature/pre-inflationary physics modifies the longest wavelengths~\cite{Thavanesan:2020lov,Handley:2019anl,Chen:2017aes,Chen:2019mbu,Lavrelashvili:2026nib}.

Quantum cosmology aims to address the question of the initial state from first principles, by treating the universe itself as a quantum system described by a wavefunction~\cite{Hartle:1983ai,Vilenkin:1982de,Vilenkin:1983xq,Halliwell:1989myn}. In the semiclassical approximation this wavefunction is computed from saddle points of the gravitational path integral. These saddles are generally complex: part of the geometry is Euclidean, meaning that it evolves in imaginary time, and part of it is Lorentzian, describing an ordinary expanding universe. The best-known example is the Hartle-Hawking proposal~\cite{Hartle:1983ai,Lehners:2023yrj,Maldacena:2024uhs}. In this proposal the universe is rounded off in the past by half of a four-sphere, which closes off smoothly at the south pole and is glued along its equator to an expanding de Sitter, i.e.\ inflationary, universe (Fig.~\ref{fig:no-boundary-contour}). An attractive feature of this picture is that it fixes not only the classical background but also the state of the fluctuations on top of it: demanding that the fluctuations be regular at the south pole selects precisely the Bunch--Davies state~\cite{Halliwell:1984eu}, which for this reason is also called the Euclidean vacuum. Nevertheless, the no-boundary complex saddles face well-known questions, concerning the choice of integration contour and the relative weights they assign to different universes~\cite{Halliwell:1988ik,Feldbrugge:2017kzv,Feldbrugge:2017fcc,DiazDorronsoro:2017hti,Vilenkin:2018dch,Lehners:2023yrj}. In particular, in its simplest implementations, the Hartle-Hawking proposal tends to favour universes with the smallest number of e-folds~\cite{Maldacena:2024uhs}. Another issue emphasized recently concerns a new definition of normalized probabilities computed in the Hartle-Hawking proposal, which are all exponentially close to one~\cite{Abdalla:2026mxn}.

A different possibility is suggested by Euclidean wormholes: imaginary-time geometries in which two large regions are connected through a narrow throat, held open for instance by axion flux or by gauge fields~\cite{Giddings:1987cg,Maldacena:2004rf,Betzios:2017krj,Hertog:2017owm,Hebecker:2018ofv,Betzios:2019rds}. A special class of such solutions, which we refer to as ``wineglass'' wormholes~\cite{Lavrelashvili:1988un,Rubakov:1988wx,Betzios:2024oli}, has a scale factor that starts out large in an asymptotic region (the base of the glass), shrinks to a minimum at the throat (the stem) and then grows again to a local maximum (the rim of the cup). Cutting the geometry at the rim and continuing it to real time yields an expanding universe, just as the equator of the no-boundary hemisphere does. In ~\cite{Betzios:2024oli,Betzios:2024zhf,Betzios:2026rbv}, it was proposed that our universe was born in this way, from an asymptotically Euclidean anti-de Sitter (EAdS) region (Fig~\ref{fig:wormholes}); see also~\cite{Lan:2024gnv,Lavrelashvili:2026zsw,Lavrelashvili:2026jcw} for related work and~\cite{Betzios:2026fgf} for a non-technical overview. In this ``wineglass'' proposal the smooth south pole of the no-boundary geometry is replaced by a throat that opens up into a EAdS region, and the boundary conditions are imposed at the conformal boundary of EAdS (hinting towards a potential holographic description of cosmology). The resulting wavefunction can favour a long inflationary phase~\cite{Betzios:2024oli}. If the universe began in this way, which quantum state do the cosmological fluctuations inherit? Compared with the no-boundary proposal, the wineglass changes two ingredients:
\begin{enumerate}
\item The condition that selects the state is no longer regularity at a smooth point, but \emph{normalizability} at the EAdS boundary: fluctuations must decay towards the boundary, so that the path integral is well defined. In holographic language, no sources are switched on\footnote{We impose Dirichlet boundary conditions for the probe scalar field.}.
\item The Lorentzian universe that emerges is not exactly de Sitter at early times. The gauge fields that hold the throat open also carry radiation energy right after the universe nucleates, although this contribution dilutes quickly and the geometry approaches de Sitter space exponentially fast.
\end{enumerate}
It is not obvious \emph{a priori} whether these differences leave any trace in the late-time correlation functions probed by cosmological observations and, if they do, on which scales.

In this paper we address this question in the simplest setting: a free massless scalar field propagating on a fixed analytic half-wineglass solution of~\cite{Betzios:2026rbv}. Such a probe captures the essential physics of light fields during inflation. Our main results are the following.
\begin{itemize}
\item \emph{A common framework.} For any complex saddle that approaches de Sitter space at late times, the late-time wavefunction of a free field, and hence its power spectrum, is determined by a single complex connection coefficient $\Gamma_n$ for each harmonic~\eqref{eq:formulapowerspectrum}. This coefficient encodes how the Euclidean preparation of the state is transmitted through the analytic continuation into the Lorentzian universe.

\item \emph{Universality at short wavelengths and small deviations at long wavelengths.} By matching approximate (WKB) solutions across the Euclidean and Lorentzian regions of the complexified geometry, we show that modes whose wavelength is short compared with the curvature scales of the background approach the Bunch--Davies state, independently of the detailed shape of the wormhole. In this sense, evolution in imaginary time acts as a filter projecting UV modes onto the ground state. Departures from the Bunch--Davies spectrum are confined to the lowest harmonics, whose wavelengths are comparable to the size of the universe at nucleation (see also~\cite{Lavrelashvili:2026nib}).

\item \emph{The homogeneous mode.} A massless scalar field in de Sitter space has a notorious infrared problem~\cite{Tolley:2001gg,Gazeau:1999mi, Allen:1985ux,Kirsten:1993ug,Folacci:1992xc,Allen:1987tz}. Its action is invariant under constant shifts of the field, there is no de Sitter-invariant Fock vacuum~\cite{Allen:1985ux,Allen:1987tz}, and the no-boundary wavefunction is not normalizable along the homogeneous direction. In the ``wineglass" geometry the EAdS normalizability condition is not invariant under constant shifts, and it selects a unique homogeneous mode of positive norm. Its late-time variance is finite~\eqref{eq:P1_main}, and the resulting one-particle Hilbert space is positive definite and invariant under the $O(4)$ symmetry of the background. The wormhole thus realizes dynamically an analogue of the $O(4)$-invariant construction of~\cite{Allen:1987tz}, with the throat acting as a physical infrared regulator.
\end{itemize}

Our analysis is complementary to the recent work~\cite{Lavrelashvili:2026nib}, which studied probe massless scalar fluctuations on numerically constructed ``wineglass" wormholes supported by axionic or magnetic charges, and reported deviations from Bunch--Davies that scale as $1/n^2$ at the surface where the universe nucleates. We discuss the relation between the two analyses in Appendix~\ref{app:thorough_comparison}. Moreover, we also explain in Section~\ref{subsec:wineglass_perturbations} why the normalizable state prepared by EAdS ``wineglass" wormholes is not a non-trivial de Sitter $\alpha$-vacuum,  contrary to what was suggested for a different class of Euclidean wormholes in~\cite{Chen:2024ckx}.

\paragraph{Outline} The paper is organized as follows. Section~\ref{sec:Background} reviews the no-boundary saddles and the analytic wineglass background used in our analysis. In Section~\ref{sec:cosmological_perturbations}, we develop the perturbation formalism and compute the spectrum in the ``wineglass" geometry, using the no-boundary result as a benchmark and treating the homogeneous mode separately. We discuss the implications of our findings and possible extensions in Section~\ref{sec:discussion}.

The appendices provide supporting material. Appendix~\ref{app:thorough_comparison} provides a detailed comparison with the results of~\cite{Lavrelashvili:2026nib}, while Appendix~\ref{appendix:hom} revisits the infrared problem of a massless scalar in an asymptotically de Sitter universe. Our conventions for harmonics on $S^3$, the WKB matching and the numerical implementation are presented in Appendices~\ref{harmonics}, \ref{sec:WKB} and~\ref{app:numerics}, respectively. Finally, Appendix~\ref{app:WDW} reviews the minisuperspace Wheeler--DeWitt wavefunction.

\section{Review of the two backgrounds}\label{sec:Background}

\subsection{No-boundary instantons}\label{subsec:instantons}

In this subsection, we briefly review the construction of no-boundary instantons. Our discussion follows ~\cite{Lehners:2023yrj,Maldacena:2024uhs,Janssen:2020pii}, where further details can be found. We consider Einstein gravity minimally coupled to a scalar field,
\begin{equation}
    \mathcal{S}_E = \int \mathrm{d}^4 x \sqrt{g_E} \left(-\frac{\mathcal{R}}{2\kappa}+\frac{1}{2}\left(\partial_\mu\phi\right)^2 +V(\phi)\right)+\mathcal{S}_{\rm GHY}\,,
\end{equation}
where $\mathcal{R}$ denotes the scalar curvature, $V(\phi)$ is the scalar field potential, and $\kappa=1/M_{\rm Pl}^2$. $\mathcal{S}_{\rm GHY}$ is the Gibbons-Hawking-York boundary term which has been added to render the variational problem well defined. 

A no-boundary instanton is a regular, generally complex solution of the Einstein's equations which lives on a manifold with a single boundary. To make the problem tractable, we restrict to homogeneous and isotropic configurations,
\begin{equation}
    \mathrm{d}s^2 = \mathrm{d}\tau^2 + a^2(\tau) \rd\Omega_3^2\,,\quad \phi =\phi(\tau)\,.
\end{equation}
The corresponding equations of motion read
\begin{subequations}
\begin{align}
\tilde{\phi}''+3\frac{a'\tilde{\phi}'}{a}-\frac{{\rm d}\tilde{V}(\tilde{\phi})}{{\rm d} \tilde{\phi}} &= 0\,,
\\
\frac{2a''}{a}+\frac{a'^2}{a^2}-\frac{1}{a^2}  + 3 \left(\tilde{V}(\tilde{\phi})+\frac{\tilde{\phi}'^2}{2} \right) & =0  \,, 
\\
\frac{a'^2}{a^2} -\frac{1}{a^2}  + \left(\tilde{V}(\tilde{\phi})-\frac{\tilde{\phi}'^2}{2} \right) & =0 \,. 
\label{eq:eoms0}
\end{align}
\end{subequations}
Here primes denote derivatives with respect to Euclidean time $\tau$, and we have introduced the rescaled quantities
$\tilde{V}=\kappa V/3$ and $\tilde{\phi}=\sqrt{\kappa/3}\,\phi$. We specialize to the exact de Sitter limit of the slow-roll solution, for which the scalar is frozen at a constant value $\phi_\star$ satisfying
$\tilde{V}(\tilde{\phi}_\star)=H^2$. 
The no-boundary saddle then closes off smoothly at the south pole, which we place at $\tau_i=-\pi/(2H)$. The only boundary of the saddle is the final three-sphere, of radius $b$, on which the wavefunction is evaluated. We denote its location by $\tau_f$. The boundary conditions are therefore
\begin{equation}
    a(\tau = -\pi/2H) =0\,,\quad a(\tau_f) =b >0 \,.
\label{eq:no-boundaryBCs}
\end{equation}
Regularity at the south pole additionally requires
$a'(-\pi/2H)=1$ and $\phi'(-\pi/2H)=0$, the latter being automatically satisfied in the exact de Sitter limit. The solution is simply
\begin{equation}
    a_{\rm NB}(\tau)=\frac{1}{H}\cos(H\tau)\,.
\end{equation}
For $bH>1$, the final point $\tau_f$ is necessarily complex. Since
$\cos(H\tau_f)=bH$, there are two branches, modulo the periodicity of the cosine ($2\pi/H$) ,
\begin{equation}
    \sin(H\tau_f)
    =\eta\,i\sqrt{(bH)^2-1}\,,
    \qquad \eta=\pm1\,.
\end{equation}
These two branches correspond to complex-conjugate solutions with the same prescribed final scale factor. Evaluating the Euclidean on-shell action gives
\begin{equation}
    \mathcal{S}_E(\tau_f)
    =-\frac{4\pi^2}{\kappa H^2}
    \left[
        1-\sin(H\tau_f)\left((bH)^2-1\right)
    \right]  \,.
\end{equation}
\begin{figure}[t]
\centering

\begin{subfigure}[c]{0.42\textwidth}
\centering

\begin{tikzpicture}[
    scale=0.68,
    baseline=(current bounding box.center),
    mid arrow/.style={
        postaction={
            decorate,
            decoration={
                markings,
                mark=at position 0.5 with
                {\arrow{Stealth[length=6pt,width=6pt]}}
            }
        }
    }
]

\pgfdeclareradialshading{inflationellipse}{\pgfpoint{0cm}{0cm}}{
  color(0cm)=(red4!80);
  color(0.6cm)=(orange!40);
  color(0.9cm)=(yellow!10)
}

\draw[->] (-3.1,0) -- (3.5,0)
node[right] {$\Re\,(t)$};

\draw[->] (0,-3.2) -- (0,3.2)
node[above] {$\Im\,(t)$};

\draw[
    thick,
    cornflowerblue,
    postaction={
        decorate,
        decoration={
            markings,
            mark=at position 0.55 with
            {\arrow{Stealth[length=6pt,width=6pt]}}
        }
    }
]
(0,2.6) -- (0,0);

\draw[
    thick,
    cornflowerblue,
    dashed,
    postaction={
        decorate,
        decoration={
            markings,
            mark=at position 0.55 with
            {\arrow{Stealth[length=6pt,width=6pt]}}
        }
    }
]
(0,-2.6) -- (0,0);

\draw[
    thick,
    red4,
    mid arrow
]
(0,0) -- (2.8,0);

\fill[cornflowerblue] (0,2.6) circle (2.2pt);
\fill[cornflowerblue] (0,-2.6) circle (2.2pt);
\fill[red4] (2.8,0) circle (2.2pt);

\node[left=5pt] at (0,2.6)
{\small $\displaystyle \frac{i\pi}{2H}$};

\node[left=5pt] at (0,-2.6)
{\small $\displaystyle -\frac{i\pi}{2H}$};

\node[below=5pt] at (2.8,0)
{\small $t_f>0$};

\node[below left=4pt] at (0,0)
{\small $0$};

\node[cornflowerblue,left] at (-0.18,1.25)
{\small Euclidean};

\node[cornflowerblue,left,align=right] at (-0.18,-1.30)
{\small alternative\\[-1mm]\small Euclidean};

\node[red4,above] at (2.2,0.18)
{\small Lorentzian};

\node[cornflowerblue,right] at (0.18,2.15)
{\scriptsize $(\sigma,\eta)=(+,+)$};

\node[cornflowerblue,right] at (0.18,-2.15)
{\scriptsize $(\sigma,\eta)=(-,-)$};

\end{tikzpicture}

\end{subfigure}
\hfill
\begin{subfigure}[c]{0.54\textwidth}
\centering

\raisebox{-1.1\height}{
\resizebox{0.6\linewidth}{!}{
\begin{tikzpicture}[xscale=0.35,yscale=0.4]

\path[fill=cyan!10, opacity=0.3]
    (2,2)
    arc[  start angle=90,  end angle=270,  x radius=2,  y radius=2 ]
    -- (2,-2) -- cycle;

\draw[thick,cornflowerblue]
    (2,2)
    arc[ start angle=90, end angle=270,  x radius=2,  y radius=2 ];

\draw[ thick, navyblue, decorate, decoration={
        text along path,
        text={|\tiny|no-boundary},
        text align=center,
        text color=navyblue,
        reverse path,
        raise=3.5pt,
        text format delimiters={|}{|}
    }
]
(2,2)
arc[start angle=90, end angle=270, x radius=2, y radius=2];

\path[fill=red,opacity=0.08]
 (1.4,0)
 arc[ start angle=180, end angle=-90, x radius=0.6, y radius=2]
 .. controls (3.5,-2) .. (6.1,-3)
 arc[ start angle=-90, end angle=90, x radius=1, y radius=3
 ]
 .. controls (3.5,2) .. (2,2)
 arc[ start angle=90,  end angle=180,  x radius=0.6,  y radius=2 ]
 -- cycle;

\shade[
    shading=inflationellipse,
    opacity=0.6
]
(2,0) ellipse (0.6 and 2);

\draw[thick,red4]
(6.1,0) ellipse (1 and 3);

\draw[thick,red4,dotted]
(2,0) ellipse (0.6 and 2);

\draw[thick,red4]
(2,2)
.. controls (3.5,2) ..
(6,3);

\draw[thick,red4]
(2,-2)
.. controls (3.5,-2) ..
(6,-3);

\draw[thick, red4, decorate, decoration={
        text along path,
        text={|\scriptsize|Inflation},
        text align=center,
        text color=red4,
        reverse path,
        raise=0pt,
        text format delimiters={|}{|}
    }
]
(2.2,3)
arc[
    start angle=95,
    end angle=-90,
    x radius=1,
    y radius=3
];

\draw[ thick, red4, decorate, decoration={
        text along path,
        text={|\tiny|Lorentzian evolution},
        text align=center,
        text color=red4,
        reverse path,
        raise=0pt,
        text format delimiters={|}{|}
    }
]
(6.8,3)
arc[ start angle=90, end angle=-90,  x radius=1,  y radius=3
];

\draw[->, line width=0.9pt, opacity=0.2]
(0,0) -- (2,0);

\node[above] at (1.1,0)
{\scriptsize\color{gray}$\tau$};

\draw[
    ->,
    line width=0.9pt,
    opacity=0.2
]
(2.2,0) -- (6.6,0);

\node[above] at (6,0)
{\scriptsize\color{gray}$t$};

\end{tikzpicture}
}}
\end{subfigure}
\caption{No-boundary saddle and its analytic continuation.
\emph{Left:} Representative contours in the complex $t$ plane for the two orientations of the Wick rotation that lead to the same expanding Lorentzian geometry. The solid and dashed Euclidean segments correspond to $(\sigma,\eta)=(+,+)$ and $(-,-)$, respectively, and run from $t=\pm i\pi/(2H)$ to the turning surface at $t=0$. Both contours then continue along the positive real axis up to the final time $t_f$, where the wavefunction is evaluated.
\emph{Right:} Geometric interpretation of the analytic continuation. The Euclidean no-boundary hemisphere is smoothly joined at its equator to an expanding Lorentzian de Sitter spacetime.}
\label{fig:no-boundary-contour}
\end{figure}
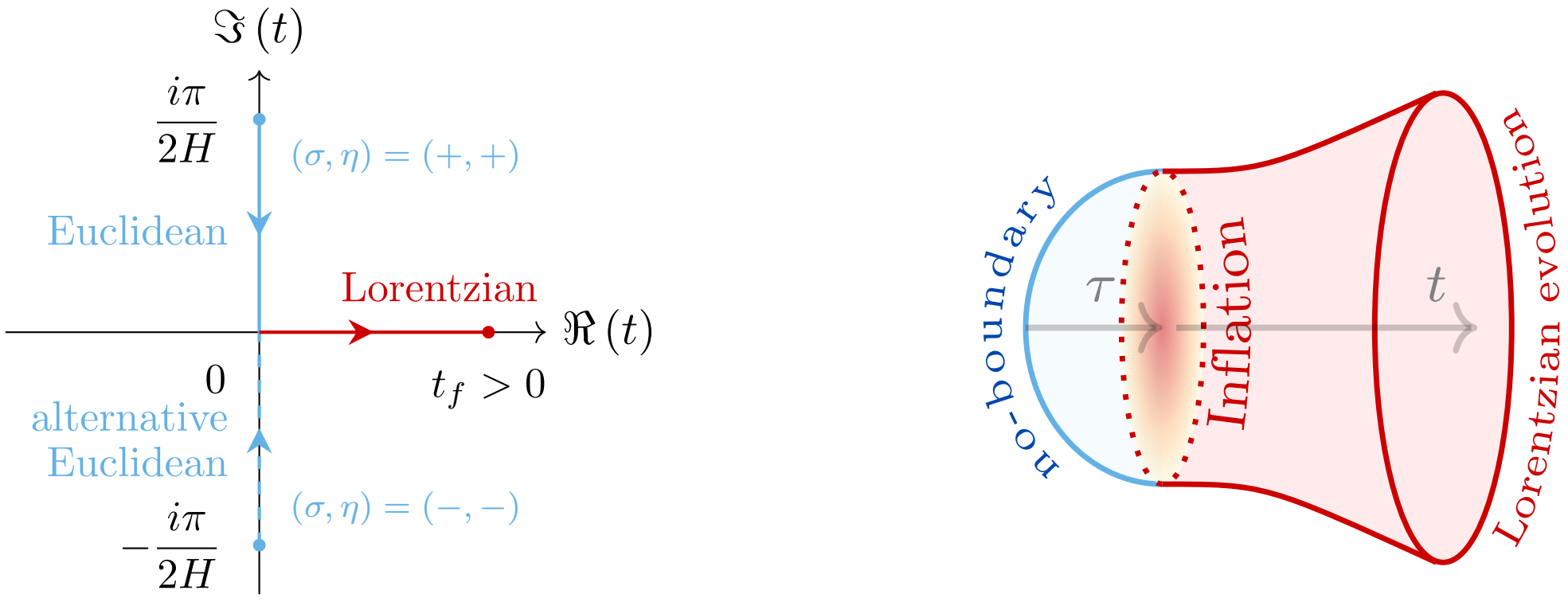
Consequently, for a fixed Wick-rotation orientation one obtains two complex-conjugate Euclidean saddles,
\begin{equation}
    \mathcal{S}_E^{(\eta)}
    =-\frac{4\pi^2}{\kappa H^2}
    \left[
        1-\eta\,i\left((bH)^2-1\right)^{3/2}
    \right]\,,
    \qquad \eta=\pm1\,.
\end{equation}
There is a second, independent sign choice associated with the orientation of the Wick rotation. This becomes particularly manifest when the instantons are regarded as saddles of the Lorentzian path integral. We define
$\sigma=+1$ for $t=-i\tau$ and
$\sigma=-1$ for $t=+i\tau$. Correspondingly,
$i\mathcal{S}_L=-\mathcal{S}_E$ for $\sigma=+1$, whereas
$i\mathcal{S}_L=+\mathcal{S}_E$ for $\sigma=-1$. The Lorentzian saddle exponents can therefore be written compactly as
\begin{equation}\label{eq:Complexinstantons}
    i\mathcal{S}_L^{(\sigma,\eta)}
    =\sigma\,\frac{4\pi^2}{\kappa H^2}
    \left[
        1-\eta\,i\big((bH)^2-1\big)^{3/2}
    \right]\,,
    \qquad \sigma,\eta=\pm1\,.
\end{equation}
The origin of the four semiclassical saddle contributions in~\eqref{eq:Complexinstantons} is thus transparent.  The parameter
$\eta$ labels the two branches compatible with the same final scale factor, while $\sigma$ specifies the orientation of the Wick rotation.
At this stage, it is relevant to note that we have not specified the contours in the complex $t$-plane except for their endpoints. A contour representative for the $(\sigma =1, \eta =1)$ instanton starts at the south pole $t=i\pi/(2H)$, runs along the imaginary axis to the turning surface $t=0$, and then continues along the real axis up to $t=-i\tau_f>0$. Geometrically, this describes a Euclidean half-sphere smoothly joined at its equator to an expanding Lorentzian de Sitter spacetime. The ($\sigma=-1,\eta=-1$) representative is obtained by reflecting the Euclidean portion of the previous contour. The right panel of Fig.~\ref{fig:no-boundary-contour} displays the corresponding geometric interpretation. The piecewise-linear contours shown in Fig.~\ref{fig:no-boundary-contour} should only be regarded as convenient
representatives. For fixed endpoints $t_i,t_f$, the on-shell action is invariant under continuous deformations of the contour. 
 
The result~\eqref{eq:Complexinstantons} is the exact de Sitter limit of the slow-roll solution. For a
slowly evolving scalar field, deviations from this limit can be organized perturbatively in terms of the usual potential slow-roll parameters,
\begin{equation}
    \epsilon_V = \frac{1}{2 \kappa} \left(\frac{V_{\phi}}{V}\right)^2\ll1\,,\qquad \eta_V = \frac{1}{ \kappa} \frac{V_{\phi \phi}}{V}\,, \qquad \epsilon_V,\,|\eta_V| \ll 1\,.
\label{eq:slow_roll}
\end{equation}
Such corrections deform both the Euclidean instanton and its Lorentzian continuation away from exact de Sitter space and can be incorporated systematically within a slow-roll expansion (see~\cite{Maldacena:2024uhs,Janssen:2020pii} and references therein).

It is also useful to clarify a point of terminology. What are usually referred to as the Hartle-Hawking and Vilenkin proposals correspond to a choice of boundary conditions for the WKB wavefunction of the universe obeying the Wheeler-DeWitt equation. These boundary conditions determine which linear combination of the no-boundary saddles discussed above contributes to the wavefunction of the universe. Details are furnished in Appendix~\ref{app:WDW} and we just summarize the main results here.
In the classically forbidden region $aH<1$, the Hartle–Hawking prescription selects the growing WKB branch. Matching this solution across the turning point at $aH=1$ produces, in the classically allowed region, a real superposition of expanding and contracting WKB branches. In terms of the saddle labels introduced above, this corresponds to the
two complex-conjugate saddles with $\sigma=+1$ and $\eta=\pm1$. Their sum gives
\begin{equation}
    \Psi_{\rm HH} \propto \exp\left(\frac{4\pi^2}{\kappa H^2}\right)\cos\left[ \frac{4\pi^2}{\kappa H^2}\left((bH)^2-1\right)^{3/2}-\frac{\pi}{4}\right]\,.
\end{equation}
 The characteristic enhancement $\exp(4\pi^2/\kappa H^2)$ originates from the real part of the Euclidean no-boundary action, while the two complex-conjugate saddles combine into an oscillatory WKB wavefunction in the Lorentzian region. The additional phase shift $-\pi/4$ arises from the standard WKB connection formula at the turning point $aH=1$, or equivalently from the associated Maslov--Morse index (see for instance~\cite{Vilenkin:1987kf}) .

By contrast, Vilenkin's tunnelling prescription is imposed in the classically allowed region and selects the outgoing (expanding) branch, i.e. $\sigma \eta =1$. In fact, the tunneling prescription only picks out the instanton with $(\sigma =-1,\eta=-1)$, yielding
\begin{equation}
    \Psi_T \propto \exp\left(-\frac{4\pi^2}{\kappa H^2}\left[1+i\left((bH)^2-1\right)^{3/2}\right]\right)\,.
\end{equation}
Thus, although the Hartle--Hawking and tunnelling wavefunctions are constructed from the same set of complex no-boundary saddles, they differ in the prescription used to select and combine them.

Alternatively, the boundary conditions may be discussed in the Lorentzian path-integral formulation. Schematically, in the minisuperspace truncation, the metric is written as
\begin{equation}
    \mathrm{d}s^2 = - \frac{N^2}{q(t_q)} \mathrm{d}t_q^2 + q(t_q) \mathrm{d}\Omega_3^2\,,
\end{equation}
and the wavefunction is given by a path-integral over the lapse function $N(t_q)$, the variable $q(t_q)$ and the scalar field $\phi(t_q)$
\begin{equation}
    \Psi
    \propto
    \int_{\mathcal{C}_N}{\rm d}N
    \int_{B_i}^{B_f}
    \mathcal{D}q\,\mathcal{D}\phi
    e^{i\mathcal{S}_L[q,\phi,N]}\,.
\end{equation}
In the de Sitter limit, where the scalar is frozen at a constant value for which the potential is positive, the path-integral over $q$ is Gaussian and can be performed exactly. The remaining integral over the lapse function $N$ is then evaluated in the saddle-point approximation. The saddle points are precisely the complex no-boundary instantons discussed above. From this perspective, which complex saddles actually contribute is determined by the choice of the lapse contour $\mathcal{C}_N$ and by the boundary conditions. Different contour prescriptions can therefore select different combinations of the available saddle points. For further discussions, see~\cite{Halliwell:1988ik,Lehners:2023yrj,Vilenkin:2018dch,Feldbrugge:2017kzv,
Feldbrugge:2017fcc,DiazDorronsoro:2017hti}.

\subsection{Analytic wineglass wormhole backgrounds}\label{subsec:exact_wineglass_background}

We now turn to the ``wineglass" background. Starting from the Einstein--scalar system introduced above, we supplement the matter sector by primordial gauge fields\footnote{More generally, the same role can be played by primordial axionic fields~\cite{Betzios:2024oli}.}, which play an essential role in supporting the Euclidean wormhole geometries of interest. The Euclidean action is
\begin{equation}\label{background}
\mathcal{S}_E = \int {\rm d}^4x \sqrt{g_E} \left(-\frac{\mathcal{R}}{2\kappa} + \frac12 (\partial_\mu\phi)^2 +V(\phi) + \mathcal{L}_{\rm rad}^E \right)+\mathcal{S}_{\rm GHY}\,.
\end{equation}
We restrict again to closed FLRW geometries. The Euclidean and Lorentzian line elements are
\begin{equation}\label{eq:analyticcontinuation}
{\rm d}s_E^2={\rm d}\tau^2+a^2(\tau){\rm d}\Omega_3^2\,,
\qquad \longleftrightarrow \qquad
{\rm d}s_L^2=-{\rm d}t^2+a^2(t){\rm d}\Omega_3^2\,,
\end{equation}
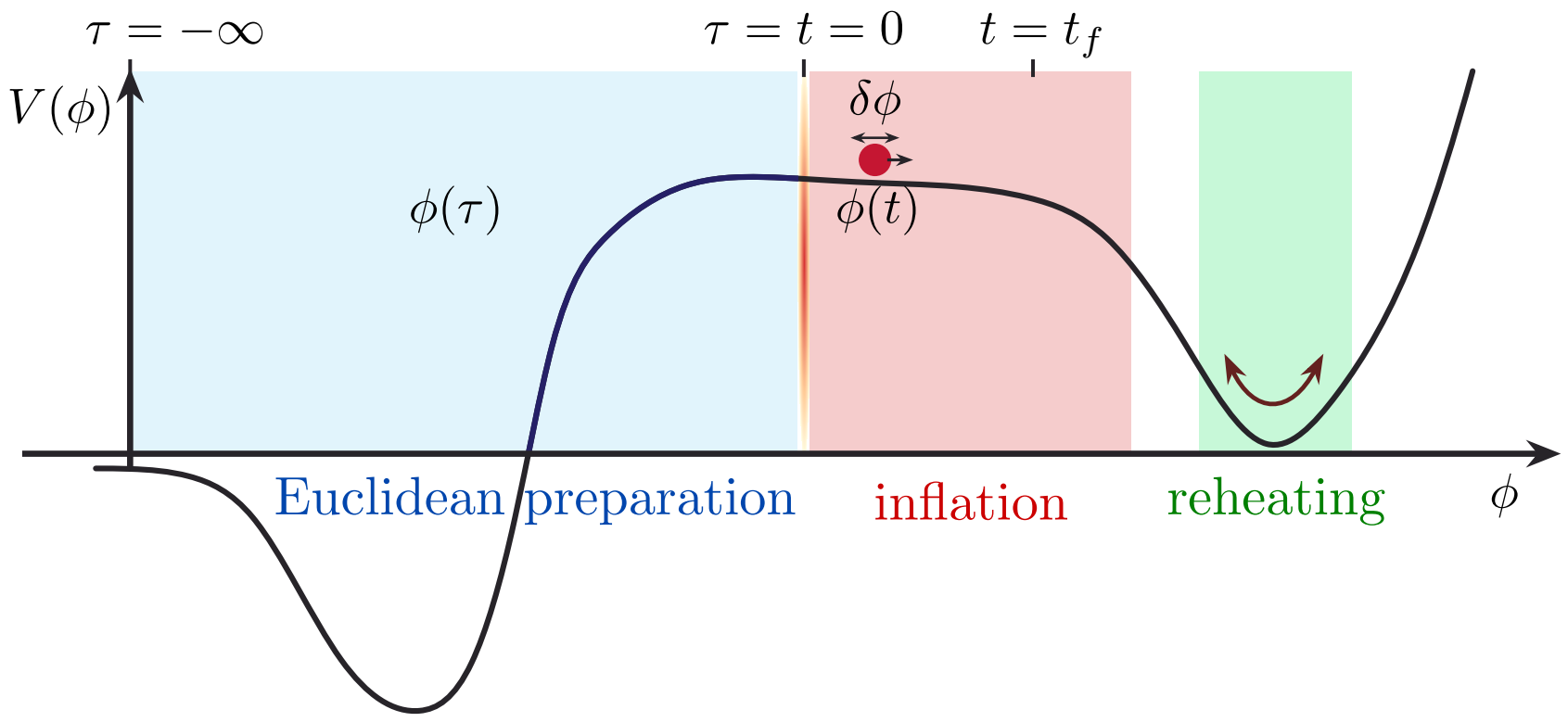
\begin{figure}[h!]
  \centering
\begin{tikzpicture}[x=0.7cm,y=0.7cm]
  \definecolor{phCurve}{HTML}{272429}
  \definecolor{phReheatingFill}{HTML}{C7F8D8}
  \definecolor{phEuclideanText}{HTML}{2020DD}
  \definecolor{phInflationText}{HTML}{079E3C}
  \definecolor{phReheatingText}{HTML}{C7F8D8}
  \definecolor{phEuclideanCurve}{HTML}{252067}
  \definecolor{phParticle}{HTML}{C51632}
  \definecolor{phOscillation}{HTML}{64211F}

  \tikzset{
    ph potential/.style={draw=phCurve,line width=1.15pt,line cap=round,line join=round},
    ph axis/.style={draw=phCurve,line width=1.25pt,-{Stealth[length=7pt,width=5.5pt]}},
    ph math label/.style={font=\large,inner sep=1pt},
    ph region label/.style={font=\fontsize{11}{13}\selectfont,inner sep=1pt},
    ph small arrow/.style={draw=phCurve,line width=.6pt,-{Stealth[length=3.5pt,width=2.5pt]}},
  }


  \pgfdeclareradialshading{inflationellipse}{\pgfpoint{0cm}{0cm}}{ color(0cm)=(red4!80); color(0.6cm)=(orange!40); color(0.9cm)=(yellow!10) }
  
\fill[cyan!10] (0,0) rectangle (6.80,3.90);

\shade[shading=inflationellipse]
  (6.80,0) rectangle (6.93,3.90);

\fill[red4!20] (6.93,0) rectangle (10.20,3.90);
\fill[phReheatingFill] (10.90,0) rectangle (12.45,3.90);

  \def\phPotentialPath{%
    (-0.35000000,-0.15000000)
    .. controls (-0.23333333,-0.15000000) and (-0.11666667,-0.15103806) .. (0.00000000,-0.15500000)
    .. controls (0.20000000,-0.16179190) and (0.40000000,-0.17717644) .. (0.60000000,-0.23000000)
    .. controls (0.81666667,-0.28722553) and (1.03333333,-0.38838992) .. (1.25000000,-0.65000000)
    .. controls (1.55000000,-1.01222934) and (1.85000000,-1.68205871) .. (2.15000000,-2.10000000)
    .. controls (2.41666667,-2.47150337) and (2.68333333,-2.64398405) .. (2.95000000,-2.62000000)
    .. controls (3.12666667,-2.60411056) and (3.30333333,-2.50199153) .. (3.48000000,-2.13000000)
    .. controls (3.62666667,-1.82117684) and (3.77333333,-1.32635399) .. (3.92000000,-0.66000000)
    .. controls (4.04666667,-0.08451246) and (4.17333333,0.61891463) .. (4.30000000,1.10000000)
    .. controls (4.48333333,1.79630777) and (4.66666667,2.02683735) .. (4.85000000,2.21000000)
    .. controls (5.11666667,2.47641840) and (5.38333333,2.64262249) .. (5.65000000,2.73000000)
    .. controls (5.91666667,2.81737751) and (6.18333333,2.82592845) .. (6.45000000,2.82000000)
    .. controls (6.76666667,2.81295996) and (7.08333333,2.78550172) .. (7.40000000,2.77000000)
    .. controls (7.75000000,2.75286652) and (8.10000000,2.75033920) .. (8.45000000,2.72000000)
    .. controls (8.68333333,2.69977387) and (8.91666667,2.66718690) .. (9.15000000,2.61000000)
    .. controls (9.41666667,2.54464354) and (9.68333333,2.44715657) .. (9.95000000,2.20000000)
    .. controls (10.21666667,1.95284343) and (10.48333333,1.55601727) .. (10.75000000,1.12000000)
    .. controls (11.02666667,0.66763209) and (11.30333333,0.17307863) .. (11.58000000,0.10000000)
    .. controls (11.82000000,0.03660649) and (12.06000000,0.29037447) .. (12.30000000,0.61000000)
    .. controls (12.57333333,0.97401796) and (12.84666667,1.42345762) .. (13.12000000,2.13000000)
    .. controls (13.30677224,2.61278965)
   and (13.49354448,3.21562486)
   .. (13.68031673,3.90000000)
  }
  \draw[ph potential] \phPotentialPath;
  \begin{scope}
    \clip (0,0) rectangle (6.80,3.90);
    \draw[ph potential,draw=phEuclideanCurve] \phPotentialPath;
  \end{scope}

  \foreach \phTimeX in {0,6.865,9.2} {
    \draw[draw=phCurve,line width=.75pt,line cap=butt]
      (\phTimeX,3.84) -- (\phTimeX,4.02);
  }

  \node[ph math label,font=\small,anchor=base west] at (-0.52,4.18) {$\tau=-\infty$};
  \node[ph math label,font=\small,anchor=base] at (6.865,4.18) {$\tau=t=0$};
  \node[ph math label,font=\small,anchor=base] at (9.3,4.18) {$t=t_f$};

  \draw[ph axis] (-1.10,0) -- (14.58,0);
  \draw[ph axis] (0,-.16) -- (0,3.93);
  \node[anchor=east,font=\large,inner sep=1pt] at (-.10,3.5) {\small $V(\phi)$};
  \node[anchor=north,font=\large,inner sep=1pt] at (14,-.14) {\small $\phi$};

  \node[ph math label] at (3.32,2.48) {\small $\phi(\tau)$};
  \node[ph math label] at (7.62,2.48) {\small $\phi(t)$};

  \fill[phParticle] (7.59,2.995) circle[radius=.116cm];
  \draw[ph small arrow] (7.715,2.995) -- (7.98,2.995);
  \draw[draw=phCurve,line width=.5pt,
    {Stealth[length=3pt,width=2.2pt]}-{Stealth[length=3pt,width=2.2pt]}]
    (7.34,3.22) -- (7.84,3.22);
  \node[font=\small,inner sep=1pt,anchor=south] at (7.59,3.30) {$\delta\phi$};

  \draw[draw=phOscillation,line width=.9pt,
    {Stealth[length=6pt,width=4.2pt]}-{Stealth[length=6pt,width=4.2pt]}]
    (11.15,1.02) .. controls (11.45,.39) and (11.83,.39) .. (12.16,1.02);

  \node[ph region label,text=navyblue] at (4.13,-.48)
    {Euclidean preparation};
  \node[ph region label,text=red4] at (8.57,-.48)
    {inflation};
  \node[ph region label,text=green4] at (11.68,-.48)
    {reheating};
\end{tikzpicture}
\caption{Representative scalar potential supporting half-wormhole wineglass solutions.}
\label{fig:potentialhistory}
\end{figure}
and are related by analytic continuation in the complexified time plane $t=\pm i\tau$. The class of potentials supporting half-wormhole, or ``wineglass'', geometries that interpolate between an asymptotically Euclidean AdS (EAdS) region and an asymptotically de Sitter Lorentzian region was discussed in~\cite{Betzios:2024oli}. A representative potential is shown in Fig.~\ref{fig:potentialhistory}.

For the explicit realization based on three $U(1)$ gauge fields, the phase space of homogeneous and isotropic Euclidean solutions was analyzed in detail in~\cite{Betzios:2026rbv}. This construction provides a framework for comparing different Euclidean preparations of the universe and their relative semiclassical weights. Here we restrict attention to the branch that gives rise, after analytic continuation, to the inflationary background relevant for the perturbation analysis below.

We consider the homogeneous and isotropic ansatz\footnote{In our previous work~\cite{Betzios:2026rbv}, the gauge potential was denoted by $H(\tau)$. Here we use $W(\tau)$ in order to avoid confusion with the Hubble scale.}
\begin{equation}
    \mathrm{d}s^2 = \mathrm{d}\tau^2 + a^2(\tau) \mathrm{d}\Omega_3^2\,, \quad \phi = \phi(\tau)\,, \quad A^{(I)}(\tau) = \omega^{(I)} W(\tau)\,,
\end{equation}
where $\omega^{(I)}$ are the Maurer--Cartan one-forms on $S^3$, satisfying $ {\rm d}\omega^{(I)}=\frac{1}{2}\epsilon^{I}{}_{JK} \omega^{(J)}\wedge\omega^{(K)}\,.$
The Euclidean equations of motion are
\begin{align}
\tilde{\phi}''+3\frac{a'\tilde{\phi}'}{a}-\frac{{\rm d}\tilde{V}(\tilde{\phi})}{{\rm d} \tilde{\phi}} &= 0\,, \nonumber
\\
\frac{2a''}{a}+\frac{a'^2}{a^2}-\frac{1}{a^2}  + 3 \left(\tilde{V}(\tilde{\phi})+\frac{\tilde{\phi}'^2}{2} \right) +  \frac{\tilde{\rho}^E_{\rm rad}}{a^4} & =0  \,, \nonumber
\\
\frac{a'^2}{a^2} -\frac{1}{a^2}  + \left(\tilde{V}(\tilde{\phi})-\frac{\tilde{\phi}'^2}{2} \right) - \frac{\tilde{\rho}^E_{\rm rad}}{a^4} & =0 \,, \nonumber
\\
W''+\frac{a'}{a}W'-\frac{4W}{a^2} &=0\,.
\label{eq:eoms_Eucl}
\end{align}
The gauge-field equation implies that the Euclidean radiation density is conserved. More explicitly,
\begin{equation}
\tilde{\rho}^E_{\rm rad} = 2\kappa a^4 \left[ \left(\frac{W'}{a} \right)^2 - \frac{4W^2}{a^4} \right] = \rm const <0\,.
\label{eq:rhoE_rad_W}
\end{equation}
Introducing the conformal coordinate  $u = \int_{0}^{\tau} \mathrm{d}\tau'/a(\tau')$, the $\mathbb{Z}_2$-symmetric ``wineglass" solution is even around the turning surface at $u=0$, with $W(u)=W_0\cosh(2u)$. Therefore $W'(0)=0$, while $W(0)=W_0\neq0$. Evaluating~\eqref{eq:rhoE_rad_W} at the turning surface gives
\begin{equation}
\tilde{\rho}^E_{\rm rad} = -8\kappa W_0^2<0 \,.
\end{equation}
Thus, the Euclidean radiation density is negative for the $\mathbb{Z}_2$-symmetric ``wineglass" branch.

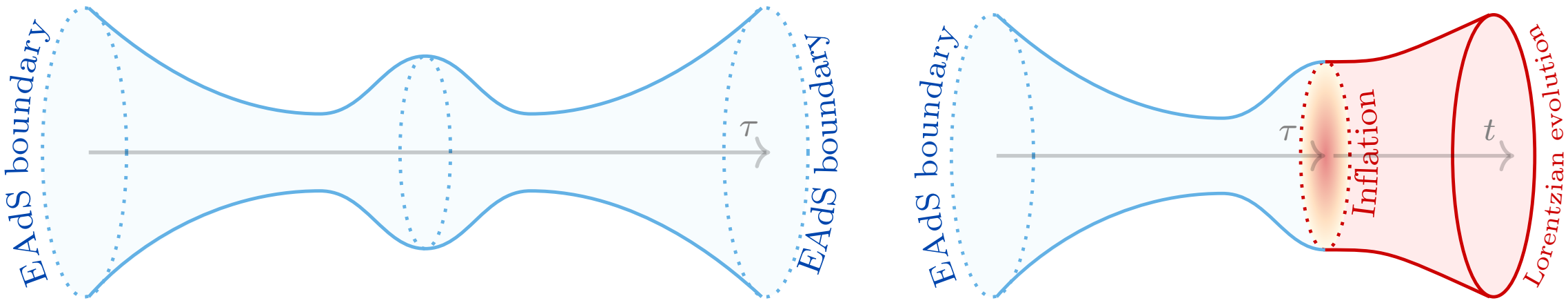
\begin{figure}[t!]
\centering
\begin{subfigure}{0.48\textwidth}
\centering
\resizebox{!}{2.8cm}{
\begin{tikzpicture}[xscale=0.35, yscale=0.4]
\hspace{0.3cm}

\path[fill=cyan!10, opacity=0.25]
  (-7.1,0)
arc[start angle=180,end angle=270,x radius=1,y radius=3] 
  .. controls (-5.,-2.2) and (-3.,-0.8) .. (-0.5,-0.8)
  .. controls (0.6,-0.8) and (1.0,-2) .. (2.,-2)     
arc[start angle=-90,end angle=-270,x radius=0.6,y radius=2]
  .. controls (1.0,2) and (0.6,0.8) .. (-0.5,0.8)
  .. controls (-3.,0.8) and (-5.,2.2) .. (-6.1,3)
arc[start angle=90,end angle=180,x radius=1,y radius=3]
  -- cycle;

\path[fill=cyan!10, opacity=0.25]
  (10.1,-3)
  .. controls (9.,-2.2) and (7.,-0.8) .. (4.5,-0.8)
  .. controls (3.4,-0.8) and (3,-2.) .. (2,-2)
arc[start angle=-90,end angle=-270,x radius=0.6,y radius=2]
  .. controls (3,2.) and (3.4,0.8) .. (4.5,0.8)
  .. controls (7.,0.8) and (9.,2.2) .. (10.1,3)
arc[start angle=90,end angle=-90,x radius=1,y radius=3]
  -- cycle;

\draw[thick, cornflowerblue, dotted] (-6.1,0) ellipse (1 and 3);
\draw[thick,  cornflowerblue, dotted] (2,0) ellipse (0.6 and 2);
\draw[thick,  cornflowerblue, dotted] (10.1,0) ellipse (1 and 3);

\draw[thick, navyblue, decorate,
      decoration={
          text along path,
          text={|\scriptsize|EAdS boundary},
          text align=center,
          text color=navyblue,
          reverse path,
          raise=3.5pt,
          text format delimiters={|}{|}
      }
]
(-6.1,3) arc[start angle=90,end angle=270,x radius=1,y radius=3];

\draw[thick, navyblue, decorate,
      decoration={
          text along path,
          text={|\scriptsize|EAdS boundary},
          text align=center,
          text color=navyblue,
          reverse path,
          raise=0.pt,
          text format delimiters={|}{|}
      }
]
(10.8,3) arc[start angle=90,end angle=-90,x radius=1,y radius=3];

\draw[thick, cornflowerblue]
  (-6,3) .. controls (-5.,2.2) and (-3,0.8) .. (-0.5,0.8)
        .. controls (0.6,0.8) and (1.0,2.) .. (2,2);

\draw[thick, cornflowerblue]
  (10,3) .. controls (9,2.2) and (7.,0.8) .. (4.5,0.8)
        .. controls (3.4,0.8) and (3,2.) .. (2,2);

\draw[thick, cornflowerblue]
  (-6,-3) .. controls (-5.,-2) and (-3,-0.8) .. (-0.5,-0.8)
         .. controls (0.6,-0.8) and (1.0,-2.) ..(2,-2);

\draw[thick, cornflowerblue]
  (10,-3) .. controls (9.,-2.2) and (7.,-0.8) .. (4.5,-0.8)
        .. controls (3.4,-0.8) and (3,-2.) .. (2,-2);

\draw[->,  line width=0.9pt,  opacity=0.2] (-6,0) -- (10.2,0);
\node[above] at (9.7,0.) {\scriptsize\color{gray}$\tau$};

\end{tikzpicture}
}
\end{subfigure}
\hfill
\begin{subfigure}{0.4\textwidth}
\centering
\resizebox{!}{2.8cm}{
\begin{tikzpicture}[xscale=0.35, yscale=0.4]

\path[fill=cyan!10, opacity=0.25]
  (-7.1,0)
  arc[start angle=180,end angle=270,x radius=1,y radius=3] 
  .. controls (-5,-2.2) and (-3,-0.8) .. (-0.5,-0.8)
  .. controls (0.6,-0.8) and (1.0,-2) .. (2,-2)     
  arc[start angle=-90,end angle=-270,x radius=0.6,y radius=2]
  .. controls (1.0,2) and (0.6,0.8) .. (-0.5,0.8)
  .. controls (-3,0.8) and (-5,2.2) .. (-6.1,3)
  arc[start angle=90,end angle=180,x radius=1,y radius=3]
  -- cycle;

\path[fill=red, opacity=0.08]
  (1.4,0)
  arc[start angle=180,end angle=-90,x radius=0.6,y radius=2] 
  .. controls (3.5,-2) .. (6.1,-3)                    
  arc[start angle=-90,end angle=90,x radius=1,y radius=3]  
  .. controls (3.5,2) .. (2,2)                        
  arc[start angle=90,end angle=180,x radius=0.6,y radius=2]  
  -- cycle;

\pgfdeclareradialshading{inflationellipse}{\pgfpoint{0cm}{0cm}}{
  color(0cm)=(red4!80);
  color(0.6cm)=(orange!40);
  color(0.9cm)=(yellow!10)
}

\shade[shading=inflationellipse, opacity=0.6] (2,0) ellipse (0.6 and 2);

\draw[thick, navyblue, decorate,
      decoration={
          text along path,
          text={|\scriptsize|EAdS boundary},
          text align=center,
          text color=navyblue,
          reverse path,
          raise=3.5pt,
          text format delimiters={|}{|}
      }
]
(-6.1,3) arc[start angle=90,end angle=270,x radius=1,y radius=3];

\draw[thick, red4, decorate,
      decoration={
          text along path,
          text={|\scriptsize|Inflation},
          text align=center,
          text color=red4,
          reverse path,
          raise=0.pt,
          text format delimiters={|}{|}
      }
]
(2.2,3) arc[start angle=95,end angle=-90,x radius=1,y radius=3];

\draw[thick, red4, decorate,
      decoration={
          text along path,
          text={|\tiny|Lorentzian evolution},
          text align=center,
          text color=red4,
          reverse path,
          raise=0.pt,
          text format delimiters={|}{|}
      }
]
(6.8,3) arc[start angle=90,end angle=-90,x radius=1,y radius=3];

\draw[thick, cornflowerblue, dotted] (-6.1,0) ellipse (1 and 3);
\draw[thick, red4] (6.1,0) ellipse (1 and 3);
\draw[thick, red4, dotted] (2,0) ellipse (0.6 and 2);

\draw[thick, cornflowerblue]
  (-6,3) .. controls (-5.,2.2) and (-3,0.8) .. (-0.5,0.8)
        .. controls (0.6,0.8) and (1.0,2.) .. (2,2);

\draw[thick, red4] (2,2) .. controls (3.5,2) .. (6,3);

\draw[thick, cornflowerblue]
  (-6,-3) .. controls (-5.,-2) and (-3,-0.8) .. (-0.5,-0.8)
         .. controls (0.6,-0.8) and (1.0,-2.) .. (2,-2);

\draw[thick, red4] (2,-2) .. controls (3.5,-2) .. (6,-3);

\draw[->,  line width=0.9pt,  opacity=0.2] (-6,0) -- (2,0);
\node[above] at (1.1,0.) {\scriptsize\color{gray}$\tau$};

\draw[->,  line width=0.9pt,  opacity=0.2] (2.2,0) -- (6.6,0);
\node[above] at (6.,0.) {\scriptsize\color{gray}$t$};

\end{tikzpicture}
}
\end{subfigure}
\caption{Schematic illustration of the wineglass wormhole proposal for the birth of the Universe. 
\emph{Left:} The Euclidean wineglass wormhole geometry connecting two asymptotic EAdS boundaries. 
\emph{Right:} The half-wineglass wormhole evolves into a Lorentzian quasi-$dS_4$ spacetime describing an expanding universe after the junction point at $t=\tau=0$.}
\label{fig:wormholes}
\end{figure}

The precise form of the scalar potential and the corresponding family of solutions are discussed in detail in~\cite{Betzios:2026rbv}. Here we focus on the analytic solution obtained when the scalar source at the asymptotic EAdS boundary is switched off. The Euclidean wormhole consists of two regions. Region~{\bf I} contains the asymptotic EAdS boundary, while Region~{\bf II} connects it to the turning surface at $\tau=0$. The scale factor is
\begin{equation}
 a_{\rm WG}^2(\tau) = 
    \begin{cases}
   \displaystyle   \frac{1}{4 H_{\rm I}^2\cosh(\bar{\tau}^{\textbf{I}})}\left(\sqrt{A_{\rm I}}\cosh{(\bar{\tau}^{\textbf{I}})}-\frac{1}{\sqrt{A_{I}}}\right)^2\,, \quad\,\,\,\,\, \tau \leq -\frac{\pi}{2H_{\rm II}}\,, \quad (\textbf{I}) &  
\\[0.3cm]
   \displaystyle     \frac{1}{4 H_{\rm II}^2} \left(\cos{(\bar{\tau}^{\textbf{II}})}+ c_{\rm II}\right)\,,  \hspace{2.3cm}  -\frac{\pi}{2H_{\rm II}} \leq \tau \leq 0\,.  \hspace{1.2cm} (\textbf{II}) &
\end{cases}
\label{eq:background_ans_simple}
\end{equation}
Here we have introduced the dimensionless variables $\bar{\tau}^{\textbf{I}}=2H_{\rm I}(\tau-\tau_{\rm min})$
and $\bar{\tau}^{\textbf{II}}=2H_{\rm II}\tau$, with the matching point between the two regions located at $\tau_{\rm min} = -\pi/(2H_{II})$. The parameters satisfy
\begin{equation}
    A_I = \frac{1+\sqrt{5}}{2}\,, \quad
    c_{\rm II} = -16H_{\rm II}^2\tilde{\rho}^E_{\rm rad}-1\,, \quad
    H_I^2 = H^2_{II}\frac{\sqrt{5}-2}{-16\tilde{\rho}^E_{\rm rad}H_{\rm II}^2-2}\,,
\end{equation}
and are constrained by the following inequalities 
\begin{equation}\label{eq:wineglass_window}
    2<16|\tilde{\rho}^{E}_{\rm rad}|H_{\rm II}^2<3\,.
\end{equation}
The first inequality stems from the positivity of the scale factor in region \textbf{II}, while the second is a consistency condition for the solution to admit positive squared velocity of the scalar~\cite{Betzios:2026rbv}. There are two distinct ways of extending the Euclidean half-saddle beyond the turning surface at $\tau=0$. One possibility is to reflect the solution across $\tau=0$, producing the complete Euclidean wormhole. Alternatively, for cosmological applications, the Euclidean half-saddle can be analytically continued through the turning surface into a Lorentzian spacetime. These two constructions therefore coincide throughout the Euclidean branch up to $\tau=0$, but describe physically different continuations beyond it. This distinction is illustrated in Fig.~\ref{fig:wormholes}.

We denote the analytically continued configuration by
\begin{equation}
\left( a_{\rm WG},
\phi_{\rm WG},
\tilde{\rho}_{\rm rad}^{L} \right), \qquad \tilde{\rho}_{\rm rad}^{L} = -\tilde{\rho}_{\rm rad}^{E}>0\,.
\end{equation}
The sign reversal of the effective radiation density follows from the analytic continuation of the gauge sector\footnote{
The Lorentzian radiation density is
\begin{equation}
    \tilde{\rho}_{\rm rad}^{L}:= 2\kappa a^4 \left[
  \left(\frac{\dot{W}}{a}\right)^2  +\frac{4W^2}{a^4}
    \right] = {\rm const}>0\,.
\end{equation}
The gauge potential is $\mathcal{C}^1$ along the complex contour. In particular, its velocity vanishes at the turning surface, so that
$\tilde{\rho}_{\rm rad}^{L}
=-\tilde{\rho}_{\rm rad}^{E}$.
}. The Lorentzian evolution is governed by
\begin{align}
\ddot{\tilde{\phi}}+3\frac{\dot a\dot{\tilde{\phi}}}{a} + \frac{{\rm d}\tilde{V}(\tilde{\phi})}{{\rm d} \tilde{\phi}} &= 0\,, \nonumber
\\
\frac{2 \ddot a}{a} + \frac{\dot a^2}{a^2} + \frac{1}{a^2}  - 3 \left(\tilde{V}(\tilde{\phi}) - \frac{\dot{\tilde{\phi}}^2}{2} \right) +  \frac{\tilde{\rho}^L_{\rm rad}}{a^4} & =0  \,, \nonumber
\\ 
 \frac{\dot a^2}{a^2} +\frac{1}{a^2}  - \left(\tilde{V}(\tilde{\phi}) + \frac{\dot{\tilde{\phi}}^2}{2} \right) - \frac{\tilde{\rho}^L_{\rm rad}}{a^4} & =0 \,,
\nonumber
\\
\ddot W+\frac{\dot a}{a}\dot W+\frac{4W}{a^2} &=0\,.
\label{eq:eoms_Lor}
\end{align}

The analytic continuation changes the character of the turning surface. Along the Euclidean direction, $\tau=0$ is a local maximum of $a(\tau)$, whereas along the Lorentzian direction it becomes a local minimum of $a(t)$. Similarly, the sign of the acceleration induced by the scalar potential is reversed across the continuation.

The complete Euclidean ``wineglass" wormhole therefore remains entirely within the Euclidean preparation region of the potential, shown in blue in Fig.~\ref{fig:potentialhistory}. In the half-wormhole Lorentzian ``wineglass" construction, by contrast, the scalar crosses the junction and subsequently evolves through the inflationary region, shown in red, before eventually approaching the reheating region shown in green. The Euclidean half-wormhole therefore prepares the initial conditions for the subsequent Lorentzian cosmology.

To obtain an analytic expression for the Lorentzian background, we assume that the scalar evolves in the slow-roll regime introduced in~\eqref{eq:slow_roll}. At leading order in slow-roll, its kinetic energy can be neglected and the potential can be treated as approximately constant,
\begin{equation}
    \tilde{V}(\tilde{\phi}) = \tilde{V}\big|_{\tau=0}
    := \tilde{V}_0  =  H^2\,.
\end{equation}
The Lorentzian Friedmann equation can then be solved analytically, yielding
\begin{equation}\label{eq:Lorentzian_wineglass}
    a^2_{\rm WG}(t) = \frac{2+\cosh(2Ht)}{4H^2}+\mathcal{O}(H^{-2}\epsilon_V,H^{-2}\eta_V)\,, \quad H^2 = \frac{3}{16 \tilde{\rho}^L_{\rm rad}}\,.
\end{equation}
In this solution, the asymptotic de Sitter scale $H$ is tied to the conserved Lorentzian gauge-field energy density. The background may therefore be parametrized by the pair $(\tilde{\rho}_{\rm rad}^{L},H_{\rm II})$, or equivalently by $(H,H_{\rm II})$. At the matching surface
\begin{equation}
     a_{\rm WG}^2(0) = \frac{3}{4H^2}\,,
    \qquad
    \dot a_{\rm WG}(0)=0\,,
\end{equation}
confirming explicitly that the Lorentzian evolution begins at a nonvanishing minimum radius. At late Lorentzian times,
\begin{equation}\label{eq:asymptotic_wineglass}
    a_{\rm WG}(t) =
    \frac{e^{Ht}}{2\sqrt{2}\,H} \left[ 1+\mathcal{O}(e^{-2Ht}) \right]\,.
\end{equation}
The half-wormhole ``wineglass" background therefore asymptotes exponentially to de Sitter space.

In what follows, we neglect slow-roll corrections to the analytic background. They can be incorporated systematically as perturbative corrections to both the scale factor and the scalar profile,
$\phi=\phi_\star+\delta\phi$; see, for example~\cite{Janssen:2020pii,Maldacena:2024uhs}\footnote{
For the ``wineglass" solutions of interest, an exactly flat potential with
$\epsilon_V=\eta_V=0$ is not strictly admissible, since a nonvanishing scalar evolution is required to interpolate between the Euclidean preparation region and the Lorentzian inflationary regime. The exact de Sitter result should therefore be understood as the leading term in a slow-roll expansion.}. At leading order in this approximation, the scale factor of the half-wormhole ``wineglass" geometry, smoothly connected to a Lorentzian inflationary regime, takes the form
\begin{equation}
 a_{\rm WG}^2 = 
    \begin{cases}
   \displaystyle   \frac{1}{4 H_{\rm I}^2\cosh(\bar{\tau}^{\textbf{I}})}\left(\sqrt{A_{\rm I}}\cosh{(\bar{\tau}^{\textbf{I}})}-\frac{1}{\sqrt{A_{I}}}\right)^2\,, \quad\,\,\,\,\, \tau \leq -\frac{\pi}{2H_{\rm II}}\,,  \hspace{0.7cm}   (\textbf{Eucl.  I})&
\\[0.3cm]
   \displaystyle     \frac{1}{4 H_{\rm II}^2} \left(\cos{(\bar{\tau}^{\textbf{II}})}+ c_{\rm II}\right)\,,  \hspace{2.2cm}  -\frac{\pi}{2H_{\rm II}} \leq \tau \leq 0\,,  \hspace{1.65cm}  (\textbf{Eucl. II}) &
\\[0.3cm]
  \displaystyle     \frac{2+\cosh(\bar{t})}{4H^2} \,, \hspace{5.5cm}  t \geq0\,, \hspace{1.2cm} (\textbf{Lorentzian})&  
\end{cases}
\label{eq:background_ans_simple_2}
\end{equation}
where $\bar{t} := 2Ht$ and $\bar{\tau}^{\textbf{I}},\, \bar{\tau}^{\textbf{II}}$ are defined below~\eqref{eq:background_ans_simple}.

\section{Cosmological perturbations}\label{sec:cosmological_perturbations}
In what follows, we study a probe massless scalar field propagating on two different semiclassical backgrounds: the standard no-boundary geometry and the “wineglass” wormhole geometry. Since the dynamics of the background is treated independently of the probe field, our analysis amounts to quantum field theory on a fixed classical spacetime. In both cases, however, the relevant saddle discussed in section~\ref{sec:Background} consists of a Euclidean region smoothly connected to a Lorentzian cosmological evolution. It is well known that in quantum field theory, in order to render the correlation functions well defined, a certain $i\epsilon$ prescription has to be incorporated. In the Hartle–Hawking framework~\cite{Hartle:1983ai}~\cite{Halliwell:1984eu}, canonical quantum cosmology gives this Euclidean continuation a geometrical interpretation: the Euclidean portion of the saddle prepares the quantum state from which the subsequent Lorentzian universe evolves. The precise form of this Euclidean region depends on the matter content of the theory and on the corresponding semiclassical Einstein equations. The no-boundary and ``wineglass" proposals therefore differ already at zeroth order in perturbation theory: their minisuperspace equations select distinct Euclidean geometries and impose different conditions at the initial end of the contour. These different state-preparation geometries lead to different mode functions after analytic continuation, even when the two backgrounds approach the same Lorentzian de Sitter geometry at late times. Studying how the Euclidean part of the saddle affects late-time cosmological correlators thus provides a controlled way of probing the semi-classical imprint of quantum-gravitational initial conditions. More precisely, it allows us to isolate how different geometrical prescriptions for preparing the cosmological state modify observables such as the late-time power spectrum.

This section is organized as follows. The first part, subsection~\ref{generalresults}, gives general results independent of the background geometry assuming only that the late-time Lorentzian universe asymptotes to de Sitter space. In subsection~\ref{subsec:noboundary} we review the known results in the case of the no-boundary proposal~\cite{Hartle:1983ai,Halliwell:1984eu,Lehners:2023yrj,Maldacena:2024uhs,Vilenkin:1987kf}\footnote{For a review on the wavefunction formalism in quantum cosmology, see for instance~\cite{Halliwell:1989myn,Halliwell:1984eu,Baumann:2014nda}.}. The main result of this article is presented in subsection \ref{subsec:wineglass_perturbations} which discusses the inclusion of cosmological perturbations in the ``wineglass" proposal~\cite{Betzios:2024oli,Betzios:2024zhf,Betzios:2026rbv}. Then in subsection \ref{subsec:homogeneous_sector} we comment on the homogeneous sector and we conclude with subsection \ref{observations} on the implications of our results for future observations.

\subsection{Scalar perturbations and cosmological observables in the path-integral formalism}
\label{generalresults}
In this subsection we only assume that the background geometry is described by a FLRW space-time with closed spherical slices,
\begin{equation}\label{eq:Lor_metric}
    \mathrm{d}s^2 = -\mathrm{d}t^2 + a^2(t)\mathrm{d}\Omega_3^2\,,
\end{equation}
We assume that the spacetime asymptotes to de Sitter space at late Lorentzian times. More precisely, we require that the matter energy density, scaling as $a^{-p}$ (see the Friedmann equation~\eqref{eq:eoms_Lor}), decays at least as fast as the spatial-curvature contribution $1/a^2$. This condition, $p\geq 2$, ensures that the scale factor admits the asymptotic expansion
\begin{equation}\label{eq:ansatzs_scalefactor}
a(t) = \frac{\gamma e^{Ht}}{2H}
+ \mathcal{O}(e^{-Ht})\,,
\end{equation}
where $\gamma$ is a dimensionless constant and $H$ is the asymptotic Hubble constant. Independently of $\gamma$, the Ricci curvature converges to a constant
\begin{equation}\label{eq:Ricci_scalar_Lor}
    \mathcal{R} = \frac{6(\dot{a}^2+ a \ddot{a}+1)}{a^2} = 12 H^2 + \mathcal{O}(e^{-2Ht})\,.
\end{equation}
In the case of the no-boundary proposal, the perfect de Sitter evolution sets $a_{\rm NB}(t)=\frac{1}{H} \cosh(Ht) $ so $\gamma =1$. In the case of the ``wineglass" background discussed above  $\gamma = 1/\sqrt{2}$ (see~\eqref{eq:asymptotic_wineglass}).

On top of the background described in the previous section we consider a free real massless scalar probe $\Phi(t,\Omega)$, with Lorentzian action
\begin{align}
\mathcal{S}_L^{(\Phi)}
&=-\frac{1}{2}\int \mathrm{d}^4x \sqrt{-g} \partial_{\mu}\Phi\partial^{\mu}\Phi 
=\frac{1}{2}\int \mathrm{d}^4x \sqrt{g_{\rm ind}} a^3 
\left[ (\partial_t\Phi)^2 -\frac{1}{a^2}\left(\nabla^{S^3}_i\Phi\right)^2 \right] \notag\displaybreak[3]\\
&=-\frac{1}{2}\int \mathrm{d}^4x \sqrt{g_{\rm ind}} a^3  \Phi
\underbrace{ \left( \partial_t^2 +3\frac{\dot{a}}{a}\partial_t
-\frac{1}{a^2}\Delta_{S^3} \right)}_{\displaystyle \widehat{\mathcal{K}}_L} \Phi
+\int \mathrm{d}\Omega \left[ \frac{a^3}{2}\Phi\partial_t\Phi \right]_{t_i}^{t_f}\,.
\label{eq:action_probe}
\end{align}

In the second line, $g_{\rm ind}$ is the round unit three-sphere metric and $\nabla^{S^3}_i$ the associated covariant derivative on the three unit sphere. In the third line, $\Delta_{S^3}$ is the Laplacian on the unit three-sphere. The equations of motion are simply
\begin{equation}\label{eq:Lorentzian_eom_probe}
    {\displaystyle \widehat{\mathcal{K}}_L}\Phi=0 \Rightarrow\ddot{\Phi}+3\frac{\dot{a}}{a}\dot{\Phi} -\frac{1}{a^2}\Delta_{S^3}\Phi=0\,.
\end{equation}
The wavefunction of the probe is a functional of the field configuration $\Phi_f(\Omega):=\Phi(t_f,\Omega)$ on a final hypersurface $t=t_f$ of the Lorentzian region. For the no-boundary background, $t_f$ is the Lorentzian time of the final hypersurface introduced in Section~\ref{subsec:instantons}, related to the final radius by~\eqref{eq:no-boundaryBCs}. 
Given the specified boundary condition $\mathcal{B}_i$, the wavefunction can be expressed as a path-integral,
\begin{equation}\label{eq:wavefunction}
\begin{aligned}
    \Psi_{\mathcal{B}_i}\left[\Phi_f(\Omega)\right] &= \int_{\mathcal{B}_i}^{\Phi(t_f,\Omega)=\Phi_f(\Omega)}\left[D\Phi\right] \exp\Bigg(-\frac{i}{2}\int \mathrm{d}\Omega\int_{\mathcal{C}}  \mathrm{d}t a^3\Phi {\displaystyle \widehat{\mathcal{K}}_L}\Phi +i\int \mathrm{d}\Omega \left[\frac{a^3}{2}\Phi\partial_t\Phi\right]^{t_f}_{\mathcal{B}_i}\Bigg)\\
     &=\mathcal{N}\exp\left(i\int \mathrm{d}\Omega \left[\frac{a^3}{2}\Phi_{\rm cl}\partial_t\Phi_{\rm cl}\right]^{t_f}_{\mathcal{B}_i}\right)\,.
\end{aligned}
\end{equation}
Since the theory is free, the path integral is evaluated on the classical solution $\Phi_{\rm cl}$ in the second equality,\footnote{This procedure does not determine the overall normalization of the wavefunction, which is expressed by a functional determinant.} and therefore reduces to a boundary term. The continuous contour $\mathcal{C}$ specifies the analytic continuation between the Euclidean and Lorentzian portions of the saddle. With the conventions used in~\eqref{eq:wavefunction}, the final point $t_f$ corresponds to a real Lorentzian time. The classical solution is selected by imposing regularity or normalizability at the initial Euclidean end and by analytically continuing the field along $\mathcal{C}$. Different admissible contours may therefore prepare different quantum states. At the semi-classical level, two contours with the same endpoints prepare the same state provided that they are homotopic within a domain in which the on-shell action integrand is holomorphic. 

As previously mentioned, the two constructions differ primarily in the Euclidean geometry used to prepare the state and in the condition imposed at its initial end. In the no-boundary geometry, regularity is imposed at the south pole and the wavefunction reads
\begin{equation}\label{eq:no-boundary}
    \Psi_{\rm NB}[\Phi_f(\Omega)]=\mathcal{N}\exp\left[i\int \mathrm{d} \Omega \frac{a_{\rm NB}^3(t_f)}{2}\Phi_{\rm cl}(t_f,\Omega) \partial_t\Phi_{\rm cl}(t_f,\Omega)\right]\,.
\end{equation}
The quantity obtained by performing such a path-integral is the overlap with the so-called \textit{Euclidean vacuum}/\textit{Bunch--Davies vacuum}.

The ``wineglass" geometry asymptotes to EAdS, and the scale factor $a_{\rm WG}(\tau)$ diverges there. For the path-integral to be well defined, one must select the normalizable mode solution. The wavefunction has formally the same expression as in the no-boundary case
\begin{equation}\label{eq:``wineglass"}
    \Psi_{\rm WG}[\Phi_f(\Omega)]=\mathcal{N}\exp\left[i\int \mathrm{d} \Omega \frac{a_{\rm WG}^3(t_f)}{2}\Phi_{\rm cl}(t_f,\Omega) \partial_t\Phi_{\rm cl}(t_f,\Omega)\right]\,.
\end{equation}
Crucially, the equations of motion are different because the background scale factor is different; see~\eqref{eq:Lorentzian_eom_probe}. We call the state prepared by such a path-integral as the \textit{Euclidean ``wineglass" vacuum}.

Since the spatial slices are $S^3$'s, we expand in hyperspherical scalar harmonics
\begin{equation}\label{eq:scalarharmonics}
\begin{aligned}
\Phi(t,\Omega)&=\sum_{n=1}^{\infty}\sum_{\ell=0}^{n-1}\sum_{m=-\ell}^{\ell}\Phi_{n \ell m}(t)\,Q_{n \ell m}(\Omega)\,,\\
\Delta_{S^3} Q_{n \ell m}(\Omega)&=-k_n^2\,Q_{n \ell m}(\Omega)\,,
\end{aligned}
\end{equation}
where $\{Q_{n \ell m}\}$  is chosen to form an orthonormal basis (see Appendix ~\ref{harmonics}) and $k_n= \sqrt{n^2-1}$ is the comoving momentum on $S^3$. Each mode then satisfies
\begin{equation}\label{eq:EOMPhilor_mode}         
\ddot{\Phi}_{n \ell m}(t)+3\frac{\dot{a}}{a}\,\dot{\Phi}_{n \ell m}(t)
  +\frac{k_n^2}{a^2}\Phi_{n \ell m}(t)=0~.
\end{equation}
Since the complex contour contains both Euclidean and Lorentzian regions, it is also useful to write the mode equation in the Euclidean region. Therefore,~\eqref{eq:EOMPhilor_mode} becomes
\begin{equation}\label{eq:EOMPhieuc_mode}
  \Phi_{n \ell m}''(\tau)+3\frac{a'}{a}\,\Phi_{n \ell m}'(\tau)
  -\frac{k_n^2}{a^2}\Phi_{n \ell m}(\tau)=0\,.
\end{equation}
Isotropy implies that the differential equation for $\Phi_{n \ell m}$ only depends on $n$. We find it useful to rewrite
\begin{equation}\label{eq:expression_in_termsofphistar}
    \Phi_{n \ell m}(t) = \varphi_{n \ell m} \frac{\chi_n(t)}{\chi_n(t_f)}\,,
\end{equation}
where $\varphi_{n\ell m}:=\Phi_{n \ell m}(t_f)$ are the components of the boundary configuration $\Phi_f$, and $\chi_n(t)$ solves the mode equation and is fixed by the following conditions\footnote{The second condition can be relaxed, but we find it useful in practice to fix this normalization. Usually, the modes are normalized so that their Klein-Gordon norm is fixed to $1$. But, since we do not know yet if the Klein-Gordon product is an inner product when restricted to positive frequency modes for the ``wineglass" proposal, we cannot fix this normalization. See in particular~\eqref{eq:KGmode} and~\eqref{eq:powerspectrum_and_KG}.}: 
\begin{align*}
\text{(i)}\quad &\chi_n \text{ is regular/normalizable at the Euclidean endpoint} \\
&\text{(so either the south pole or the EAdS boundary).} \\
\text{(ii)}\quad &\lim_{t\to\infty}\chi_n(t)=1.
\end{align*}
We emphasize that the physical boundary configuration $\Phi_f(\Omega)$ is required to be real, while the saddle asymptoting to it is generically complex. Using orthonormality of the hyperspherical harmonics, the wavefunction~\eqref{eq:wavefunction} factorizes as a consequence of isotropy
\begin{equation}
    \Psi[\{\varphi_{n \ell m}\}]= \mathcal{N}\prod_{n=1}^{\infty}\prod_{\ell=0}^{n-1}\prod_{m=-\ell}^{\ell}\Psi_{n \ell m}[\varphi_{n \ell m}]\,,
\end{equation}
with
\begin{equation}
    \Psi_{n \ell m}[\varphi_{n \ell m}]= \exp\left[i\frac{|\varphi_{n \ell m}|^2}{2}a^3(t_f)\frac{\partial_t\chi_n(t_f)}{\chi_n(t_f)}\right]\,.
\end{equation}
We now introduce the variable $\mathcal{W}_n(t)=-ia^3(t)\frac{\partial_t \chi_n(t)}{\chi_n(t)}$ which solves a Riccati equation without linear term
\begin{equation}\label{eq:Riccati_W}
    \dot{\mathcal{W}}_n = i \left[a k_n^2 -\frac{\mathcal{W}_n^2}{a^3}\right]\,.
\end{equation}
The wavefunction takes a simple form in terms of the latter variable
\begin{equation}\label{eq:final_general}
     \Psi_{n \ell m}[\varphi_{n \ell m}] = \exp\left[-\frac{|\varphi_{n \ell m}|^2}{2}\mathcal{W}_n(t_f)\right]\,.
\end{equation}
The most basic observable of interest is the equal-time two-point function of the harmonic modes, also known as the power spectrum. On the final hypersurface, the modes are uncorrelated Gaussian variables with variance
\begin{equation}\label{eq:power_spectrum_1}
      \mathcal{P}(n;t_f) :=\langle |\varphi_{n \ell m}|^2\rangle=\frac{1}{2\Re\left[\mathcal{W}_n(t_f)\right]}\,.
\end{equation}
Since $t_f$ is arbitrary, the same result holds on any slice of the Lorentzian region. From now on we therefore denote the time of the final hypersurface simply by $t$, and write
\begin{equation}\label{eq:power_spectrum_t}
    \langle \Phi_{n \ell m}(t)\, \Phi^\star_{n' \ell' m'}(t) \rangle = \mathcal{P}(n;t)\, \delta_{nn'}\delta_{\ell\ell'}\delta_{mm'}\,, \qquad
    \mathcal{P}(n;t)=\frac{1}{2\Re\left[\mathcal{W}_n(t)\right]}\,.
\end{equation}
We also introduce the \textit{dimensionless} power spectrum \footnote{To connect with the standard cosmological convention, recall that in a spatially flat universe the scalar perturbation is expanded as $\Phi(\mathbf{x})=\int \frac{{\rm d}^3k}{(2\pi)^3}\Phi_{\mathbf{k}}e^{i\mathbf{k}\cdot\mathbf{x}}$, with $\langle\Phi_{\mathbf{k}}\Phi_{\mathbf{k}'}\rangle=(2\pi)^3\delta^{(3)}(\mathbf{k}+\mathbf{k}')\mathcal{P}_{\Phi}(k)$. The equal-point variance is therefore $\langle\Phi^2(\mathbf{x})\rangle=\int {\rm d}\ln k\,\frac{k^3}{2\pi^2}\mathcal{P}_{\Phi}(k)$, which motivates the dimensionless power spectrum $\Delta_{\Phi}^2(k)=\frac{k^3}{2\pi^2}\mathcal{P}_{\Phi}(k)$. In a closed universe the spectrum is discrete rather than continuous. Scalar harmonics on the unit $S^3$ satisfy $\Delta_{S^3}Q_{n\ell m} = -(n^2-1)Q_{n\ell m}$, so that the analogue of the comoving wavenumber is $k_n=\sqrt{n^2-1}$. Consequently, $\langle\Phi^2(t_f,\Omega)\rangle=\sum_n \frac{n^2}{2\pi^2}\mathcal P(n;t_f)$. Using ${\rm d}n/{\rm d}\ln k=(n^2-1)/n$, the corresponding power per logarithmic interval is $\left(\Delta^{\Phi}_n\right)^2(t)=\frac{n(n^2-1)}{2\pi^2}\mathcal P(n;t)$.  In the large-$n$ limit, $k_n\simeq n$ and the usual flat-space expression $k^3 \mathcal{P}(k)/(2\pi^2)$ is recovered.}
\begin{equation}
    \left(\Delta_{n}^{\Phi}\right)^2(t) = \frac{n(n^2-1)}{2\pi^2}\mathcal{P}(n;t)\,.
\end{equation}
We observe that the power spectrum is completely determined by the Riccati quantity $\mathcal{W}_n(t)$. For $\Re(\mathcal{W}_n(t))>0$, the wavefunction is Gaussian suppressed and the variance is given by the previous formula. Conversely, for $\Re(\mathcal{W}_n(t))<0$, the wavefunction is inverse-Gaussian and non-normalizable. This signals an instability. Moreover, we introduce the Klein-Gordon sesquilinear product for the FLRW metric
\begin{equation}\label{eq:KG_def}
    \left(\chi_1,\chi_2\right)_{\rm KG}:=-i\int_{S^3}\rd\Omega \,a^3\left(\chi_1\partial_t\chi_2^\star-\chi_2^\star\partial_t\chi_1\right)\,.
\end{equation}
For solutions of the Klein-Gordon equation, the integral is independent of the $t$-slice considered. For the mode $\chi_n$, the conservation of the quadratic form is analogous to the conservation of the Wronskian associated to the mode equation~\eqref{eq:EOMPhilor_mode}
\begin{equation}\label{eq:KGmode}
    \left(\chi^\star_n Q_{n \ell m},\chi_{n'}^{\star} Q_{n' \ell' m'}\right)_{\rm KG}=\delta_{n n'}\delta_{\ell \ell '}\delta_{m m'}\times2a^3\Im(\chi_n^\star\partial_t\chi_n) \,,
\end{equation}
where we used orthonormality of the hyperspherical harmonics. Here, $\chi_n^\star$ is the solution of the mode equation which, on the Lorentzian section, is the complex conjugate in Lorentzian of the solution $\chi_n$ previously defined. Note that for the no-boundary proposal, complex conjugation acts as a parity transformation in Euclidean time, $\chi^\star_n(\tau) = (-1)^{n-1}\chi_n(-\tau)$ (see~\ref{subsec:noboundary} and in particular~\eqref{closedform})\footnote{This is due to our particular choice of normalization but one can freely rescale $\chi_n \to e^{i\pi\frac{n-1}{2}}\chi_n$.}. For the ``wineglass" proposal, this is not true because the scale factor in the Lorentzian region is not the analytic continuation of the scale factor in the Euclidean region.

Using the particular normalization of $\chi_n$ given above and~\eqref{eq:power_spectrum_1},~\eqref{eq:KGmode}, one easily finds 
\begin{equation}\label{eq:powerspectrum_and_KG}
\begin{aligned}
    \left(\chi^\star_n Q_{n \ell m},\chi_{n'}^{\star} Q_{n' \ell' m'}\right)_{\rm KG}&=\frac{\delta_{n n'}\delta_{\ell \ell '}\delta_{m m'}}{\mathcal{P}(n;\infty)}\,,\\
    \mathcal{P}(n;t) &= |\chi_n(t)|^2 \mathcal{P}(n;\infty) \,,
\end{aligned}
\end{equation}
where $\mathcal{P}(n;\infty):=\lim_{t\to\infty}\mathcal{P}(n;t)$ is the late-time power spectrum.
The first equality shows that evaluating the power spectrum allows one to determine whether or not the Klein-Gordon sesquilinear form is an inner product. In particular, instabilities (negative power spectrum) lead to ghosts (negative-norm states) and divergences of the power spectrum lead to zero-norm states.
Using the addition theorem on $S^3$, we can express the equal-time two-point function in position space (see equation~(52) in~\cite{WenAvery1985} for instance)\footnote{This sum is formal since the $j=1$ term might be ill-defined due to IR divergences (see subsection~\ref{subsec:homogeneous_sector}).}
\begin{equation}\label{eq:hypersherical_sum}
    \langle \Phi(t,\Omega_1)\Phi(t,\Omega_2) \rangle = \sum_{j=1}^{\infty}\frac{j}{2\pi^2}\frac{\sin(j\sigma)}{\sin(\sigma)}\mathcal{P}(j;t)\,,
\end{equation}
where $\sigma$ is the geodesic angle between $\Omega_1$ and $\Omega_2$.

We now examine in detail the relation between the power spectrum and the behaviour of the solution $\chi_n$. The equation~\eqref{eq:EOMPhilor_mode} can be solved order by order in $\exp(-Ht)$. Regardless of whether we adopt the no-boundary or ``wineglass'' proposal, at late Lorentzian times the two independent constant/decaying solutions behave as
\begin{equation}
    \begin{cases}
   \displaystyle  \chi_{n,-}(t) = 1+ 2\frac{k_n^2}{\gamma^2  }e^{-2Ht} + \mathcal{O}(e^{-4Ht})\,,
\\[0.3cm]
   \displaystyle  \chi_{n,+}(t) = e^{-3Ht} + \mathcal{O}(e^{-5Ht})\,.
\end{cases}
\label{eq:leadingbehavior_massless}
\end{equation}
On general grounds, we can then express $\chi_n$ in terms of the two independent real solutions at infinity $\chi_{n,\pm}$ whose leading behaviours are given just above
\begin{equation}\label{eq:phistar}
    \chi_n(t)=\chi_{n,-}(t)+\Gamma_n\chi_{n,+}(t)\,,
\end{equation}
where the complex connection coefficient $\Gamma_n$ encodes the state. The expansion of $\mathcal{W}_n(t)$ at late times using~\eqref{eq:ansatzs_scalefactor},~\eqref{eq:final_general} and~\eqref{eq:leadingbehavior_massless},  determines the wavefunction,
\begin{multline}
    \Psi_{n \ell m}[\varphi_{n \ell m}]=\exp\Bigg[\,\frac{3\,|\varphi_{n \ell m}|^2}{16H^2}\,\gamma^3\Im(\Gamma_n)\\-i\,\left(\frac{a(t)\,(n^2-1)}{2H}+\frac{3 \gamma^3 \Re(\Gamma_n)}{16H^2}\right)|\varphi_{n \ell m}|^2 + \mathcal{O}((a(t)H)^{-1})\Bigg]\,.
\label{eq:wave_fun}
\end{multline}
In addition, using~\eqref{eq:powerspectrum_and_KG},~\eqref{eq:leadingbehavior_massless} and~\eqref{eq:phistar}, the power spectrum is found to be
\begin{equation}\label{eq:formulapowerspectrum}
    \mathcal{P}(n;t)=\mathcal{P}(n;\infty)\left[1+\left(\frac{k_n}{a(t)H}\right)^2 + \mathcal{O}\left(\frac{1}{(a(t)H)^{3}}\right)\right]\,, \quad \mathcal{P}(n;\infty) = -\frac{4H^2}{3\gamma^3\,\Im\left(\Gamma_n\right)}\,.
\end{equation}
Hence, fluctuations freeze rapidly after they cross the horizon defined by the condition
\begin{equation}\label{eq:horizon}
    \frac{k_n}{a(t_{\star}(n))H} =1\,, \qquad t_\star(n) : \text{horizon crossing time for the $n$-th mode.}
\end{equation}

Importantly, one cannot consistently impose that the solution $\chi_n$ be real at all points of the complex contour, because at $\tau=t=0$, the point where we glue the Euclidean manifold to the Lorentzian one, the gluing conditions read 
\begin{equation}\label{eq:gluing_condition}
\chi_n(0^-,\Omega)=\chi_n(0^+,\Omega)~, \quad \frac{\mathrm{d}\chi_n}{\mathrm{d}t}\Bigg|_{t = 0^+}=\pm i\frac{\mathrm{d}\chi_n}{\mathrm{d}\tau}\Bigg|_{\tau = 0^-}~. 
\end{equation}
The choice $\pm$ corresponds to the two possible analytic continuations $t = \mp i\tau$. The sign of the power spectrum crucially depends on this choice. Recall from~\ref{subsec:instantons} that the sign of the analytic continuation $t=\pm i\tau$ is inherited from the background. There are two classes of instantons which differ by their sign in the analytic continuation, and this sign crucially affects the power spectrum as we shall discuss in the next subsections.

The leading divergent phase of the late-time wavefunction is local and universal (it does not depend on the choice of the quantum state and as such can be qualified as a classical contribution), being fixed by the asymptotic de Sitter geometry. The finite phase and the power spectrum, by contrast, depend on the state through $\Gamma_n$. It is worth emphasizing that, in this quantum-cosmological construction, these finite state-dependent contributions retain information about the full history of the saddle. The classical field interpolates between a Euclidean region, where regularity or normalizability conditions are imposed, and a Lorentzian region. Analytic continuation between the two regions generically forces the classical solution to become complex along the contour. The resulting complex connection coefficient $\Gamma_n$ therefore encodes how the Euclidean preparation of the state is transmitted into the late-time Lorentzian wavefunction.

It remains to obtain $\Gamma_n$ or to find the asymptotic behavior of the Riccati variable (see~\eqref{eq:formulapowerspectrum} and~\eqref{eq:power_spectrum_1}). In the next subsection, we will review the case of the no-boundary proposal/pure de Sitter for which we can derive exact analytical results. In the case of the half-wormhole ``wineglass", the equations are Fuchsian equations with four or five regular singularities. The connection problem will be solved numerically and analytically in the large $n$ limit by WKB matching. Exact results will be provided for the homogeneous mode.

\subsection{Review of the no-boundary proposal results}\label{subsec:noboundary}
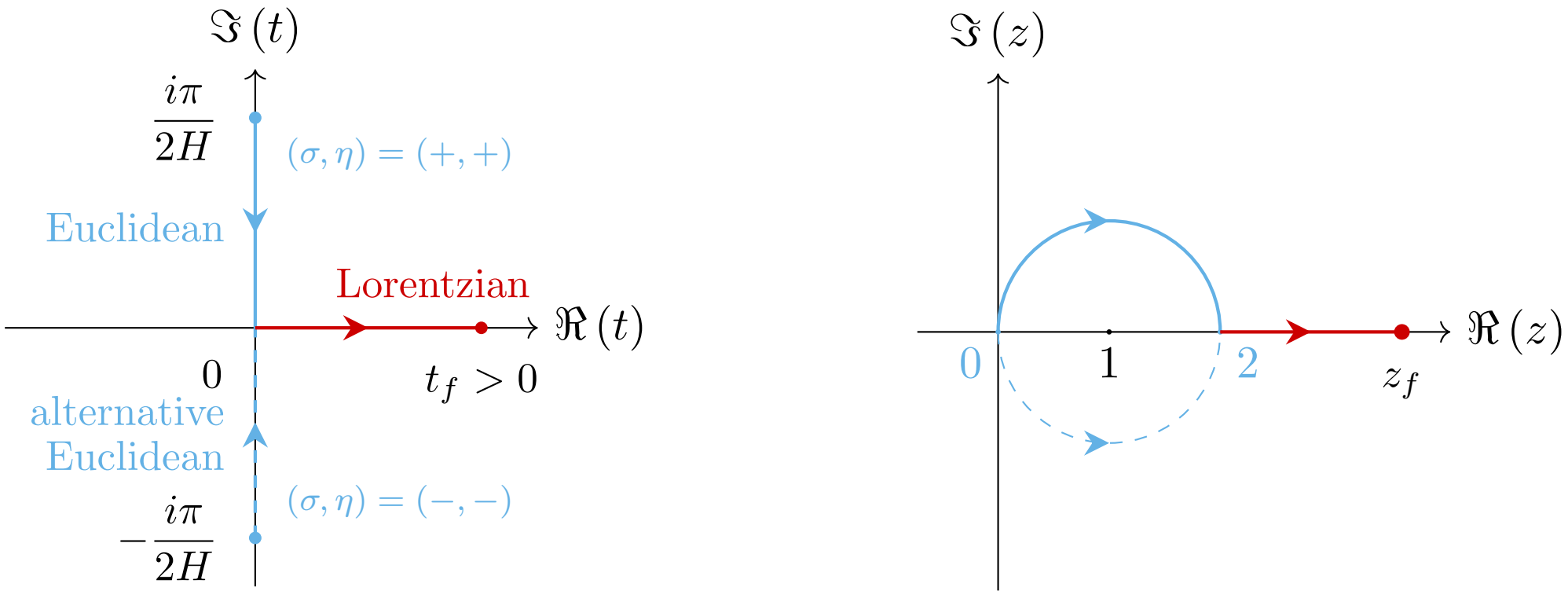
\begin{figure}[t]
\centering
\begin{subfigure}[c]{0.45\textwidth}
\centering

\begin{tikzpicture}[
    scale=0.68,
    baseline=(current bounding box.center),
    mid arrow/.style={
        postaction={
            decorate,
            decoration={
                markings,
                mark=at position 0.5 with
                {\arrow{Stealth[length=6pt,width=6pt]}}
            }
        }
    }
]

\pgfdeclareradialshading{inflationellipse}{\pgfpoint{0cm}{0cm}}{
  color(0cm)=(red4!80);
  color(0.6cm)=(orange!40);
  color(0.9cm)=(yellow!10)
}

\draw[->] (-3.1,0) -- (3.5,0)
node[right] {$\Re\,(t)$};

\draw[->] (0,-3.2) -- (0,3.2)
node[above] {$\Im\,(t)$};

\draw[
    thick,
    cornflowerblue,
    postaction={
        decorate,
        decoration={
            markings,
            mark=at position 0.55 with
            {\arrow{Stealth[length=6pt,width=6pt]}}
        }
    }
]
(0,2.6) -- (0,0);

\draw[
    thick,
    cornflowerblue,
    dashed,
    postaction={
        decorate,
        decoration={
            markings,
            mark=at position 0.55 with
            {\arrow{Stealth[length=6pt,width=6pt]}}
        }
    }
]
(0,-2.6) -- (0,0);

\draw[
    thick,
    red4,
    mid arrow
]
(0,0) -- (2.8,0);

\fill[cornflowerblue] (0,2.6) circle (2.2pt);
\fill[cornflowerblue] (0,-2.6) circle (2.2pt);
\fill[red4] (2.8,0) circle (2.2pt);

\node[left=5pt] at (0,2.6)
{\small $\displaystyle \frac{i\pi}{2H}$};

\node[left=5pt] at (0,-2.6)
{\small $\displaystyle -\frac{i\pi}{2H}$};

\node[below=5pt] at (2.8,0)
{\small $t_f>0$};

\node[below left=4pt] at (0,0)
{\small $0$};

\node[cornflowerblue,left] at (-0.18,1.25)
{\small Euclidean};

\node[cornflowerblue,left,align=right] at (-0.18,-1.30)
{\small alternative\\[-1mm]\small Euclidean};

\node[red4,above] at (2.2,0.18)
{\small Lorentzian};

\node[cornflowerblue,right] at (0.18,2.15)
{\scriptsize $(\sigma,\eta)=(+,+)$};

\node[cornflowerblue,right] at (0.18,-2.15)
{\scriptsize $(\sigma,\eta)=(-,-)$};

\end{tikzpicture}

\end{subfigure}
\hfill
\begin{subfigure}[c]{0.53\textwidth}
\centering

\begin{tikzpicture}[
    scale=0.68,
    baseline=(current bounding box.center),
    mid arrow/.style={
        postaction={
            decorate,
            decoration={
                markings,
                mark=at position 0.5 with
                {\arrow{Stealth[length=6pt,width=6pt]}}
            }
        }
    }
]

\pgfdeclareradialshading{inflationellipse}{\pgfpoint{0cm}{0cm}}{
  color(0cm)=(red4!80);
  color(0.6cm)=(orange!40);
  color(0.9cm)=(yellow!10)
}

\draw[->] (-1,0) -- (5.6,0)
node[right] {$\Re\,(z)$};

\draw[->] (0,-3.2) -- (0,3.2)
node[above] {$\Im\,(z)$};

\begin{scope}[scale=1.25]

  \draw[cornflowerblue,thick,mid arrow] 
    (0,0) arc[start angle=180,end angle=0,radius=1.1];
  \draw[cornflowerblue,dashed,mid arrow] 
    (0,0) arc[start angle=180,end angle=360,radius=1.1];

  \filldraw[cornflowerblue] (0,0) circle (0.5pt) node[below left] {$0$};
  \filldraw[cornflowerblue] (2.2,0) circle (0.5pt) node[below right] {$2$};

  \filldraw (1.1,0) circle (0.5pt) node[below] {$1$};

\draw[
    thick,
    red4,
    mid arrow
]
(2.2,0) -- (4,0);

\fill[red4] (4,0) circle (2.2pt);
\node[below=5pt] at (4,0)
{\small $z_f$};

\end{scope}
\end{tikzpicture}
\end{subfigure}
\caption{
\emph{Left:} The solid contour is a representative contour in the complex $t$ plane for the $(\sigma =1, \eta =1 )$ instanton contributing to the Hartle-Hawking wavefunction. The dashed contour is a representative for the Vilenkin (tunnelling) instanton $(\sigma =-1, \eta =-1)$. 
\emph{Right:} Corresponding contours in the $z=1 + e^{2t}$ plane.}
\label{fig:no-boundary-contour_and_z}
\end{figure}

In this section we review the known results for the no-boundary proposal which amounts to quantum field theory on an exact de Sitter background. Further details can be found in~\cite{Bousso:2001mw,Lehners:2023yrj,Mottola:1984ar,Maldacena:2024uhs,Wada:1986uy,Allen:1985ux,Birrell:1982ix,Akhmedov:2013vka}. 

According to the no-boundary proposal, the geometry giving rise to a pure de Sitter universe (with a fixed cosmological constant) is given by the scale factor $a_{\rm NB}(\tau)=\frac{1}{H}\cos(H\tau)=\frac{1}{H}\cosh(Ht)$ as reviewed in the previous section. In our convention, the south pole corresponds to $\tau=-\frac{\pi}{2H}$ (see Fig.~\ref{fig:no-boundary-contour_and_z}). Our starting point is the mode equation of a massive scalar field, which we write in Lorentzian time (we temporarily set $H=1$ and we work in $d+1$ bulk dimensions with spherical transverse $d$-dimensional slices)
\begin{equation}\label{eq:EOMPhilor_mode_general_d}
\ddot{\chi}_n+d\,\tanh(t)\,\dot{\chi}_n+\left(M^2+\frac{(n-1)(n+d-2)}{\cosh^2(t)}\right)\chi_n=0~.
\end{equation}
With the change of variable $z=1+e^{2t}$, the equation can be put in the form of a Fuchsian equation with three regular singular points,
\begin{equation}\label{eq:eqforz}
    \frac{\rd^2\chi_n}{\rd z^2}+\frac{1}{z-1}\left(\frac{d}{2}+1-\frac{d}{z}\right)\frac{\rd\chi_n}{\rd z}+\left[\frac{\frac{M^2}{4}z^2+(n-1)(n+d-2)(z-1)}{z^2(z-1)^2}\right]\chi_n=0 \, .
\end{equation}
One can check that in these coordinates, the characteristic exponents at $z=\infty$ defined by the behaviour $z^{-\rho_{\pm}}$ are given by  $\rho_{\pm}=\frac{\Delta_\pm^{\text{dS}}}{2}$ with $\Delta^{\text{dS}}_{\pm} :=\frac{d}{2}\pm\nu$ and $\nu$ defined below. In particular, the presence of a logarithmic term in the asymptotic expansion depends on whether the difference of the exponents,
\begin{equation}
    \frac{\Delta_+^{\text{dS}}-\Delta_-^{\text{dS}}}{2}=\nu=\sqrt{\frac{d^2}{4}-M^2}\,,
\end{equation}
is an integer.
This is the analogue of the Fefferman-Graham resonance condition~\cite{Fefferman:2007rka,deHaro:2000vlm,Skenderis:2002wp}. For a massless scalar field, the difference is an integer only for even $d$. It is also relevant to note the characteristic exponents at $z=0$ (the south-pole), which are $n-1$ and $-(n+d-2)$. Crucially, the second one is negative for all $n \geq 1$.
For the wavefunction to be well-defined, this second possibility has to be discarded. Thus, the regularity condition at the south-pole restricts the space of solutions to a one-dimensional space. Regular solutions at the south pole are proportional to 
\begin{equation}
    \chi_n(z) \propto (z-1)^{\frac{1}{2}\Delta_+^{\text{dS}}}z^{n-1} \times {}_2F_1(n-1+\frac{d}{2},n-1+\frac{d}{2}+\nu,2n-2+d;z)\,.
\end{equation}
To recover the solution at late times, we use the connection formula for hypergeometric functions, which gives
\begin{equation}
    \begin{aligned}
        &\chi_n(t)\propto ~e^{\Delta_+^{\text{dS}}t}(1+e^{2t})^{n-1} e^{-2(n-1+\frac{d}{2})t}~\times \Bigg[{}_2F_1\left(n-1+\frac{d}{2},n-1+\frac{d}{2}-\nu,1-\nu;-e^{-2t}\right)
        \\&+\frac{\Gamma(n-1+\frac{d}{2}+\nu)\Gamma(-\nu)}{\Gamma(n-1+\frac{d}{2}-\nu)\Gamma(\nu)}(1-z(t))^{-\nu}{}_2F_1\left(n-1+\frac{d}{2}+\nu,n-1+\frac{d}{2},1+\nu;-e^{-2t}\right)\Bigg]~.
    \end{aligned}
\end{equation}

We now focus on the case of a massless scalar field in $d+1=4$ dimensions $(\nu=d/2=3/2~,~\Delta_+^{\text{dS}}=d=3)$. One then finds that the regular solution at the south pole satisfying $\underset{t\to \infty}{\lim}\chi_n (t) =1$ is
\begin{equation}
    \begin{aligned}
         \chi_n(t)= &~ (1+e^{-2t})^{n-1}~\times \Bigg[{}_2F_1\left(\frac{1}{2}+n,n-1,-\frac{1}{2};-e^{-2t}\right)\\
         &+\frac{8}{3}n(n^2-1)(1-z(t))^{-\frac{3}{2}}{}_2F_1\left(2+n,\frac{1}{2}+n,\frac{5}{2};-e^{-2t}\right)\Bigg]~.
    \end{aligned}
\end{equation}
This expresses the Euclidean-vacuum mode in terms of Mottola ``in" and ``out" states~\cite{Allen:1985ux,Bousso:2001mw}\footnote{An interesting observation is that, in even spatial dimensions, the appearance of a logarithmic term in the asymptotic expansion of the scalar field is associated with a matter contribution to the conformal anomaly in the expectation value of the boundary stress tensor~\cite{Skenderis:2002wp,deHaro:2000vlm}. Curiously, it is also in even spatial dimensions that the in- and out-vacua coincide. This coincidence raises the possibility of a deeper connection between the absence of particle production and the presence of a conformal anomaly.}. Finally, it remains to choose the appropriate branch for $(1-z(t))^{-\frac{3}{2}}$ depending on the contour. The function being double-valued in the complex z-plane, there are two inequivalent classes of contours (see Fig.~\ref{fig:no-boundary-contour_and_z}). The standard solid contour corresponds to rotating $t=-i\t$. As $t$ runs over this contour, z describes an upper semi-circle in the positive part of the complex plane. Thus, one picks up a factor of $\exp(-\frac{3}{2}(-i\pi))=-i$. The opposite happens for the other contour. The final solution $\chi_n$ reads
\begin{equation}
    \begin{aligned}
         \chi_n(t)= &~ (1+e^{-2t})^{n-1}~\times \Bigg[{}_2F_1\left(\frac{1}{2}+n,n-1,-\frac{1}{2};-e^{-2t}\right)
\\
         &\mp i\frac{8}{3}n(n^2-1)e^{-3t}{}_2F_1\left(2+n,\frac{1}{2}+n,\frac{5}{2};-e^{-2t}\right)\Bigg]\,,
    \end{aligned}
\end{equation}
where the upper ($-$) sign corresponds to the solid contour and the lower ($+$) sign to the dashed contour. From~\eqref{eq:phistar} and~\eqref{eq:formulapowerspectrum}, we can directly extract the power spectrum at infinity (we re-establish the $H$-dependence)
\begin{equation}\label{eq:power_spectrum_BD}
    \mathcal{P}_{\rm BD}(n; \infty)=\pm \frac{H^2}{2n(n^2-1)}\,,
\end{equation}
with the same ordering of signs. Note that $\mathcal{P}_{\rm BD}(n;t)$ is the power spectrum in the Euclidean (Bunch--Davies) vacuum on the closed slicing, which is fixed by regularity of the Euclidean geometry.

The first continuation gives Gaussian-suppressed fluctuations, whereas the opposite continuation gives an inverse Gaussian. Although the latter contour is sometimes associated with a naive path-integral implementation of the tunnelling proposal, it should not automatically be identified with Vilenkin’s original tunnelling wavefunction. In the Wheeler–DeWitt formulation, the tunnelling boundary condition acts primarily on the homogeneous background branch, while regularity of the perturbative wavefunction independently selects the vacuum and Gaussian-suppressed fluctuations. The relation between the two descriptions depends on the boundary terms and perturbative boundary conditions used in defining the gravitational path integral. For further details regarding this question, see~\cite{Vilenkin:1987kf,Lehners:2023yrj,Vilenkin:2018dch,Vilenkin:2018dch}. In particular, note that we consider a scalar field satisfying Dirichlet boundary conditions while the authors in~\cite{Vilenkin:2018dch} argue that Robin boundary conditions for the scalar field should be imposed at the initial Euclidean endpoint so that perturbations are suppressed for the Vilenkin instanton. In what follows, we will thus assume that the chosen contour is the solid one such that $t=-i\tau$ with $\tau<0$ in the Euclidean region. We also recover the expected scale invariance of the power spectrum. The \textit{dimensionless} power spectrum in pure de Sitter reads
\begin{equation}\label{eq:dimensionless_Eucidean_spectrum}
    \left(\Delta^{\Phi, {\rm BD}}_n\right)^2(\infty)= \frac{H^2}{4\pi^2}\,, \qquad n\geq 2\,.
\end{equation}

\begin{figure}[t!]
\begin{center}
\includegraphics[width=\textwidth]{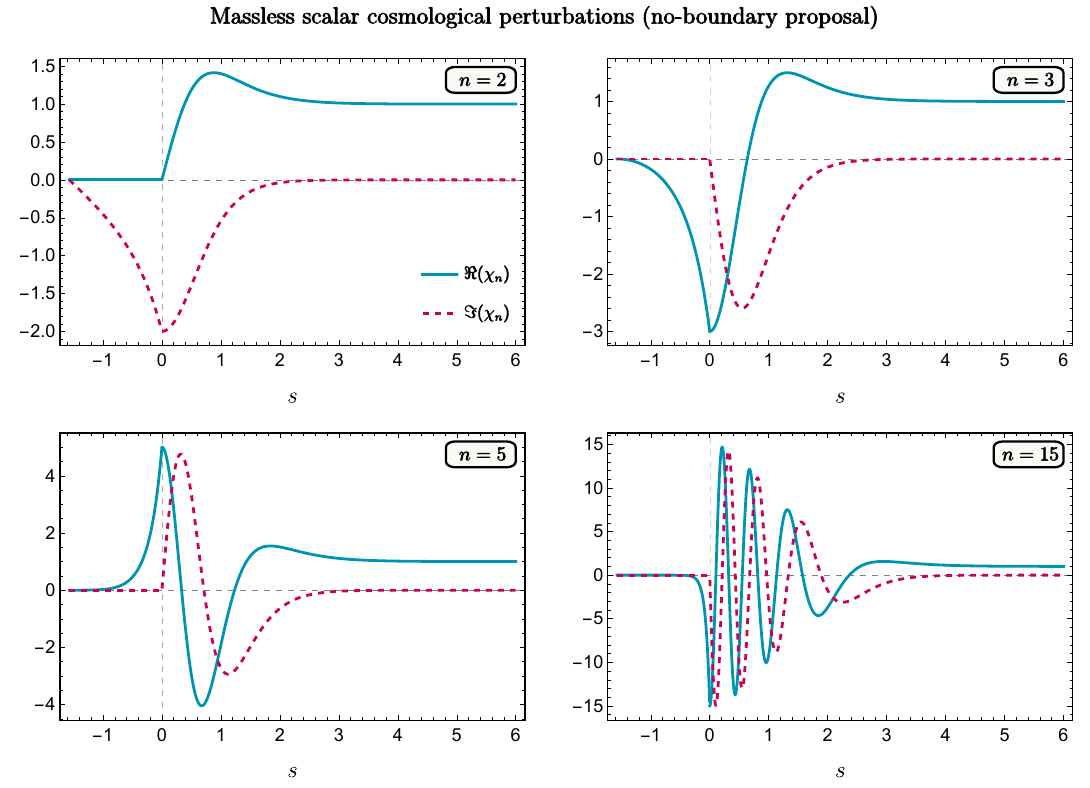}
\end{center}
\caption{Massless scalar cosmological perturbations for different angular momenta $n=2,3,5,15$ in the context of the no-boundary proposal. The complex time contour is chosen as $s=\tau$ for $s<0$ and $s=t$ for $s>0$. Parameters used are $M=0$ and $H=1$.}
\label{fig:scale_f}
\end{figure}

We end this part by noting that in the massless case, the ODE~\eqref{eq:EOMPhilor_mode_general_d} admits exact algebraic solutions. In particular the regular solution $\chi_n$ with $\underset{t\to \infty}{\lim}\chi_n = 1$ (for $d=3$) reads, on the usual principal branch,
\begin{equation}\label{closedform}
    \begin{aligned}
        \chi_n=\frac{(1+i\,\sinh(Ht))^{\frac{n-1}{2}}(i\sinh(Ht)-n)}{(i\,\sinh(Ht)-1)^{\frac{n+1}{2}}}\,\,, \qquad |\chi_n|^2 = 1 + \left(\frac{k_n}{a_{\rm NB} H} \right)^2\,.
    \end{aligned}
\end{equation}
This solution corresponds to damped oscillations, whose number increases with the angular momentum $n$ (see Fig.~\ref{fig:scale_f}). Using~\eqref{eq:powerspectrum_and_KG} and~\eqref{closedform}, one easily finds the power spectrum at time $t$ to be
\begin{equation}
    \mathcal{P}_{\rm BD}(n;t) = \frac{H^2}{2n(n^2-1)}\left[1+\left(\frac{k_n}{a_{\rm NB}H}\right)^2\right]  \,,
\end{equation}
which is the analogue of the flat-slicing Bunch–Davies result, $\frac{H^2}{2k^3}\left(1+k^2\eta^2\right)$, with conformal time $|\eta|=1/(aH)$.

\paragraph{Power spectrum for $\alpha$-vacua}
In de Sitter spacetime, there exists a one-parameter family of de Sitter invariant vacua for massive excitations~\cite{Allen:1985ux,Chernikov:1968zm,Mottola:1984ar,Miller:2025jbz}. Compared to the Euclidean vacuum, they represent homogeneous squeezed states. They can thus be obtained by momentum-independent Bogoliubov transformations of the Euclidean vacuum. For the massless field considered here, there is no de-Sitter invariant vacuum (see Appendix~\ref{appendix:hom}), and the transformation below should be understood as defining a formal family of states for the inhomogeneous modes $n \geq2$. Let an $\alpha$ Bogoliubov transformation be
\begin{equation}
    \chi^{(\alpha)}_n(t) = e^{-\alpha}\left[\cosh(\alpha)\chi_n(t) +\sinh(\alpha) \chi_n^{\star}(t)\right]\,,
\end{equation}
with $\alpha \in [0,\infty)$. $\alpha=0$ is the Euclidean vacuum. The associated power spectrum is
\begin{equation}\label{eq:alpha-vacua_power_spectrum}
\begin{aligned}
    \mathcal{P}_\alpha(n;t)&=\frac{\left(e^{\alpha}H\right)^2}{2n(n^2-1)} \left[1+\left(\frac{k_n}{a_{\rm NB}H}\right)^2\right]
    \left[1-\left(1-e^{-4\alpha}\right)\sin^2\left(\arg\chi_n(t)\right)\right] 
\\
    & =\frac{\left(e^{\alpha}H\right)^2}{2n(n^2-1)} \left[1+\left(\frac{k_n}{a_{\rm NB}H}\right)^2+\mathcal{O}\left(\left(\frac{k_n}{a_{\rm NB}H}\right)^6\right)\right]\,.
\end{aligned}
\end{equation}
Note that an observer sitting at the end of inflation and measuring the power spectrum cannot distinguish the two vacua since the momentum dependence is the same. The $\alpha$ parameter has the effect of shifting the \textit{measured} prefactor $H \to e^{\alpha}H$. 

\subsection{Fluctuations in the half-wormhole  ``wineglass" geometry} \label{subsec:wineglass_perturbations}

\begin{figure}[t!]
\centering
\begin{tikzpicture}

\path[fill=cyan!10, opacity=0.25]
  (-7.1,0)
  arc[start angle=180,end angle=270,x radius=1,y radius=3] 
  .. controls (-4.85,-2) and (-3.25,-0.8) .. (-0.5,-0.8)
  .. controls (0.5,-0.8) and (1.35,-1.95) .. (2,-2)     
  arc[start angle=-90,end angle=-270,x radius=0.6,y radius=2]
  .. controls (1.35,1.95) and (0.5,0.8) .. (-0.5,0.8)
  .. controls (-3.25,0.8) and (-4.85,2) .. (-6.1,3)
  arc[start angle=90,end angle=180,x radius=1,y radius=3]
  -- cycle;

\path[fill=red, opacity=0.08]
  (1.4,0)
  arc[start angle=180,end angle=-90,x radius=0.6,y radius=2] 
  .. controls (3.5,-2) .. (6.1,-3)                    
  arc[start angle=-90,end angle=90,x radius=1,y radius=3]  
  .. controls (3.5,2) .. (2,2)                        
  arc[start angle=90,end angle=180,x radius=0.6,y radius=2]  
  -- cycle;


\pgfdeclareradialshading{inflationellipse}{\pgfpoint{0cm}{0cm}}{
  color(0cm)=(red4!80);
  color(0.6cm)=(orange!40);
  color(0.9cm)=(yellow!10)
}
\shade[shading=inflationellipse, opacity=0.6] (2,0) ellipse (0.6 and 2);

\draw[->] (-6,0) -- (6.2,0);

\filldraw[fill=navyblue] (-6,0) circle (2pt) node[below] {$\begin{array}{c} \color{navyblue}{\eta_E \to 0}\\ \tau \to -\infty\end{array}$};
\filldraw[fill=red4] (2,0) circle (2pt);
\filldraw[fill=red4] (6,0) circle (2pt) node[below] {$\begin{array}{c} \color{red4}{\eta_L \to 0} \\ t \to +\infty \end{array}$};

\draw[thick, red4, decorate, 
      decoration={text along path, text={Lorentzian evolution}, text align=center, text color=red4}] 
      (2,2.1) .. controls  (3.5,2.1) .. (6,3.1);
\draw[thick, navyblue, decorate, 
      decoration={text along path, 
                  text={Euclidean past}, 
                  text align=center,
                  text color=navyblue}] 
      (-5.9,3.1) .. controls (-4.85,2.1) and (-3.25,0.9) .. (-0.5,0.9);
\draw[thick, navyblue, decorate,
      decoration={
      text along path,
                  text={EAdS boundary},
                  text align=center,
                  text color=navyblue, reverse path, raise=3.5pt}
                ] 
       (-6,3) .. controls (-7.4,2.8) and (-7.4,-2.8)  .. (-6,-3);
\draw[thick, red4, decorate,
      decoration={
      text along path,
                  text={Inflation},
                  text align=center,
                  text color=red4
                   ,  raise=3pt
                  }
                ] 
       (2,2) .. controls (2.8,1.8) and (2.8,-1.8)  .. (2,-2);

\node[above] at (-4,0.5) {\Large\color{cornflowerblue}{I}};
\node[above] at (0.7,0.5) {\Large\color{navyblue}{II}};

\node[below] at (2.2,-2.2) {$t =0 = \tau$};


\draw[->, decorate, decoration={snake, amplitude=0.4mm, segment length=3mm}, thick, navyblue] (-5,-1) -- (-4,-1) node[midway, above] {$\chi_{n}(\tau)$};
\draw[->, decorate, decoration={snake, amplitude=0.4mm, segment length=3mm}, thick, navyblue] (-5,-1.3) -- (-4,-1.3);

\draw[->, decorate, decoration={snake, amplitude=0.4mm, segment length=3mm}, thick, red4] (0.5,-1) -- (1.5,-1) node[midway, above] {$\chi_{n}(\tau)$};
\draw[->, decorate, decoration={snake, amplitude=0.4mm, segment length=3mm}, thick, red4] (0.5,-1.3) -- (1.5,-1.3);

\draw[->, decorate, decoration={snake, amplitude=0.4mm, segment length=3mm}, thick, red4] (3.7,-1) -- (4.7,-1) node[midway, above] {$\chi_{n}(t)$};
\draw[->, decorate, decoration={snake, amplitude=0.4mm, segment length=3mm}, thick, red4] (3.7,-1.3) -- (4.7,-1.3);

\draw[thick, cornflowerblue, dotted] (-6.1,0) ellipse (1 and 3);   %
\draw[thick, red4] (6.1,0) ellipse (1 and 3);   %
\draw[thick, red4, dotted] (2,0) ellipse (0.6 and 2);

\draw[thick, cornflowerblue]
  (-6,3) .. controls (-4.85,2) and (-3.25,0.8) .. (-0.5,0.8);

\draw[thick, cornflowerblue]
  (-6,-3) .. controls (-4.85,-2) and (-3.25,-0.8) .. (-0.5,-0.8);

\draw[thick, dashed, navyblue]
  (-0.5,0.8) .. controls (0.5,0.8) and (1.35,1.95) .. (2,2);

\draw[thick, dashed, navyblue]
  (-0.5,-0.8) .. controls (0.5,-0.8) and (1.35,-1.95) .. (2,-2);

\draw[thick, red4] (2,2) .. controls  (3.5,2) .. (6,3);
\draw[thick, red4] (2,-2) .. controls (3.5,-2) .. (6,-3);

\draw[<->,thick, navyblue] (-6,-3.8) -- (-4,-3.8);
\node[below] at (-5,-4) {$\begin{array}{c} {\color{navyblue}\text{Massless scalar}}\\ \color{navyblue}\text{in EAdS}\end{array}$};

\draw[<->,thick, navyblue] (-4.5,-3.4) -- (2,-3.4);
\node[below] at (-1,-3.6) {\color{navyblue} \text{WKB}};

\draw[<->,thick, red4] (2,-3.4) -- (5,-3.4);
\node[below] at (3.3,-3.6) {\color{red4} \text{WKB}};

\draw[<->,thick, red4] (4.5,-3.8) -- (6,-3.8);
\node[below] at (5.3,-4) {$\begin{array}{c} {\color{red4}\text{Massless scalar}}\\{\color{red4} \text{in dS}}\end{array}$};

\draw[-, dashed, green] (2, -2.8) -- (2, -4.2) ;

\end{tikzpicture}
\caption{Schematic view of the WKB matching problem.}
\label{fig:waves_WKB_core}
\end{figure}
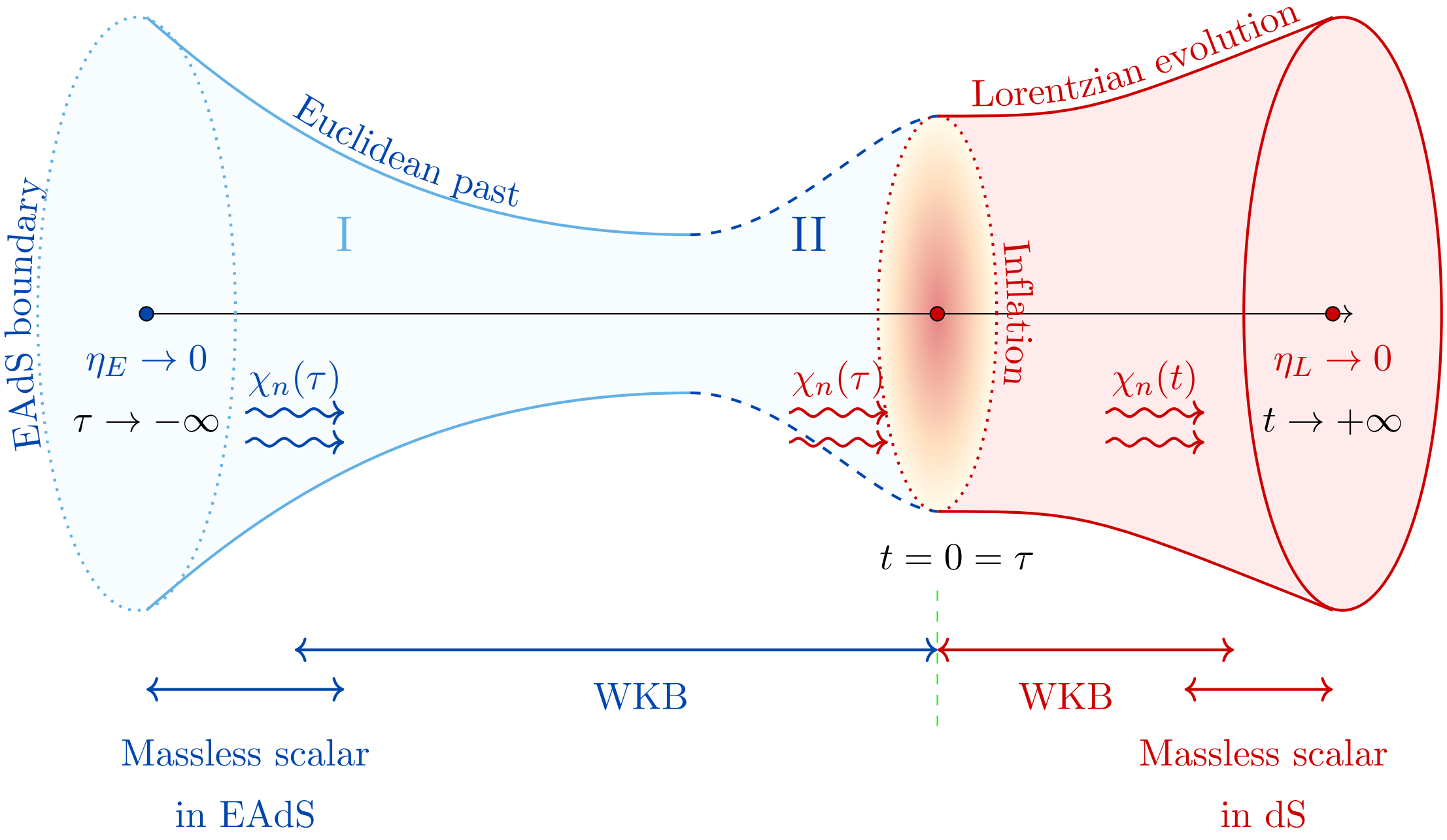

\paragraph{Universal results for short wavelengths.}

We first investigate the short-wavelength behavior of scalar fluctuations prepared by a generic ``wineglass'' half-wormhole geometry. By generic, we mean that the result does not depend on the specific matter content supporting the geometry, provided that the background satisfies the asymptotic conditions stated in Section~\ref{generalresults} and admits the WKB matching procedure described below.  Our main result is that the late-time power spectrum approaches that of the Bunch--Davies (Euclidean) vacuum in the large-$k_n$ limit,
\begin{equation}
    \label{eq:recovering_BD_core}
    \lim_{n\to\infty}\frac{\mathcal{P}_{\rm WG}(n;\infty)}{\mathcal{P}_{\rm BD}(n;\infty)}=1\,.
\end{equation}
This result follows from WKB matching along the complex time contour. Its leading behavior is universal, while the subleading corrections can retain information about the geometry and the matter content of the half-wormhole. The matching calculation is developed in Appendix~\ref{sec:WKB}, particularly in~\ref{subsec:universal}. Here we summarize its main ingredients and clarify the meaning of the short-wavelength limit. It is convenient to introduce the Euclidean and Lorentzian conformal times
\begin{equation}\label{eq:conformal_times}
    \eta_E(\tau)=\int_{-\infty}^{\tau}
    \frac{{\rm d}\tilde{\tau}}{a(\tilde{\tau})}\,,
    \qquad
    \eta_L(t)=\int_t^\infty
    \frac{{\rm d}\tilde{t}}{a(\tilde{t})}\,,
\end{equation}
which vanish at the EAdS boundary and at future infinity, respectively. To simplify notation, we omit the subscript “WG” in this subsection and restore it whenever needed for clarity. Upon defining $v_n=a\chi_n$, the mode equations take the Schrödinger-like form
\begin{equation}
    \label{eq:mode_v_n_core}
    \begin{aligned}
        \frac{{\rm d}^2v_n}{{\rm d}\eta_E^2}
        -\left[k_n^2+U_E(\eta_E)\right]v_n&=0\,,
        &U_E&=\frac{1}{a}\frac{{\rm d}^2a}{{\rm d}\eta_E^2}\,,\\
        \frac{{\rm d}^2v_n}{{\rm d}\eta_L^2}
        +\left[k_n^2-U_L(\eta_L)\right]v_n&=0\,,
        &U_L&=\frac{1}{a}\frac{{\rm d}^2a}{{\rm d}\eta_L^2}\,.
    \end{aligned}
\end{equation}
As illustrated schematically in Fig.~\ref{fig:waves_WKB_core}, the complex contour is divided into four overlapping regions: an asymptotically EAdS region, an intermediate Euclidean WKB region, a Lorentzian WKB region, and an asymptotically de Sitter region. In the two asymptotic regions, the potentials satisfy
\begin{equation}
    U_E(\eta_E)=\frac{2}{\eta_E^2}+\mathcal{O}(1)\,,
    \qquad
    U_L(\eta_L)=\frac{2}{\eta_L^2}+\mathcal{O}(1)\,.
\end{equation}
The mode equations therefore reduce, at leading order, to those of a massless scalar field in EAdS and de Sitter space, respectively. In the intermediate regions, we seek WKB solutions organized as asymptotic expansions in inverse powers of $k_n$. At leading order, these take the form
\begin{equation}
    v_{n,\pm}^{\rm WKB,E}  = e^{\pm k_n\eta_E}\,,
    \qquad
    v_{n,\pm}^{\rm WKB,L} = e^{\pm ik_n\eta_L}\,.
\end{equation}

The validity of these approximations requires, in particular, that $k_n^2\gg |U_{E,L}|$. A useful geometric interpretation follows from expressing the potentials in terms of the Ricci scalars of the respective Euclidean and Lorentzian geometries:
\begin{equation}
    U_E=1-\frac{a^2\mathcal{R}}{6}\,,
    \qquad
    U_L=\frac{a^2\mathcal{R}}{6}-1\,.
\end{equation}
For $k_n\gg1$, a sufficient condition for the leading approximation is therefore $k_n \gg a\sqrt{|\mathcal{R}|}$. In terms of the physical wavelength scale $\lambda_n:=a/k_n$, this implies
\begin{equation}
    \lambda_n\ll |\mathcal{R}|^{-1/2}\,,
\end{equation}
where the right-hand side is the local curvature length when the Ricci scalar is nonzero. Thus, ``short wavelength'' refers to modes whose physical wavelength is much smaller than the characteristic curvature scales of the background.

Since $U_{E,L}\sim 2/\eta_{E,L}^2$, the WKB approximation necessarily breaks down sufficiently close to either asymptotic boundary, even for large $k_n$. This motivates the use of separate asymptotic solutions. A consistent matching requires the existence of overlap regions satisfying
\begin{equation}
    \label{eq:WKB_overlap_core}
    1\ll k_n\eta_{E,L}\ll k_n\,,
\end{equation}
where the first inequality ensures the validity of the WKB expansion, while the second keeps the solution within the corresponding asymptotic regime. For sufficiently large $k_n$, these inequalities can be satisfied simultaneously.

The physical mechanism behind the universal result can now be understood explicitly. Normalizability at the EAdS boundary selects the solution behaving as $v_n\propto\eta_E^2$ when $\eta_E\to0$. Matching this solution to the Euclidean WKB region gives, at leading order,
\begin{equation}
    v_n^{\rm WG}(\eta_E)=
    \mathcal{N}_n\cosh(k_n\eta_E)\,,
\end{equation}
where $\mathcal{N}_n$ is a normalization constant. At the Euclidean--Lorentzian junction, the continuation $t=-i\tau$ relates the Euclidean exponential branches to the oscillatory Lorentzian branches. Writing
\begin{equation}
    v_n^{\rm WG}(\eta_L)=
    A_{n,+}e^{ik_n\eta_L}
    +A_{n,-}e^{-ik_n\eta_L}\,,
\end{equation}
the matching conditions yield
\begin{equation}
    A_{n,\pm}=\frac{\mathcal{N}_n}{2}
    e^{\mp k_n\eta_{\rm tot}}\,,
    \qquad
    \eta_{\rm tot}:=\eta_E(0)+i\eta_L(0)\,.
\end{equation}
Consequently,
\begin{equation}
    \label{eq:WKB_filtering_core}
    \left|\frac{A_{n,+}}{A_{n,-}}\right|
    =e^{-2k_n\eta_E(0)}\,.
\end{equation}
The admixture of the opposite-frequency branch is therefore exponentially suppressed at large $k_n$. In this sense, propagation through the Euclidean geometry acts as a filter, analogous to the usual imaginary-time projection onto the vacuum in flat space quantum field theory.

Within the leading WKB approximation, the corresponding correction to the late-time power spectrum can be written as
\begin{equation}
    \begin{aligned}
    \left.
    \frac{\mathcal{P}_{\rm WG}(n;\infty)}
         {\mathcal{P}_{\rm BD}(n;\infty)}
    \right|_{\rm leading\ WKB}
    &=
    \frac{|1-e^{-2k_n\eta_{\rm tot}}|^2}
         {1-e^{-4k_n\eta_E(0)}}\\
    &=
    1-2e^{-2k_n\eta_E(0)}
    \cos\!\left(2k_n\eta_L(0)\right)
    +\mathcal{O}\!\left(e^{-4k_n\eta_E(0)}\right)\,.
    \end{aligned}
\end{equation}
The Euclidean preparation thus produces a non-perturbative, exponentially suppressed contribution that depends on the total conformal-time interval along the contour. Neglecting such effects, we retrieve~\eqref{eq:recovering_BD_core}. These non-perturbative corrections are distinct from corrections arising at algebraic orders in $1/n$, which depend on the detailed geometry. In particular, as we shall discuss below, the radiation-supported half-wormhole ``wineglass" geometry exhibits corrections of order $n^{-4}$, associated both with the matching at the Euclidean--Lorentzian junction (which is non-analytic in our case) and with the departure of the Lorentzian background from exact de Sitter space. These effects do not alter the universal short-wavelength limit~\eqref{eq:recovering_BD_core}.

\paragraph{Analytic estimates in the specific background.}\label{par:estimates}

We now turn to the analytic half-wormhole ``wineglass" background introduced in Section~\ref{subsec:exact_wineglass_background} and investigate the leading algebraic corrections to the universal short-wavelength result~\eqref{eq:recovering_BD_core}. Throughout this discussion, we neglect the exponentially suppressed contributions associated with Euclidean filtering~\eqref{eq:WKB_filtering_core}. At leading WKB order, the Lorentzian solution is then entirely determined by the $(-)$ branch $v_{n,-}^{\rm WKB,L}$,
which reproduces the Bunch--Davies spectrum in the large-$k_n$ limit. An important observation is that, for a background analytic along the complex time contour, higher-order terms in the WKB expansion do not generate branch mixing at any algebraic order in $k_n^{-1}$. Indeed, these corrections improve the approximation to each WKB solution without modifying the connection matrices relating the different regions. In particular, the growing Euclidean branch continues into the Lorentzian $(-)$ branch order by order, without generating an admixture of the opposite-frequency solution. Further details are given in Appendix~\ref{sub:higher_order_WKB}. Algebraic deviations from the Bunch--Davies spectrum must therefore originate from additional features of the background. For the specific ``wineglass" geometry considered here, the leading corrections are of order $n^{-4}$ and have two distinct origins.

\emph{Corrections from the non-analytic junction.}
The first contribution arises from the fact that the piecewise-defined ``wineglass" background of Section~\ref{subsec:exact_wineglass_background} is $\mathcal{C}^3$ but not $\mathcal{C}^4$ across the Euclidean--Lorentzian junction. More precisely, the scale factor and its derivatives match under analytic continuation up to third order, whereas the fourth derivatives of $a^2$ differ:
\begin{equation}
    \label{eq:Delta4_core}
    \Delta_4:=
    \left.\partial_t^4(a^2)\right|_{t=0}
    -
    \left.\partial_\tau^4(a^2)\right|_{\tau=0}
    =4(H^2-H_{\rm II}^2)\,.
\end{equation}
This lack of analyticity prevents the Euclidean WKB branch from continuing into a single Lorentzian branch without an algebraically suppressed admixture. The resulting junction-induced reflection can be computed perturbatively, as detailed in Appendix~\ref{sub:Branch-admixture}. We summarize the derivation here. The jump in the fourth derivative induces a discrepancy denoted by $\delta v_{n,-}$ with respect to the reference WKB solution $v^{\rm WKB,L}_{n,-}$. At first order, the correction $\delta v_{n,-}$ satisfies the inhomogeneous equation
\begin{equation}
    \label{eq:inhomogeneous_junction_core}
    \frac{{\rm d}^2\delta v_{n,-}}{{\rm d}\eta^2}
    +\left[k_n^2-U^{\rm dS}_L\right]\delta v_{n,-}
    =\delta V(\eta) v_{n,-}^{\rm WKB,L}\,,
\end{equation}
where $\eta(t)=\int_0^t{\rm d}\tilde t/a(\tilde t)=\eta_L(0)-\eta_L(t)$ is the conformal time measured from the junction. Here $\delta V(\eta)$ is the difference between the Lorentzian potential and the analytic continuation of the Euclidean potential and represents the source of the inhomogeneity
\begin{equation}
    \delta V(\eta) = \frac{a_0^2 \Delta_4 \eta^2}{4}+ \mathcal{O}(\eta^4)\,, \quad a_0 := a(t=0)\,.
\end{equation}
The potential $U_L^{\rm dS} = \frac{2}{\sin^2(\eta_L)} -1$ corresponds formally\footnote{We say formally because even if the potential has the same dependence in terms of the Lorentzian conformal time, the conformal time itself has to be computed in the complete ``wineglass" background~\eqref{eq:conformal_times}.} to the potential of the mode equation in de Sitter space. We can solve the second order equation using variation of parameters, $\delta v_{n,-} = B_{n,+}(\eta) \hat{v}^{\rm dS}_{n,+} + B_{n,-}(\eta) \hat{v}^{\rm dS}_{n,-}$, and extract the value of $B_{n,+}$ in the asymptotic region encapsulating the branch admixture with negative frequency modes. The result at leading order is 
\begin{equation}
    B_{n,+} = \frac{a_0^2\Delta_4}{32k^4_n}e^{-2ik_n \eta_L(0)}\,,
\end{equation}
and the corrections to the power spectrum are
\begin{equation}\label{eq:corrections_junction_core}
    \frac{\mathcal{P}_{\rm WG}^{\rm junction}(n;\infty)}{\mathcal{P}_{\rm BD}(n; \infty) } = 1 - 2\Re [B_{n,+}] + \mathcal{O}\left(\frac{1}{n^{5}}\right) = 1-\frac{a_0^2 \Delta_4}{16 n^4}\cos\left(2k_n \eta_L(0)\right) + \mathcal{O}\left(\frac{1}{n^{5}}\right)\,.
\end{equation}
The correction is therefore oscillatory, with an amplitude decreasing as $n^{-4}$. We emphasize that this contribution is an artifact of the non-analyticity of the piecewise background approximation, rather than a universal property of smooth ``wineglass" geometries. In particular, it would be absent for a background admitting a globally analytic continuation through the junction.

\emph{Corrections from the radiation sector.}
A second, physically distinct contribution arises because the Lorentzian background is not exactly de Sitter. The radiation sector supporting the ``wineglass" geometry survives the analytic continuation and subsequently dilutes as $a^{-4}$. Its contribution to the power spectrum can also be calculated perturbatively. The origin of the $n^{-4}$ scaling can be understood directly from the Friedmann equation~\eqref{eq:eoms_Lor}. At the horizon-crossing time $t_\star(n)$, defined by~\eqref{eq:horizon}, one has $a(t_\star)H=k_n$. The relative contribution of radiation to the asymptotic de Sitter energy scale is therefore
\begin{equation}
    \left.
    \frac{\tilde{\rho}_{\rm rad}^{L}}{H^2a^4}
    \right|_{t=t_\star(n)}
    =\frac{H^2\tilde{\rho}_{\rm rad}^{L}}{k_n^4}\,.
\end{equation}
Consequently, modes crossing the horizon at larger $k_n$ experience an increasingly negligible radiation contribution. Since the fluctuations subsequently freeze on superhorizon scales, this suggests that radiation leaves a correction to the late-time spectrum of order $n^{-4}$. Although this scaling argument does not determine the numerical coefficient, the latter can be obtained from the mode equation. To this end, we compare the full Lorentzian potential with the reference de Sitter potential $U_L^{\rm dS}$.
Expanding near future infinity, $\eta_L\to0$, we find
\begin{equation}
    \label{eq:radiation_potential_core}
    \delta U_{\rm rad}(\eta_L)
    :=U_L^{\rm WG}-U_L^{\rm dS}
    =-\frac{2H^2\tilde{\rho}_{\rm rad}^{L}}{5}
    \eta_L^2+\mathcal{O}(\eta_L^4)\,.
\end{equation}
The correction to the reference mode $\hat v_{n,-}^{\rm dS}$ then satisfies, at first order, an inhomogeneous second order equation sourced by $\delta U_{\rm rad}$ (see Appendix~\ref{sub:late_time_corrections} for more details). 
Unlike the junction-induced admixture, this contribution has no oscillatory phase at this order. The resulting correction to the late-time power spectrum is
\begin{equation}
    \label{eq:corrections_radiation_core}
    \frac{\mathcal{P}_{\rm WG}^{\rm radiation}(n;\infty)}
         {\mathcal{P}_{\rm BD}(n;\infty)}
    =1-\frac{H^2\tilde{\rho}_{\rm rad}^{L}}{2n^4}
    +\mathcal{O}(n^{-6})\,.
\end{equation}

\paragraph{Confronting the numerical results with the analytic estimates.} 
\begin{figure}[t]
\begin{center}
\includegraphics[width=\textwidth]{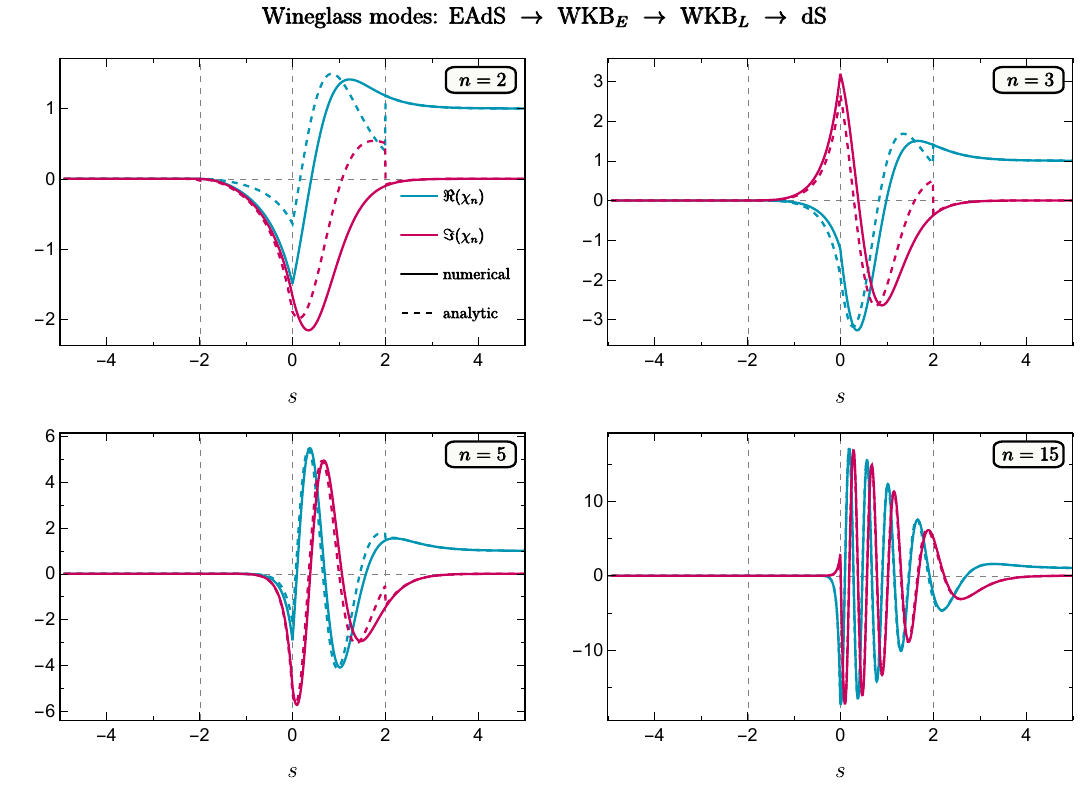}
\end{center}
\caption{Massless scalar mode functions for harmonics $n=2,3,5,15$ in the ``wineglass" geometry. The horizontal coordinate is $s=\tau$ for $s<0$ and $s=t$ for $s>0$. The parameters are $H=1,\,\tilde{\rho}^{L}_{\rm rad} = 3/16,\,H_{\rm II} =0.85,\,H_{\rm I} \approx 1.01$. Vertical dashed lines indicate the matching regions of the approximations.}
\label{fig:chiWKB_vs_exact_analytical}
\end{figure}

First, we compare the numerical solution obtained by integrating the mode equation on the complex contour to the leading order WKB results in Fig.~\ref{fig:chiWKB_vs_exact_analytical}. As we can observe, the analytic estimates give better agreement as the harmonic number $n$ increases. Already, for $n\geq 15$, the pointwise relative discrepancy between leading order WKB and the numerical results remains below $1\%$. It is also instructive to compare the ``wineglass" results to the no-boundary results of Fig.~\ref{fig:scale_f}. The overall behaviour is similar and consists of three stages: a phase of exponential growth in the Euclidean region, damped oscillatory behaviour at the beginning of the Lorentzian section and then freeze-out towards a constant value after horizon crossing. Note that the number of oscillations in the ``wineglass" case is greater than in the no-boundary case. This effect arises from the radiation sector which pushes the horizon crossing to later times compared to the reference de Sitter case since $\eta_L^{\rm WG}> \eta_L^{\rm dS}$. Finally, note that compared to the no-boundary case, the mode function loses the parity property that made the no-boundary mode solutions either purely imaginary or purely real. Indeed, the solution satisfying $\underset{t\to \infty}{\lim}\chi_n (t) =1$ carries a constant non-trivial phase along its Euclidean evolution.

\begin{figure}[t]
    \centering
    \includegraphics[width=0.7\linewidth]{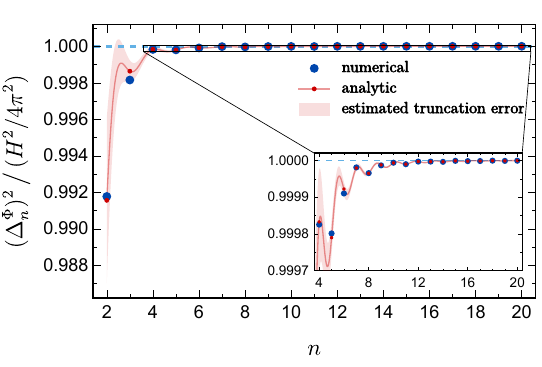}
    \caption{Dimensionless power spectrum for the harmonics $2\leq n\leq 20$, normalized to the Bunch--Davies value~\eqref{eq:dimensionless_Eucidean_spectrum}. The blue points show the numerical solution and the red points the analytic expression~\eqref{eq:total_corrections_core}; the shaded band is the estimated truncation error of the latter~\eqref{eq:relative_error}. The parameters are $H=1$, $H_{\rm I}\simeq 1.009$, $H_{\rm II}=0.85$, and $\tilde{\rho}^{L}_{\rm rad}=3/16$.}
\label{fig:spectrum_numerical_vs_analytic}
    \label{fig:comparaisonnoboundary_w_80_H_II_1_core}
\end{figure}

We now discuss the results concerning the power spectrum. At first order, the junction and radiation contributions add linearly. Combining~\eqref{eq:corrections_junction_core} and~\eqref{eq:corrections_radiation_core}, we obtain\footnote{In principle, there are corrections of order $\mathcal{O}(n^{-4}e^{-2k_n (\eta_E(0)- \eta_E(\tau_{\rm min}))})$. This leading exponentially
small term does not come from the boundary condition at the EAdS boundary, whose imprint is of order $e^{-2k_n\eta_E(0)}$, but from the throat, where $a^2$ is again only $\mathcal{C}^3$ at $\tau_{\rm min}$.}
\begin{equation}
    \label{eq:total_corrections_core}
    \begin{aligned}
    \frac{\mathcal{P}_{\rm WG}(n;\infty)}
         {\mathcal{P}_{\rm BD}(n;\infty)}
    =1-\frac{1}{n^4}
    \left[
    \frac{H^2\tilde{\rho}_{\rm rad}^{L}}{2}
    +\frac{a_0^2\Delta_4}{16}
    \cos\!\left(2k_n\eta_L(0)\right)
    \right]
    +\mathcal{O}(n^{-5})
    +\mathcal{O}(e^{-2k_n\eta_E(0)})\,.
    \end{aligned}
\end{equation}
Regarding the estimated error due to the $\mathcal{O}(n^{-5})$ terms, see~\ref{par:final_contributions_error}. Numerically, the power spectrum can be computed directly by integrating the Riccati equation for $\mathcal{W}_n$~\eqref{eq:Riccati_W} and using~\eqref{eq:power_spectrum_1} at late times. Appendix~\ref{app:numerics} describes the numerical procedure. Figure~\ref{fig:comparaisonnoboundary_w_80_H_II_1_core} compares the resulting dimensionless spectrum with the Euclidean vacuum reference spectrum and the WKB estimates. The numerical spectrum approaches the Euclidean result rapidly, with small departures at the first few harmonics. For the parameters shown in Fig.~\ref{fig:comparaisonnoboundary_w_80_H_II_1_core}, the relative deviation is below $1\%$ for $n\geq2$ compared to the Bunch--Davies constant prediction (this numerical bound is not universal across the ``wineglass" parameter space but it provides a representative order of magnitude). The WKB estimates previously derived agree with the numerical data within the estimated truncation error for all the harmonics shown, $n \geq 2$. The displayed results are qualitatively consistent with the results of~\cite{Lavrelashvili:2026nib}. A more detailed comparison is given in Appendix~\ref{app:thorough_comparison}. In addition, our analytic estimates provide an explanation for the oscillatory pattern and the size of the envelope: the envelope is of order $n^{-4}$ and oscillations come from the non-analytic junction. 

\paragraph{Do ``wineglass" wormholes prepare $\alpha$-vacua?}
It has been conjectured in~\cite{Chen:2024ckx} that
Euclidean wormholes could provide a geometric origin for de Sitter
$\alpha$-vacua. Our results show that, provided one imposes normalizability of the modes at the EAdS boundary, the power spectrum asymptotes to the Bunch--Davies answer at short wavelengths. A nontrivial $\alpha$-vacuum is characterized by a
mode-independent Bogoliubov mixing of positive and
negative-frequency Bunch--Davies modes. For the one-parameter
family introduced in the previous subsection, this leads to
a constant rescaling of the late-time power spectrum,
\begin{equation}
    P_\alpha(n;\infty) = e^{2\alpha} \mathcal{P}_{\rm BD}(n;\infty)\,. 
\end{equation}
By contrast, our result implies
\begin{equation}
    \lim_{n\to\infty}
    \frac{\mathcal{P}_{\rm WG}(n;\infty)}
         {\mathcal{P}_{\rm BD}(n;\infty)}=1.
\end{equation}
The deviations from Bunch--Davies therefore
disappear in the short-wavelength limit. This does not invalidate the results in~\cite{Chen:2024ckx} as the complex geometries discussed in this case do not possess an EAdS boundary and therefore, there is no any normalizability condition to be imposed. Our analysis shows that $\alpha$-vacua can be effectively retrieved at short wavelengths by considering mode-independent Bogoliubov states of the \textit{Euclidean ``wineglass" vacuum} considered in this work. In our case, however, they suffer from the same kind of issue as in the no-boundary case, since these Bogoliubov states are not normalizable at the EAdS boundary. This is not the case in~\cite{Chen:2024ckx}, where the wormholes do not have the same asymptotic structure.

To summarize the results of this subsection, the inhomogeneous short-wavelength spectrum reproduces the leading Euclidean vacuum behavior, whereas the longest-wavelength modes retain information about the early Lorentzian evolution and, through exponentially small terms, about the Euclidean preparation. The next subsection addresses the more pronounced infrared difference between the two proposals: the homogeneous mode $n=1$.

\subsection{The homogeneous sector}\label{subsec:homogeneous_sector}

The homogeneous harmonic $n=1$, for which $k_1=0$, requires separate treatment. In de Sitter space, this mode is responsible for the infrared problem of the massless, minimally coupled scalar. The action is invariant under constant shifts $\Phi\to\Phi+c$, and regularity on the Euclidean hemisphere selects the constant solution. The corresponding no-boundary power spectrum~\eqref{eq:power_spectrum_BD} diverges at $n=1$. Equivalently, the relation~\eqref{eq:powerspectrum_and_KG} implies that the selected homogeneous mode has vanishing Klein--Gordon norm. This is the familiar obstruction to the existence of a de Sitter-invariant Fock vacuum~\cite{Allen:1985ux,Allen:1987tz} (some details and further references are furnished in Appendix~\ref{appendix:hom}).

For the ``wineglass" geometry, the boundary condition at the EAdS boundary instead selects a nonconstant solution. When $k_1=0$, the mode equation~\eqref{eq:EOMPhilor_mode} reduces to $\partial_t\big(a_{\rm WG}^3\partial_t\chi_1\big)=0$, with an analogous equation in the Euclidean region. The homogeneous mode can therefore be solved exactly on any ``wineglass'' type background. In the Euclidean region, the general solution is a linear combination of a constant and an integral of $a_{\rm WG}^{-3}$. The EAdS asymptotics ensure that this integral converges at the boundary, while normalizability excludes the constant branch. The solution that vanishes at the boundary is thus
\begin{equation}\label{eq:chi1_E_main}
    \chi_1(\tau)\propto\int_{-\infty}^{\tau}\frac{{\rm d}\tau'}{a^3(\tau')}\,.
\end{equation}
Imposing the gluing condition~\eqref{eq:gluing_condition} with $t=-i\tau$ and fixing the late-time normalization to $\chi_1(t)\to1$, we obtain
\begin{equation}\label{eq:chi1_main}
    \chi_1(t)=1-\frac{1}{I_L-iI_E}\int_t^\infty\frac{{\rm d}t'}{a_{\rm WG}^3(t')}\,,\qquad
    \Gamma_1=-\frac{8H^2}{3\gamma^3} \frac{1}{I_L-iI_E}\,,
\end{equation}
where
\begin{equation}\label{eq:ILIE_main}
    I_L:=\int_0^\infty\frac{{\rm d}t}{a_{\rm WG}^3(t)}\,,\qquad I_E:=\int_{-\infty}^0\frac{{\rm d}\tau}{a_{\rm WG}^3(\tau)}\,.
\end{equation}
Using~\eqref{eq:formulapowerspectrum}, we then find the late-time variance
\begin{equation}\label{eq:P1_main}
    \mathcal{P}_{\rm WG}(1;\infty)=\frac{I_L^2+I_E^2}{2I_E}\,,
\end{equation}
which is finite and positive for an open throat. As for the inhomogeneous modes, the opposite orientation, $t=+i\tau$, reverses its sign. For the analytic background~\eqref{eq:background_ans_simple_2}, both integrals admit closed-form expressions in terms of complete elliptic integrals. They take the form $I_L=C_LH^2$, with $C_L\simeq1.402$, and $I_E= H^2 C_E(H_{\rm II}/H)$. The explicit expressions are given in Appendix~\ref{appendix:hom}.

The role of the throat is particularly clear from the Euclidean integral $I_E$. The minimal radius of the half-``wineglass", attained at $\tau_{\rm min}$, is $a_{\rm min}^2=(c_{\rm II}-1)/(4H_{\rm II}^2)$. Since the integrand $a_{\rm WG}^{-3}$ is largest near the throat, $I_E$ is sensitive to its size. In the pinching limit $a_{\rm min}\to0$, corresponding to $H_{\rm II}/H\to\sqrt{2/3}$, $I_E$ diverges and $\mathcal{P}_{\rm WG}(1;\infty)\simeq I_E/2\to\infty$. The infrared divergence familiar from de Sitter space thus reappears in this limit. For any nonzero throat radius, however, the variance remains finite, and the throat serves as a physical infrared regulator.

At the level of the quantum state the finite and positive variance~\eqref{eq:P1_main} implies, through~\eqref{eq:powerspectrum_and_KG}, that the homogeneous mode has positive Klein--Gordon norm,
\begin{equation}
    \left(\chi_1^\star Q_{100},\chi_1^\star Q_{100}\right)_{\rm KG}
    =\frac{1}{\mathcal{P}_{\rm WG}(1;\infty)}>0\,.
\end{equation}
Since $Q_{100}$ is constant on $S^3$, the homogeneous contribution to the position-space two-point function~\eqref{eq:hypersherical_sum} is spatially constant and equal to $\mathcal{P}_{\rm WG}(1;t)/(2\pi^2)$. This contribution is finite for the ``wineglass" and affects only the unobservable monopole of the angular spectrum. Its significance therefore lies in the regularity of the homogeneous sector of the quantum state.

\subsection{Towards observations}\label{observations}

We now examine how the Euclidean ``wineglass" vacuum affects the angular power spectrum of a massless scalar probe. The power spectra computed above are labelled by the harmonic number $n$ on the spatial $S^3$, whereas CMB observations are described in terms of angular multipoles $\ell$ on the sky.

To relate the two, we project the scalar field onto a two-sphere centred on the observer.
Since $\mathcal{P}(n;t)$ depends only on $n$, all points of $S^3$ are equivalent. We therefore place the observer at $\xi=0$
of hyperspherical coordinates $(\xi,\theta,\varphi)$, with
$\mathrm{d}\Omega_3^2=\mathrm{d}\xi^2+\sin^2\xi \, \mathrm{d}\Omega_2^2$, and consider the two-sphere at angular distance $\xi_\star$ from the observer. For the CMB this is the last-scattering surface,
\begin{equation}
    \rd\xi = \frac{\rd t }{a(t)}\quad \Rightarrow \quad \xi_\star = \frac{1}{R_{c,0}} \int^{z_\star}_0 \frac{\rd z}{H(z)} \simeq 3.12 \sqrt{|\Omega_k|}\,,
\end{equation}
where $z_\star\simeq 1090$ is the redshift of last scattering, the numerical coefficient corresponds to the Planck 2018 best-fit $\Lambda$CDM parameters, and
\begin{equation}
    R_{c,0}:= a(t_0)=\frac{1}{H_0\sqrt{|\Omega_k|}}\simeq\frac{4.45\,\mathrm{Gpc}}{\sqrt{|\Omega_k|}}\,,
\end{equation}
is the present-day curvature radius, i.e.\ the physical radius of the spatial $S^3$ today\footnote{Since $\xi$ is an angle on the unit $S^3$, the comoving distance to the last-scattering surface is $D_\star=R_{c,0}\,\xi_\star=\int_0^{z_\star}\rd z/H(z)\simeq 3.12/H_0\simeq13.9\,\mathrm{Gpc}$.}. The parameter $\Omega_k$ is the present-day curvature density parameter,
which is negative for a spatially closed universe. Planck 2018 combined with BAO gives
$\Omega_k=0.001\pm0.002$~\cite{Planck:2018vyg}, so that spatially closed universes with
$|\Omega_k|\lesssim10^{-3}$ are compatible with the data at the $1\sigma$ level.

Using $Q_{n\ell m}=H_{n\ell}(\xi)\,Y_{\ell m}(\theta,\varphi)$, the field at a point of the sphere, labelled by the direction $\hat{\boldsymbol n}=(\theta,\varphi)$, reads
\begin{equation}
\label{eq:Phi_on_sphere}
\Phi(t,\xi_\star,\hat{\boldsymbol n})
=\sum_{n=1}^{\infty}\sum_{\ell=0}^{n-1}\sum_{m=-\ell}^{\ell}
\Phi_{n\ell m}(t)\,H_{n\ell}(\xi_\star)\,Y_{\ell m}(\hat{\boldsymbol n}) .
\end{equation}
Expanding it in spherical harmonics on the sphere and using their orthonormality, we obtain
\begin{equation}
\label{eq:alm_def}
\Phi(t,\xi_\star,\hat{\boldsymbol n})=\sum_{\ell m}a^\Phi_{\ell m}(t)\,Y_{\ell m}(\hat{\boldsymbol n})\,,
\qquad
a^\Phi_{\ell m}(t)=\sum_{n=\ell+1}^{\infty}\Phi_{n\ell m}(t)\,H_{n\ell}(\xi_\star)\,,
\end{equation}
where each multipole ($\ell$) on the sky receives contributions from all $n>\ell$ of $S^3$. Since different modes are uncorrelated,
$\langle\Phi_{n\ell m}(t)\,\Phi^\star_{n'\ell'm'}(t)\rangle=\mathcal{P}(n;t)\, \delta_{nn'}\delta_{\ell\ell'}\delta_{mm'}$, and the $H_{n\ell}$ are real, the multipole coefficients satisfy
\begin{equation}
\big\langle a^\Phi_{\ell m}a^{\Phi\star}_{\ell'm'}\big\rangle
 =
\delta_{\ell\ell'}\delta_{mm'} C^\Phi_\ell(t;\xi_\star)\,, \qquad C^\Phi_\ell(t;\xi_\star) := \sum_{n=\ell+1}^\infty\mathcal{P}(n;t)H^2_{n\ell}(\xi_\star)\,.
\end{equation}
The result is independent of $m$, so the field on the sky is statistically isotropic, with angular power spectrum $C^\Phi_\ell(t;\xi_\star)$. In what follows we use its
late-time limit, $C^\Phi_\ell:= C^\Phi_\ell(\infty;\xi_\star)$, which coincides with its
value at the end of inflation up to corrections of order $(k_n/aH)^2$.
\begin{figure}[t!]
    \centering
    \includegraphics[width=\linewidth]{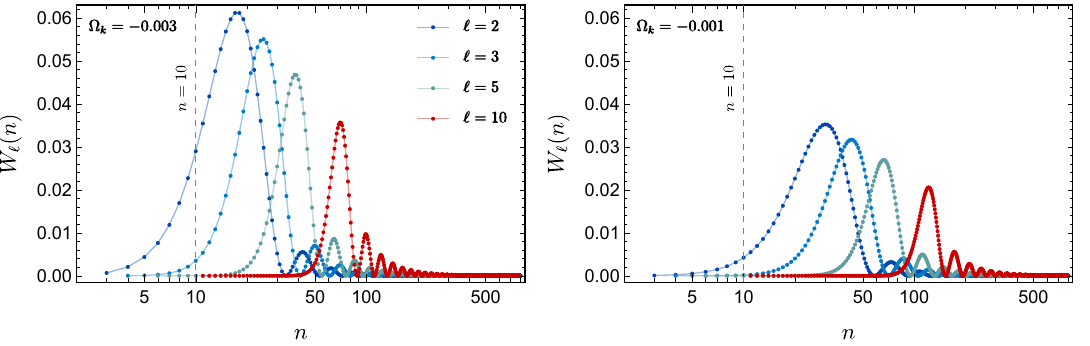}
    \caption{Weight functions $W_\ell(n)$ given by~\eqref{eq:weights_Well} for $\ell=2,3,5,10$. They give the fraction of the CMB multipole $C^{\Phi}_\ell$ that comes from the $S^3$ mode $n$, for spatial curvature density parameter $\Omega_k=-0.003$ (left) and $\Omega_k=-0.001$ (right).}
    \label{fig:W_ell}
\end{figure}

For the Bunch--Davies spectrum, $\mathcal{P}_{\rm BD}(n;\infty)$, the sum over $n$ can be carried out in closed form, $C^{\Phi,\rm BD}_\ell=H^2/(2\pi\ell(\ell+1))$, for any $\xi_\star$ and $\ell \geq 1$. Writing the ``wineglass" spectrum as
$\mathcal{P}_{\rm WG}(n;\infty)=\mathcal{P}_{\rm BD}(n;\infty)\,[1+\delta(n)]$, we obtain
\begin{equation}
    C^{\Phi, {\rm WG}}_\ell = C^{\Phi, {\rm BD}}_\ell +  \sum_{n=\ell+1}^\infty \mathcal{P}_{\rm BD}(n;\infty) \delta(n)H_{n\ell}^2(\xi_\star)\,,
\end{equation}
so that the relative difference between the ``wineglass" and Bunch--Davies angular spectra is
\begin{equation}
   \frac{C^{\Phi,\rm WG}_\ell - C^{\Phi,\rm BD}_\ell}{C^{\Phi,\rm BD}_\ell}=\sum_{n=\ell+1}^\infty W_\ell(n)\delta(n)\,,
\end{equation}
with weights
\begin{equation}
\label{eq:weights_Well}
    W_\ell(n):=\frac{\mathcal{P}_{\rm BD}(n;\infty)H^2_{n\ell}(\xi_\star)}{C^{\Phi,\rm BD}_\ell}=\frac{\pi\ell(\ell+1)H^2_{n\ell}(\xi_\star)}{n(n^2-1)}\,, 
\qquad 
     \sum_{n=\ell+1}^\infty W_\ell(n) =1\,.
\end{equation}
The weight $W_\ell(n)$ is the fraction of the angular power in the multipole $\ell$ carried by the level $n$ of $S^3$. As shown in Fig.~\ref{fig:W_ell}, the weights of the lowest levels are small. Therefore, even though the ``wineglass" spectrum deviates appreciably from the Bunch--Davies one at the lowest levels (see Fig.~\ref{fig:comparaisonnoboundary_w_80_H_II_1_core}), the small weights strongly suppress the contribution of these deviations to $C^\Phi_\ell$.

The deviations we find are confined to the lowest harmonics. Whether they are observable depends on how these harmonics map onto the scales accessible today, which in turn depends on the total duration of inflation and on the spatial curvature of the universe. If inflation lasted much longer than the minimum required, the affected modes lie far outside our present horizon and the ``wineglass" leaves no observable trace in the power spectrum; see also~\cite{Khan:2026doo}. If inflation was instead close to minimal, the deviations could reach the lowest multipoles of the CMB, the same range in which the large-angle anomalies are seen~\cite{Copi:2010na,Schwarz:2015cma,Planck:2019evm}, although for the probe field the estimate above places them far below cosmic variance. A quantitative comparison for the CMB requires a realistic inflationary potential, the gauge-invariant treatment of curvature perturbations discussed below and a full closed-universe computation of the CMB anisotropies~\cite{Handley:2019anl,Thavanesan:2020lov}, and it is ultimately limited by cosmic variance. There is an interesting tension between this observational window and the
expectation that the ``wineglass" wavefunction favours long inflation~\cite{Betzios:2024oli}. Combining the semiclassical weight of the background with the perturbation spectrum computed here, to estimate the expected size of the imprint, is a natural next step. Similar large-scale effects have been studied for no-boundary initial conditions with a massive inflaton or a pre-inflationary stage~\cite{Chen:2017aes,Chen:2019mbu}, and a quantitative comparison between the two proposals would be instructive.

Beyond the power spectrum, departures from the Bunch--Davies state are known to enhance the primordial bispectrum, particularly in flattened momentum configurations~\cite{Holman:2007na,Chen:2010xka,Aravind:2013lra,Kundu:2011sg}.
Computing such effects requires interactions, which we have not included. Since the departures found here are confined to the largest scales, we expect any associated non-Gaussian signal to be confined to them as well.

\section{Discussion and future directions}
\label{sec:discussion}
In this last section, we summarize our findings and list a number of future directions.

\paragraph{Short wavelengths.}
For modes whose wavelength is small compared with the curvature scales of the background, the ``wineglass" prepares the Bunch--Davies state. The mechanism is easy to picture. In the Euclidean region each mode has a growing and a decaying solution. The boundary condition fixes a particular combination of the two at the EAdS boundary, but by the time the mode reaches the rim the growing solution has been amplified relative to the decaying one by a factor $e^{2k_n \eta_E(0)}$. Whatever was imposed far away is thereby washed out, in the same way that evolution in imaginary time projects onto the ground state in ordinary quantum mechanics. The throat plays a special role here: since the scale factor is smallest there, it contributes a large amount of conformal time and makes the filtering more efficient. At the junction, the growing Euclidean solution turns into a purely positive-frequency Lorentzian wave which is precisely the Bunch--Davies mode at short distances. This is a reassuring consistency check: the ``wineglass" reproduces the standard inflationary predictions on all but the largest scales.

\paragraph{Long wavelengths.}
For the lowest harmonics there is no separation of scales. Their wavelength is comparable to the radius of the universe at nucleation, so they are sensitive to the geometry around the rim and to the first moments of the Lorentzian evolution. In the analytic background the latter is not yet de Sitter: just after nucleation the gauge fields contribute radiation and the spatial curvature is significant. The resulting deviations from Bunch--Davies are concentrated in the first few harmonics and fall off rapidly with $n$. Two physical effects contribute to them: the Euclidean preparation of the state, which yields exponentially suppressed corrections with respect to the Bunch--Davies state, and the background radiation, which leads to power-law effects. In the analytic family studied here there is, in addition, a spurious effect stemming from the non-analytic junction.

\paragraph{A physical infrared regulator.}
The most qualitative difference between the two proposals arises for the homogeneous mode. In de Sitter space, the action of a massless scalar field is invariant under constant shifts. As a consequence, the no-boundary wavefunction does not suppress such shifts, the variance of the homogeneous mode diverges, and no de Sitter-invariant Fock vacuum exists~\cite{Allen:1985ux}. The various ways of dealing with this problem, through Krein-space (Gupta--Bleuler) quantization~\cite{Gazeau:1999mi} or by giving up full de Sitter invariance in favour of $O(4)$ symmetry~\cite{Allen:1987tz,Kirsten:1993ug,Folacci:1992xc,Tolley:2001gg}, all involve a choice that is external to the geometry. In the ``wineglass" scenario, this divergence is regulated by the geometry itself: a constant shift is not normalizable at the EAdS boundary, so the boundary condition breaks the shift symmetry and selects a unique homogeneous mode of positive norm. Its late-time variance is finite for any open throat (the size of the throat acts as physical infrared regulator). Infrared effects of light fields in de Sitter space are notoriously subtle once interactions and loop effects are included~\cite{Akhmedov:2013vka,Tsamis:1996qq,Tsamis:1996qm,Miller:2025jbz}, and it would be interesting to understand whether the ``wineglass" regulator also tames them.

\paragraph{Equal-time singularities and the Hadamard condition.} Using~\eqref{eq:hypersherical_sum}, we can express the equal-time Wightman two-point functions of the different vacua as sums over hyperspherical harmonics. We first consider the usual Euclidean, or Bunch--Davies, vacuum. For a massless minimally coupled scalar field, the homogeneous mode is responsible for an infrared divergence. We therefore restrict the sum to the inhomogeneous sector, $j\geq 2$, obtaining
\begin{equation}
    G^{W}_{\rm BD}(\sigma,t)  = \frac{H^2}{4\pi^2\sin\sigma}
    \sum_{j=2}^{\infty} \frac{\sin(j\sigma)}{j^2-1}
    \left[ 1+\frac{j^2-1}{(a(t)H)^2} \right]\,.
\end{equation}
Splitting the bracket, the first sum can be evaluated exactly:
\begin{equation}
    \sum_{j=2}^{\infty} \frac{\sin(j\sigma)}{j^2-1} =
    \sin\sigma\left[ \frac14-\ln\left(2\sin\frac{\sigma}{2}\right) \right]\,.
\end{equation}
The second sum, does not converge in the ordinary sense and must be regularized. We find
\begin{equation}
    \lim_{\epsilon\to0^+} \sum_{j=2}^{\infty} e^{-\epsilon j}\sin(j\sigma)
    = \frac{1}{2\tan(\sigma/2)}-\sin\sigma\,.
\end{equation}
Combining the two contributions gives
\begin{equation}
    G^{W}_{\rm BD}(\sigma,t) = \frac{H^2}{4\pi^2}
    \left[ \frac14  -\ln\left(2\sin\frac{\sigma}{2}\right)  +\frac{1}{4(a(t)H\sin(\sigma/2))^2} -\frac{1}{(a(t)H)^2} \right]\,.
\end{equation}
We thus recover the expected local Hadamard singular structure~\cite{hadamard1923lectures,Bernard:1986vc,Allen:1987tz}.

\emph{Comparison with $\alpha$-vacua.}
We now consider the family of $\alpha$-states obtained by a mode-independent Bogoliubov transformation of the Bunch--Davies modes. Restricting again to $j\geq2$, their equal-time Wightman function can be written as
\begin{equation}
    G^{W}_{\alpha}(\sigma,t) = \cosh(2\alpha)
    G^{W}_{\rm BD}(\sigma,t) +\sinh(2\alpha)
    \frac{H^2}{4\pi^2\sin\sigma}
    \sum_{j=2}^{\infty}
    \frac{\sin(j\sigma)}{j^2-1}
    \Re\left[\chi_j^2(t)\right]\,.
\end{equation}
The additional singularity can be exhibited explicitly at the nucleation surface, $t=0$. Using that the Bunch--Davies mode functions satisfy
\begin{equation}\label{eq:parity}
    \chi_j^2(0)
    =(-1)^{j-1}|\chi_j(0)|^2\,,
\end{equation}
we immediately obtain
\begin{equation}
    G^{W}_{\alpha}(\sigma,0) =  \cosh(2\alpha)\,
    G^{W}_{\rm BD}(\sigma,0)
    + \sinh(2\alpha)
    G^{W}_{\rm BD}(\pi-\sigma,0)\,.
\end{equation}
We therefore recover the characteristic antipodal singularity of nontrivial $\alpha$-vacua. This calculation illustrates the ultraviolet origin of the antipodal singularity. The Bogoliubov mixing is independent of the harmonic number and therefore remains unsuppressed at arbitrarily short wavelengths. At the nucleation surface, the parity property~\eqref{eq:parity} of the Bunch--Davies modes then converts this mixing into a singular contribution at the spatial antipode.

\emph{The Euclidean ``wineglass" vacuum.}
In the half-wormhole ``wineglass" background of~\cite{Betzios:2026rbv} discussed in Section~\ref{subsec:exact_wineglass_background}, the scale factor is only $\mathcal{C}^3$ at the junction, which induces an $1/n^4$ admixture with the negative frequency mode. On this background, the state is adiabatic to finite order only. For a smooth ($\mathcal{C}^{\infty}$) half-wormhole ``wineglass" background the admixture is exponentially suppressed. The state is then an adiabatic vacuum of infinite order, which is equivalent to a Hadamard state in the classification of~\cite{Junker:2001gx}. This behaviour contrasts sharply with the mode-independent mixing characteristic of $\alpha$-vacua which is at the origin of an antipodal singularity.

\paragraph{Gauge-invariant perturbations and the role of the gauge fields.}
We have studied a probe scalar on a fixed background. A complete analysis must treat consistently the fluctuations of the metric, of the inflaton and of the gauge fields, together with their couplings. This question connects to models of inflation with background gauge fields. Watanabe, Kanno and Soda~\cite{Watanabe:2009ct} proposed a model of anisotropic inflation in which a slowly rolling scalar is coupled to a gauge field, so that the gauge-field energy density remains dynamically relevant during inflation; it was originally motivated by the possibility of generating statistical anisotropy in the CMB. Isotropic generalizations with a triad of $U(1)$ gauge fields or an $SU(2)$ gauge field were studied subsequently~\cite{Maeda:2012eg,Yamamoto:2012sq,Maleknejad:2012fw,Firouzjahi:2018wlp,Gorji:2020vnh}. These models rely on a direct coupling between the scalar and gauge sectors,
\begin{equation}
\mathcal{S}_L\supset-\int {\rm d}^4x\sqrt{-g}\frac{f^2(\phi)}{4}F^{I}_{\mu\nu}F^{I\,\mu\nu}\,.
\end{equation}
For a suitable gauge kinetic function $f(\phi)$, the coupled system reaches an attractor in which the dilution of the gauge-field energy density, $\rho^{L}_{\rm rad}\sim\tilde{\rho}^{L}_{\rm rad}/(a^4f^2)$, is compensated by the evolution of $f$, so that the scalar sector continuously transfers energy to the gauge sector. The ``wineglass" solutions of this work are qualitatively different. There is no direct coupling between the two sectors, and the gauge-field energy is rapidly diluted, its fraction decreasing as $\propto e^{-4\mathcal{N}}$ with the number of e-folds $\mathcal{N}$, which produces $1/n^4$ deviations from the Bunch--Davies power spectrum found above. However, the energy density of the gauge fields is still appreciable at early times, and they additional perturbative degrees of freedom, which can generate entropy perturbations, source the comoving curvature perturbation and, through their anisotropic stress, source gravitational waves. In particular, we emphasize that due to the anisotropic stress, the spectrum of transverse-traceless perturbations is not exactly reproduced by a massless scalar field: the second-order homogeneous equation obeyed by a massless scalar field is replaced by an equation governed by the anisotropic stress of the gauge field perturbations~\cite{Maeda:2012eg,Yamamoto:2012sq,Maleknejad:2012fw,Firouzjahi:2018wlp,Gorji:2020vnh,Marolf:2021kjc}. These effects should be strongest for the lowest harmonics, which leave the Hubble radius first, when the gauge-field fraction is largest; modes that exit later should approach the single-field result. A complete treatment of the coupled gauge-invariant perturbations in the closed slicing is needed to ascertain these physical effects.

\paragraph{{Negative modes and the meaning of stability.}}

Once the inflaton, the metric and the gauge fields are allowed to fluctuate, the perturbative stability of the background has to be addressed. Two questions then arise. They are often conflated, but they concern different path integrals.

\emph{The real Euclidean wormhole.} The complete Euclidean wineglass of Fig.~\ref{fig:wormholes} (left) is a real saddle of a real action, contributing to a two-boundary amplitude with the sources switched off at both EAdS boundaries. Its stability is the classic question of whether it is a local minimum of the Euclidean action: after gauge fixing and solving the constraints, does the quadratic fluctuation operator, with normalizable conditions at both boundaries, have negative eigenvalues? A saddle without negative modes is a genuine contribution to the amplitude, whereas a single negative mode signals that it mediates a decay and endows the amplitude with an imaginary part~\cite{Callan:1977pt,Coleman:1987rm}. In gravity this criterion is notoriously delicate. The conformal factor makes the Euclidean action unbounded from below~\cite{Gibbons:1978ac}, so that any counting presupposes a choice of integration contour for the non-propagating modes~\cite{Marolf:2022ntb,Liu:2023jvm}. Moreover, with a rolling scalar in the closed slicing, the kinetic coefficient of the constraint-reduced gauge-invariant perturbation can change sign on the Euclidean section. In the homogeneous sector of $O(4)$-symmetric bounces, for instance, it reads $Q=1-\kappa a^2\phi'^2/6$~\cite{Khvedelidze:2000cp,Koehn:2015hga}, whose Lorentzian counterpart $1+\kappa a^2\dot{\phi}^2/6$ is manifestly positive. Wherever $Q<0$ the reduced operator is unbounded from below and formally carries an infinite tower of negative modes, whose interpretation, and dependence on the choice of variables, has long been debated for Coleman--De Luccia bounces~\cite{Lavrelashvili:1985vn,Tanaka:1992zw,Lavrelashvili:1999sr,Gratton:2000fj,Dunne:2006bt,Lee:2014uza,Koehn:2015hga,Jinno:2020zzs}. Similar issues have shaped the debate on axion wormholes~\cite{Rubakov:1996cn,Hertog:2018kbz,Loges:2022nuw,Jonas:2023qle,Hertog:2024nys,Marolf:2025evo}, whose stability was found to hinge on which boundary data are held fixed and on how the constraints are solved: with fixed axion charge, the Giddings--Strominger wormhole is a perturbatively stable saddle~\cite{Loges:2022nuw}. For the closely related Einstein--$U(1)^3$ wormholes in AdS, built with the same Maurer--Cartan ansatz for the gauge fields, the only negative mode found is homogeneous, even under the $\mathbb{Z}_2$ reflection about the throat, and present only on the branch of small wormholes~\cite{Marolf:2021kjc}. Whether a full ``wineglass" saddle, with its scalar and gauge sectors, is a local minimum remains an open question.

\emph{The complex cosmological saddle.} The half-wineglass glued to the Lorentzian universe is a different object. It is a saddle of the wavefunction, its action is complex, and so is the quadratic action of its fluctuations along the contour. There is no minimum to speak of, and the counting of negative eigenvalues loses its meaning. Stability must instead mean that the fluctuation integral defining the wavefunction converges along the chosen contour, and that the resulting wavefunction of the perturbations on the final slice is normalizable, $\Re\,\mathcal{W}_n>0$ for every $n$. By~\eqref{eq:powerspectrum_and_KG}, this is the statement that the late-time spectrum is positive and that the selected modes carry positive Klein--Gordon norm, i.e.\ that there are no ghosts. It is a property of the saddle \emph{together with} its contour: the same Euclidean geometry yields Gaussian or inverse-Gaussian fluctuations depending on the orientation of the Wick rotation, as we found and as emphasized in the debate on the Lorentzian formulation of quantum cosmology~\cite{Feldbrugge:2017fcc,DiazDorronsoro:2017hti,Vilenkin:2018dch}. The allowability criterion of~\cite{Kontsevich:2021dmb,Witten:2021nzp} provides a complementary, geometric diagnostic. It is trivially satisfied on the real Euclidean segment and becomes non trivial for complex contours. For the probe field, the two notions of stability can be related exactly. We multiply the Euclidean mode equation~\eqref{eq:EOMPhieuc_mode} by $a^3\chi_n^\star$ and integrate over the half-saddle; the boundary term at the initial end vanishes by normalizability (or by regularity at the south pole). Using the gluing condition~\eqref{eq:gluing_condition} with $t=-i\tau$ and the conservation of the Wronskian $a^3\,\Im(\chi_n^\star\partial_t\chi_n)$ along the Lorentzian section, we find
\begin{equation}\label{eq:positivity_identity}
\begin{aligned}
    \Re \mathcal{W}_n(t)&=\frac{E_n}{|\chi_n(t)|^2}\,,\qquad
    \mathcal{P}(n;\infty)=\frac{1}{2E_n}\,, \qquad
    E_n:=\int_{-\infty}^{0}{\rm d}\tau \Big(a^3 |\partial_\tau\chi_n|^2+k_n^2 a |\chi_n|^2\Big)\geq0\,,
\end{aligned}
\end{equation}
with $\chi_n$ normalized by $\chi_n(t\to\infty)=1$. The late-time spectrum is thus the inverse of the Euclidean quadratic action of the mode on the half-saddle. Its positivity is inherited from that of the Euclidean kinetic operator and is transported unchanged through the Lorentzian evolution, while the opposite orientation $t=+i\tau$ merely flips its sign. For the no-boundary modes~\eqref{closedform} one finds $E_n=n(n^2-1)/H^2$, which reproduces~\eqref{eq:power_spectrum_BD}. The identity covers the homogeneous mode as well, where it reproduces~\eqref{eq:P1_main}, and it makes the origin of the de Sitter infrared problem transparent: on the hemisphere the regular homogeneous mode is the constant shift, for which $E_1=0$, and EAdS normalizability removes precisely this zero mode. Equivalently, since the Lorentzian evolution is unitary, the norm of the late-time state equals that of the state prepared on the rim, which is computed by the path integral on the doubled geometry~\cite{Cotler:2025gui}, here the complete Euclidean wineglass. Its $\mathbb{Z}_2$-odd and even sectors obey Dirichlet and Neumann conditions on the rim, respectively. Positivity of the even sector, which implies that of the odd one, is equivalent to the state on the rim being well defined and normalizable. For the probe field and the orientation $t=-i\tau$, the absence of negative modes on the full Euclidean wormhole and the normalizability of the cosmological state are thus one and the same statement.

\paragraph{A holographic perspective.}
The ``wineglass" proposal places the specification of the initial state at the conformal boundary of EAdS. In this language, the normalizable boundary condition used here corresponds to switching off all sources in a putative dual description, and the state of the cosmological fluctuations is the one prepared by the dual theory without sources. Turning on sources for the fluctuating fields would prepare excited, generically non-Gaussian, states of the cosmological perturbations, and it would be interesting to develop this dictionary.

\paragraph{Exact connection problem beyond WKB.}
On the analytic side, the mode equations on the ``wineglass" are Fuchsian equations with four or five regular singular points, and recent progress on the connection problem for such equations~\cite{Bonelli:2022ten,Lisovyy:2022flm,doi:10.1137/0511076} may allow exact results beyond the WKB approximation.

\medskip
To conclude, the Euclidean geometry fixes the quantum state of the fluctuations, and different geometries leave different fingerprints on the largest scales. The ``wineglass" proposal reproduces the successful predictions of inflation on small scales, modifies the longest wavelengths in a calculable way, and cures the infrared problem of the homogeneous mode by turning the choice of initial state into a well-posed boundary-value problem at a EAdS boundary. Extending these results to interacting, gauge-invariant perturbations is the next step towards confronting this picture of the birth of the universe with observations.

\section*{Acknowledgments}
P.B. would like to thank the Institute for Advanced Study for hospitality during the last stages of this work. This research was supported in part by the Research Foundation -- Flanders (FWO) through a Grant for a Long Stay Abroad (grant number V431626N).
P.B. acknowledges financial support from the European Research Council (grant BHHQG-101040024), funded by the European Union.
\\
 IDG thanks École Polytechnique, Institut Polytechnique de Paris, for its hospitality during the completion of part of this work, and IRN:QFS for financial support. The work of IDG was supported by the Estonian Research Council grants PSG1132, RVTT3,  RVTT7, and by the CoE program TK202 ``Fundamental Universe''. \\
This article is based upon work from COST Action CA23130, ``Bridging high and low energies in search of Quantum Gravity" (BridgeQG), supported by COST (European Cooperation in Science and Technology).\\
Views and opinions expressed are those of the authors only and do not necessarily reflect those of the European Union or the European Research Council. Neither the European Union nor the granting authority can be held responsible for them.\\
We acknowledge the use of Claude as a research aid to help identify errors and improve the presentation. 

\appendix


\section{Comparison with the results of~\texorpdfstring{\cite{Lavrelashvili:2026nib}}{Lavrelashvili-Lehners}}
\label{app:thorough_comparison}
We now compare our approach with that of~\cite{Lavrelashvili:2026nib}. In that work, the Euclidean saddles were constructed numerically with a radiation sector, supported by either magnetic or axionic fields, coupled to a scalar field with an oscillatory potential of the form
\begin{equation}
    V(\phi) = \frac{1-V_{\rm min}}{2}\cos\left(\frac{\phi}{6\sqrt{1-V_{\rm min}}}\right)+\frac{1+V_{\rm min}}{2}\,,
\end{equation}
where $V_{\rm min}\leq 0$, yielding Euclidean ``wineglass" wormhole geometries with an asymptotically EAdS region (or an asymptotically flat region in the limiting case) and a bounce at the centre.

The authors of~\cite{Lavrelashvili:2026nib} then consider an idealized setting in which, after analytic continuation, the scalar potential is held fixed at its value on the nucleation surface and the radiation contribution is adiabatically switched off. The resulting Lorentzian evolution is therefore \textit{exactly} de Sitter, starting from a three-sphere of radius $a_0$. This differs from our approach, in which the radiation contribution remains present throughout the Lorentzian evolution. In particular, the scale-factor ansatz~\eqref{eq:background_ans_simple_2} is not that of exact de Sitter space: it includes the effect of the radiation sector, whose energy density subsequently dilutes as $\tilde{\rho}^{L}_{\rm rad}/a^4$.

Because the Lorentzian evolution in~\cite{Lavrelashvili:2026nib} is exactly de Sitter, the power spectrum can be obtained from the Bogoliubov coefficients at the nucleation surface (see Eqs.~(40)--(43) of that reference). These coefficients can, in turn, be related approximately to the difference between the Riccati variables of the two proposals at that surface (see equation~(43) therein). The comparison is performed by requiring the nucleation surfaces to have the same three-sphere radius. In our model, however, retaining a nonvanishing radiation density during Lorentzian evolution introduces an important distinction. Indeed,
\begin{equation}
\begin{aligned}
        a^2_{\rm WG}(0) &= \frac{3}{4H^2_{\rm WG}}\,, \quad a^2_{\rm NB}(0) = \frac{1}{H^2_{\rm NB}}\,,\\
        \lim_{t \to \infty}\mathcal{R}_{\rm WG} &= 12H^2_{\rm WG}\,,\quad \lim_{t \to \infty}\mathcal{R}_{\rm NB} = 12H^2_{\rm NB}\,.
\end{aligned}
\end{equation}
Consequently, we cannot simultaneously require the two backgrounds to have the same radius at nucleation and to approach de Sitter space with the same Hubble constant at late times. In this work, we choose to match the asymptotic de Sitter Hubble constants rather than the radii at nucleation. The coordinate origin of time is not invariant under a constant shift $t\to t+c$, which leaves the form of the equations of motion unchanged. It is therefore natural to compare the spectra at the same physical radius $R$ of the spatial three-sphere, evaluating them at times $t_{\rm NB}$ and $t_{\rm WG}$ such that $a_{\rm WG}(t_{\rm WG})=R=a_{\rm NB}(t_{\rm NB})$.

\begin{figure}[htb]
    \centering
    \includegraphics[width=0.7\linewidth]{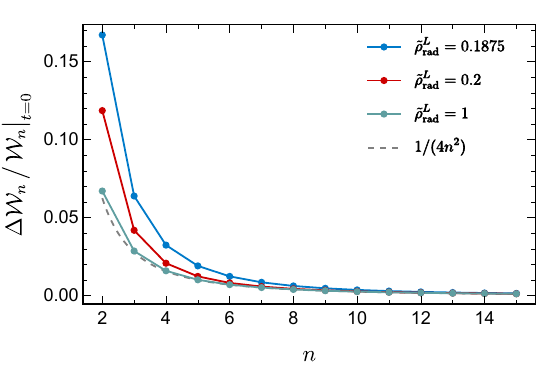}
    \caption{Relative difference between the Riccati variables at the onset of inflation, with the three-sphere radii matched at $a_0^2=3/(4H^2)$. The numerical parameter is $H_{\rm I}=0.2815$ and $\tilde{\rho}^{L}_{\rm rad}=3/(16H^2)$.}
    \label{fig:comparaisonnoboundary_w_Riccati_0H_II_1_app}
\end{figure}

We emphasize that this distinction arises because, unlike in~\cite{Lavrelashvili:2026nib}, the radiation sector remains active during the Lorentzian evolution in our framework. Nevertheless, to facilitate a direct comparison with the results of that reference, we also compute the relative difference between the Riccati variables at nucleation, imposing equal radii for the two three-spheres:
\begin{equation}
    \frac{\Delta \mathcal{W}_n}{\mathcal{W}_n}\Bigg|_{t=0} := \frac{\mathcal{W}^{\rm WG}_n(t)-\mathcal{W}^{BD}_n(t)}{\mathcal{W}^{\rm WG}_n(t)}\Bigg|_{t=0} = \frac{\mathcal{W}^{\rm WG}_n(0)-a_0^2\frac{n^2-1}{n}}{\mathcal{W}^{\rm WG}_n(0)}\,, \qquad a_0^2 = \frac{3}{4H^2}\,.
\end{equation}
The result is shown in Fig.~\ref{fig:comparaisonnoboundary_w_Riccati_0H_II_1_app} and can be compared with the right panel of Fig.~7 in~\cite{Lavrelashvili:2026nib}.

The large-$n$ behaviour of this relative difference can be understood using the results of Appendix~\ref{sub:higher_order_WKB}. We neglect the admixture of the subdominant WKB branch at the onset of inflation, recalling that the Euclidean region acts as a filter and that, at leading WKB order, this admixture is proportional to $e^{-2k_n\eta_{E}}$ for large comoving momentum. From~\eqref{eq:higher_order_WKB_lor}, we obtain
\begin{equation}
    \mathcal{W}^{\rm WG}_{n}(0) = a_0^2k_n+\frac{a_0^3a''(0)}{2k_n}+\mathcal{O}\left(\frac{1}{k_n^2}\right)\,.
\end{equation}
Hence,
\begin{equation}\label{eq:second_order_WKB}
     \frac{\Delta \mathcal{W}_n}{\mathcal{W}_n}\Bigg|_{t=0} = \frac{1}{4n^2}+\mathcal{O}\left(\frac{1}{n^4}\right)\,.
\end{equation}
It is useful to express the coefficient $1/4$ in terms of the Lorentzian radiation density and the nucleation radius. Writing $\frac{1}{4}=\frac{\tilde{\rho}^{L}_{\rm rad}}{
a_0^2}$,~\eqref{eq:second_order_WKB} becomes
\begin{equation}\label{eq:second_order_WKB_2}
     \frac{\Delta \mathcal{W}_n}{\mathcal{W}_n}\Bigg|_{t=0} = \frac{\tilde{\rho}^{L}_{\rm rad}}{a_0^2n^2}+\mathcal{O}\left(\frac{1}{n^4}\right)\,.
\end{equation}
This result accounts for the numerical fit in equation~(36) of~\cite{Lavrelashvili:2026nib}, upon identifying $Q_m^2=3\tilde{\rho}^{L}_{\rm rad}$ by comparing equation~(2) of that reference with~\eqref{eq:eoms_Eucl}. We note that the revised version of~\cite{Lavrelashvili:2026nib} also provides a similar analytical derivation based on the large-$n$ expansion of the Riccati variable (see Eqs.~(37)--(39) therein). A distinguishing feature of our model is that the ratio $\tilde{\rho}^{L}_{\rm rad}/(3a_0^2)$ is fixed, whereas it can vary in the model considered in~\cite{Lavrelashvili:2026nib}.

Finally, the late-time deviations from the Bunch--Davies power  spectrum reported in~\cite{Lavrelashvili:2026nib} exhibit an  oscillatory behaviour with an envelope decaying as $n^{-2}$ (see Figure 8 in~\cite{Lavrelashvili:2026nib}). Within the framework developed in the present work, this behaviour can be understood quantitatively as a consequence of the non-analyticity introduced at the Euclidean--Lorentzian junction when the contribution of the matter sector supporting the wormhole is neglected during the Lorentzian evolution. To illustrate this point, let us consider the Euclidean background given by~\eqref{eq:background_ans_simple}, but replace its Lorentzian continuation by an exact de Sitter geometry, neglecting the radiation contribution. Imposing $\mathcal{C}^1$ matching conditions at the junction, the Lorentzian scale factor reads
\begin{equation}
    a_{\rm L,no\,rad}(t) = \frac{1}{H_{\rm dS}}
    \cosh(H_{\rm dS}t)\,, \qquad
    H_{\rm dS} = \frac{1}{a_0}
    = \frac{1}{2\sqrt{|\tilde{\rho}^E_{\rm rad}|}}\,.
\end{equation}
For the complex geometry to be $\mathcal{C}^2$ across the junction, the second derivatives of the scale factor must satisfy
\begin{equation}
    a_{\rm WG}''(0) = -\ddot{a}_{\rm L,no\,rad}(0)\,.
\end{equation}
However, one finds
\begin{equation}
    a_{\rm WG}''(0) = -\frac{1}{2a_0}
    \neq -\ddot{a}_{\rm L,no\,rad}(0) = -\frac{1}{a_0}\,.
\end{equation}
In contrast to the radiation-supported background considered in the present work, which is $\mathcal{C}^3$ but not $\mathcal{C}^4$ across the Euclidean--Lorentzian junction, the geometry obtained in this approximation is thus $\mathcal{C}^1$ but not $\mathcal{C}^2$. Following the analysis of the junction-induced branch admixture 
in Appendix~\ref{sub:Branch-admixture}, we introduce
\begin{equation}
    \Delta_2 :=
    \left.\partial_t^2(a^2)\right|_{t=0}
    + \left.\partial_\tau^2(a^2)\right|_{\tau=0}
    = 4 H^2_{\rm dS} |\tilde{\rho}^E_{\rm rad}|\,.
\end{equation}
The discontinuity in the second derivative of the scale factor induces a finite jump in the effective potential of the mode equation, yielding an admixture of the opposite-frequency WKB branch of order $n^{-2}$. Repeating the calculation of Appendix~\ref{sub:Branch-admixture}, we obtain
\begin{equation}
    \frac{\mathcal{P}_{\rm WG,no\,rad}(n;\infty)}
    {\mathcal{P}_{\rm BD}(n;\infty)}
    =
    1+\frac{\Delta_2}{4n^2}
    \cos\left(2k_n\eta_L(0)\right)
    +\mathcal{O}(n^{-3})\,,
\end{equation}
where the reference Bunch--Davies spectrum is evaluated with the same de Sitter Hubble constant $H_{\rm dS}$. Since the Lorentzian geometry is exactly de Sitter, $\eta_L(0)=\pi/2$ and thus we predict that
\begin{equation}
    \frac{\mathcal{P}_{\rm WG,no\,rad}(n;\infty)}
    {\mathcal{P}_{\rm BD}(n;\infty)}
    =
    1+\frac{(-1)^n\Delta_2}{4n^2}
    +\mathcal{O}(n^{-3})\,.
\end{equation}
This analytical estimate accounts for both the alternating pattern of the deviations and the $n^{-2}$ decay of their envelope observed in Figure 8 of~\cite{Lavrelashvili:2026nib}. This explains why their envelope decays as $n^{-2}$, rather than as $n^{-4}$ as in the radiation-supported background considered in the present work. 

\section{Revisiting the infrared problem of a massless scalar in an asymptotically de Sitter universe}
\label{appendix:hom}

In this part, we analyse in detail the homogeneous sector $n=1$ for the two proposals. Most of the content in de Sitter space is widely covered and discussed in~\cite{Tolley:2001gg,Gazeau:1999mi, Allen:1985ux,Kirsten:1993ug,Folacci:1992xc,Allen:1987tz}. We will review these considerations in what follows in particular that there is an IR divergence for a massless scalar in pure de Sitter.

The construction of a Fock representation in curved spacetime may be regarded as a choice of complex structure~\cite{Wald:1995yp} on the real symplectic space of smooth solutions to the equations of motion, which we denote by $\mathscr S_{\mathbb R}$. Equivalently, after complexification, the space of complex solutions $\mathscr S$ may be organized, in a non-unique manner, as a split between positive and negative frequency modes $\mathscr{S} = \mathscr{V}^+\oplus \mathscr{V}^-$. The one-particle Hilbert space is then constructed as $\mathcal{H} = \left(\mathscr{V}^+, (\cdot,\cdot)_{\rm KG}\right)$ where $(\cdot,\cdot)_{\rm KG}$ is the usual sesquilinear Klein-Gordon form defined in~\eqref{eq:KG_def}, which is definite positive when restricted on $\mathcal{V}^+$. The bosonic Fock space $\mathcal{F}_{S} = \mathbb{C}\oplus \mathcal{H}\oplus (\mathcal{H}\otimes\mathcal{H})_{S}\oplus \ldots$ is easily generated by acting with creation operators on the vacuum.

\paragraph{The de Sitter case}
For a massive scalar field in de Sitter spacetime, this construction is straightforward. In the flat slicing, one may select the standard Hankel-function modes by imposing positive-frequency boundary conditions in the asymptotic past. This defines the Bunch--Davies state. Equivalently, one can characterize the same state by analytic continuation to the Euclidean sphere and regularity of the corresponding modes on the Euclidean section; hence the terminology \textit{Euclidean vacuum}. The Bunch--Davies/Euclidean state is de Sitter invariant and Hadamard and is the unique de Sitter-invariant Hadamard quasifree state among the usual family of de Sitter-invariant $\alpha$-vacua~\cite{Allen:1985ux,Bousso:2001mw,Miller:2025jbz}.

The situation is qualitatively different for the massless minimally coupled scalar field. Its action is invariant under the constant shift $\Phi \to \Phi +c$. According to Allen's theorem~\cite{Allen:1985ux}, there is no positive-definite Fock representation of the full scalar field for which the Fock vacuum is invariant under the complete de Sitter group. To see the origin of this obstruction in the global slicing, let us decompose the complexified solution space as
\begin{equation}\label{eq:decompositionsolutionspace}
\begin{aligned}
    \mathscr{S} = \mathscr{V}^+\oplus \mathscr{V}^- \oplus \tilde{\mathscr{V}_{1}} \oplus \mathscr{V}_{\rm 1}\,,\\
    \begin{cases}
        \mathscr{V}^+  &=\rm{Span}_{\mathbb{C}}\{\chi_n^{\star} Q_{n \ell m}\}_{n>1,\ell,m} \\
        \mathscr{V}^- &=\rm{Span}_{\mathbb{C}}\{\chi_n Q^\star_{n \ell m}\}_{n>1,\ell,m} \\
        \tilde{\mathscr{V}_1} &=\mathbb{C} \tilde{\chi}_1\\
        \mathscr{V}_{1} &=\mathbb{C}
    \end{cases}
\end{aligned}
\end{equation}
with $\chi_n$ defined below~\eqref{eq:expression_in_termsofphistar} and $\tilde{\chi}_{1}$ is a non-trivial solution of the zero-mode $(n=1)$ equation
\begin{equation}\label{eq:phitilde1}
    \tilde{\chi}_1 (t) = \frac{4}{\pi H^2}\int_{0}^{t} \frac{\mathrm{d}\tilde{t}}{a^3(\tilde{t})}= \frac{2}{\pi}\left(\arctan(\sinh(Ht))+\frac{\sinh(Ht)}{\cosh^2(Ht)}\right)\,.
\end{equation}
We remind the reader of the important relation~\eqref{eq:powerspectrum_and_KG}
\begin{equation}\label{eq:powerspectrumKG}
     \left(\chi^\star_n Q_{n \ell m},\chi_{n'}^{\star} Q_{n' \ell' m'}\right)_{\rm KG}=\frac{\delta_{n n'}\delta_{\ell \ell '}\delta_{m m'}}{\mathcal{P}(n;\infty)}\,,
\end{equation}
and in particular the relation between divergences in the power spectrum and zero norm states.
In constructing a coherent inner structure, there are essentially two difficulties. First, the homogeneous sector has a peculiar Klein--Gordon structure. The two natural real solutions defined above have zero-norm (but their Klein-Gordon product is non vanishing importantly). Second, under the action of the de Sitter group, the spaces behave as
\begin{equation}
    \begin{aligned}
        g\,\cdot\, &\mathscr{V}^+ \subset \mathscr{V}^+\oplus \mathscr{V}_1\,,\\
        g\,\cdot\, &\mathscr{V}^- \subset \mathscr{V}^-\oplus \mathscr{V}_1\,,\\
        g\,\cdot\, &\tilde{\mathscr{V}_1} \subset \mathscr{V}^+\oplus\mathscr{V}^-\oplus \tilde{\mathscr{V}_1} \oplus \mathscr{V}_1\,,\\
        g\,\cdot\, &\mathscr{V}_1 \subset \mathscr{V}_1\,.\\
    \end{aligned}
\end{equation}
In particular, note that $\mathscr{V}^+$ is not stable under the action of the de Sitter group. There are several possible ways of dealing with this obstruction. 

First, note that $\mathscr{K}=\mathscr{V}^+ \oplus \mathscr{V}_1 $ is stable under the action of the de Sitter group. Nevertheless, the Klein-Gordon product is degenerate because $(\mathscr{V}_1,\mathscr{K})_{KG}=0$ and the representation of the de Sitter group is not irreducible (while being indecomposable). One might consider modding out by $\mathscr{V}_1$ therefore constructing a de Sitter invariant irreducible Hilbert space $\mathscr{H} = \mathscr{K}/\mathscr{V}_1$: this quotient defines the physical one-particle Hilbert space in the Gupta–Bleuler construction~\cite{Gazeau:1999mi}.

A second possibility is to abandon full de Sitter invariance and require invariance only under a subgroup, for instance $O(4)$~\cite{Allen:1985ux,Allen:1987tz}. One must then supplement the $n>1$ modes by a positive-norm homogeneous mode in order to obtain a complete mode system. A convenient representative, corresponding to the ``true zero mode'' discussed by Allen, is, up to normalization and with the conventions used above,
\begin{equation}
\Phi_{\rm Allen} \propto
1-ic\widetilde\chi_1 \,,\quad c >0\,,
\end{equation}
where $c$ is a real dimensional constant. Together with its complex conjugate, this mode spans the missing two-dimensional homogeneous sector. It is orthogonal to the non-zero modes. One may therefore define
\begin{equation}
\mathscr H_{\rm Allen} =
\mathbb C\Phi_{\rm Allen}
\oplus
\mathscr V^+ .
\end{equation}
This one-particle Hilbert space is invariant under $O(4)$, though not under the full de Sitter group, and its associated Fock vacuum is $O(4)$ invariant. More generally, Allen and Folacci find a family of $O(4)$-invariant Hadamard Fock vacua associated with different admissible choices in the homogeneous sector~\cite{Allen:1987tz}
\footnote{Analogously, in flat slicing one may construct Fock vacua invariant under the Euclidean group $E(3)$~\cite{Allen:1985ux}. But such vacua are different than the ones constructed in closed slicing. This is in stark contrast with the massive case.}.

\paragraph{The ``wineglass" case} The decomposition of the solution space as in~\eqref{eq:decompositionsolutionspace} is not specific to the pure de Sitter case and can straightforwardly be extended (except for the explicit form of the equality in~\eqref{eq:phitilde1}) to the ``wineglass" case. In particular, it still holds that $(\mathscr{V}_1,\mathscr{V}^+)_{KG}=0$ and the relation between the Klein-Gordon product and the power spectrum~\eqref{eq:powerspectrumKG} remains valid. The only difference is that there is no notion of de Sitter invariance because the Lorentzian geometry is simply not de Sitter. The isometry group of the geometry is $O(4)$ and the best we can do is to find a $O(4)$ invariant Hilbert space.

\paragraph{The ``wineglass" and no-boundary proposals are different in the infrared} One may then ask what fundamentally distinguishes the ``wineglass" case from pure de Sitter spacetime. In the de Sitter case, requiring regularity of the Euclidean solutions at the south pole selects, for the non-zero modes, the usual positive-frequency sector $\mathscr V^+$, while the only regular homogeneous solution is the constant mode. The Euclidean-regular sector is therefore
\begin{equation}
\mathscr K=\mathscr V^+\oplus\mathscr V_1,
\end{equation}
and the restriction of the Klein--Gordon product to this space is degenerate, as discussed above. The same pathology is visible at the level of the two-point function: the power spectrum~\eqref{eq:power_spectrum_BD} diverges for the homogeneous mode. Hence, the Euclidean wavefunction has no Gaussian suppression along the homogeneous direction, leading to a non-normalizable zero-mode integral. If instead one follows the $O(4)$-invariant Allen-Folacci construction~\cite{Allen:1987tz}, one must abandon the requirement of south-pole regularity for the homogeneous mode and replace the constant solution by an appropriate positive-norm complex combination of the two independent zero-mode solutions.

In the wineglass case, the homogeneous mode ($n=1$, $k_1=0$) can be solved exactly. Since $a_{\rm WG}(\tau)$ diverges at the EAdS boundary, the normalizable solution is
\begin{equation}\label{eq:norm_euc}
    \chi_{1}(\tau) \propto   \int_{-\infty}^{\tau} \frac{\mathrm{d}\tau'}{a_{\rm WG}^3(\tau')}\,,
\end{equation}
and normalizability excludes the constant solution. Imposing the gluing condition at the junction point, we find that the normalizable solution with $\underset{t \to +\infty }{\lim}\chi_1(t) =1$ reads
\begin{equation}\label{eq:Lorentzian}
    \chi_{1}(t) = 1 -\frac{1}{I_L\mp iI_E}\int_t^{\infty}\frac{\mathrm{d}t'}{a_{\rm WG}^3(t')}\,,
    \qquad
    \Gamma_1=-\frac{8H^2}{3\gamma^3}\frac{1}{I_L\mp iI_E}\,,
\end{equation}
with
\begin{equation}
    I_L:=\int_0^\infty\frac{{\rm d}t}{a_{\rm WG}^3(t)}\,,\qquad
    I_E:=\int_{-\infty}^{0}\frac{{\rm d}\tau}{a_{\rm WG}^3(\tau)}=I_{\rm I}+I_{\rm II}\,,
\end{equation}
where $I_{\rm I}$ and $I_{\rm II}$ are the contributions of Regions~{\bf I} and~{\bf II}. Using~\eqref{eq:formulapowerspectrum}, the late-time power spectrum of the homogeneous mode is
\begin{equation}\label{eq:P1_general}
    \mathcal{P}(1;\infty)=\pm\frac{I_L^2+I_E^2}{2I_E}\,.
\end{equation}
In contrast to the no-boundary case, where $\mathcal{P}_{\rm NB}(1;\infty)$ diverges, the homogeneous mode has a finite variance, because normalizability at the EAdS boundary excludes the constant (zero) mode.

The integrals can be evaluated in closed form. In terms of the complete elliptic integrals
$K(m)$, $E(m)$ and $\Pi(n|m)$, and of the ratio $r:= H_{\rm II}/H$, for which
$c_{\rm II}+1=3r^2$ and $H_{\rm I}^2=H^2\,r^2(\sqrt{5}-2)/(3r^2-2)$, one finds
\begin{subequations}
\begin{align}
    I_L&=\frac{8H^2}{\sqrt{3}}\left[K\left(\tfrac{1}{3}\right)-E\left(\tfrac{1}{3}\right)\right]:= C_L H^2\,,\qquad C_L \simeq 1.40\,,
    \label{eq:ILanalytic}
\\
    I_{\rm II}&
    =H^2\frac{8r}{\sqrt{3}(3r^2-2)}E\left(\frac{2}{3r^2}\right)\,,
\\
    I_{\rm I}&=4H_{\rm I}^2A_{\rm I}^{3/2}\int_{-\infty}^{0}{\rm d}y\frac{\cosh^{3/2}y}{(A_{\rm I}\cosh y-1)^3}:= C_{\rm I}H_{\rm I}^2\,,
    \label{eq:IIanalytic}
\end{align}
\end{subequations}
with
\begin{equation}\label{eq:CIanalytic}
    C_{\rm I}=A_{\rm I}^{-3/2}\left[\left(11+5A_{\rm I}^{-1}\right)E(-1)-\left(23+14A_{\rm I}^{-1}\right)K(-1)
    +\left(19+15A_{\rm I}^{-1}\right)\Pi\!\left(A_{\rm I}^{-1}\middle|-1\right)\right] \simeq 21\,.
\end{equation}
Hence $I_E=C_E(r)\,H^2$, with
\begin{equation}\label{eq:CEanalytic}
    C_E(r)=C_{\rm I}\,\frac{r^2(\sqrt{5}-2)}{3r^2-2}+\frac{8r}{\sqrt{3}(3r^2-2)}\,E\!\left(\frac{2}{3r^2}\right)\,,
    \qquad r>\sqrt{2/3}\,,
\end{equation}
where the condition on $r$ follows from the existence of the wineglass solution. For the
Wick rotation $t=-i\tau$, the homogeneous late-time power spectrum therefore takes the
compact analytic form
\begin{equation}\label{eq:P1analytic}
    \mathcal{P}(1;\infty)=H^2\frac{C_L^2+C_E^2(r)}{2C_E(r)}\,.
\end{equation}
The corresponding one-particle space is
\begin{equation}
\mathscr H_{\rm WG} = \mathbb C\chi_1^\star
\oplus \mathscr V^+ \,.
\end{equation}
Crucially, the homogeneous mode now has non-vanishing Klein--Gordon norm,
\begin{equation}
(\chi_1^\star Q_{100},\chi_1^\star Q_{100})_{\rm KG} = \frac{1}{\mathcal{P}(1,\infty)}\,.
\end{equation}
For the Wick rotation $t=-i\tau$, one has $\mathcal{P}(1,\infty)>0$ and therefore the norm of $\chi_1^\star$ is positive. Since $\mathscr V^+$ is positive definite and orthogonal to the homogeneous sector, $\mathscr H_{\rm WG}$ defines a positive-definite one-particle space and is invariant under the $O(4)$ isometry group. The EAdS normalizability condition therefore plays a role analogous to that of the ``true zero mode'' in the Allen--Folacci construction, but here the relevant homogeneous mode is selected dynamically by the Euclidean boundary condition rather than introduced as an independent choice. The same conclusion is visible in the two-point function: for the orientation $t=-i\tau$, the late-time homogeneous variance $\mathcal P(1,\infty)$ is finite and positive.

The physical origin of this difference is that, although the bulk action remains invariant under constant shifts $\Phi\to\Phi+c$, the EAdS normalizability condition is not. A constant shift takes a normalizable configuration into a non-normalizable one and hence does not preserve the space of admissible field configurations. The asymptotic boundary condition therefore explicitly removes the constant-shift direction responsible for the de Sitter zero-mode obstruction.

\section{Spherical harmonics on the three sphere}\label{harmonics}
We adopt the same conventions as Halliwell and Hawking in~\cite{Halliwell:1984eu} labelling the zero-mode by $n=1$. Scalar harmonics on the unit three-sphere satisfy~\cite{Lindblom:2017maa}
\begin{equation}
    \Delta_{S^3}Q_{n\ell m}(\Omega)
    =
    -(n^2-1)Q_{n\ell m}(\Omega)\,, \qquad n \in \mathbb{N}^\star,\,\ell \in\{0,...,n-1\},\, |m| \leq\ell\,.
\end{equation}
A convenient orthonormal basis is
\begin{equation}
    Q_{n\ell m}(\xi,\theta,\varphi) =
    H_{n\ell}(\xi)Y_{\ell m}(\theta,\varphi), \qquad \xi,\theta\in[0,\pi),\,\varphi\in [0,2\pi)\,,
\end{equation}
where $H_{n\ell}(\xi)$ is real and can be expressed in terms of
Gegenbauer polynomials $C_p^\lambda(x)$ as follows
\begin{equation}
    H_{n \ell}(\xi)= \sqrt{\frac{2n(n-1-\ell)!}{\pi(n+\ell)!}}2^\ell \ell!\sin^\ell(\xi)C^{\ell+1}_{n-1-\ell}(\cos(\xi))\,.
\end{equation}
while $Y_{\ell m}$ are the usual complex orthonormal
spherical harmonics on $S^2$
\begin{equation}
    Y_{\ell m}(\theta,\varphi) = \sqrt{\frac{2\ell+1}{4\pi}\frac{(\ell-m)!}{(\ell+m)!}}P_\ell^m(\cos(\theta))e^{i m \varphi}\,.
\end{equation}
Here $P_\ell^m$ denotes the associate Legendre Polynomials. The following properties are useful
\begin{equation}
    \begin{aligned}
        \int_{S^3} \mathrm{d}\Omega \,Q_{n \ell m}(\Omega) Q^\star_{n' \ell' m'}(\Omega) &= \delta_{nn'}\delta_{\ell \ell'} \delta_{m m '}\,,
    \\
        Q^\star_{n \ell m}(\Omega) &= (-1)^m Q_{n \ell -m}(\Omega)\,.
    \end{aligned}
\end{equation}

\section[Analytic matching procedure in the large n limit]{Analytic matching procedure in the large $n$ limit}\label{sec:WKB}

\subsection{Universal leading WKB order results}\label{subsec:universal}
It is first useful to rewrite the mode equation. We introduce the Euclidean and Lorentzian conformal times
\begin{equation}
    \eta_E(\tau) = \int_{-\infty}^{\tau}\frac{{\rm d}\tilde{\tau}}{a(\tilde{\tau})}\,,\qquad \eta_L(t) = \int_{t}^{\infty}\frac{{\rm d}\tilde{t}}{a(\tilde{t})}\,,
\end{equation}
where $a$ denotes the scale factor of the half-wineglass geometry. Thus $\eta_E\to0$ at the EAdS boundary and $\eta_L\to0$ at future infinity. With $v_n = a \chi_n$, the mode equations become
\begin{equation}\label{eq:mode_v_n}
    \begin{aligned}
        \frac{{\rm d}^2v_n}{{\rm d}\eta_E^2}-\left[k_n^2+U_E\right]v_n&=0\,,\qquad  U_E(\eta_E) = \frac{1}{a}\frac{{\rm d}^2a}{{\rm d}\eta_E^2}\,,\\
        \frac{{\rm d}^2v_n}{{\rm d}\eta_L^2}+\left[k_n^2-U_L\right]v_n&=0\,,\qquad  U_L(\eta_L) = \frac{1}{a}\frac{{\rm d}^2a}{{\rm d}\eta_L^2}\,.
    \end{aligned}
\end{equation}
We divide the half-wineglass geometry into four overlapping regions (see Fig.~\ref{fig:waves_WKB_core}): the EAdS boundary region; the intermediate Euclidean region ending at $\tau=t=0$; the intermediate Lorentzian region starting at the junction; and the asymptotically de Sitter region.
We assume that the scale factors admit the asymptotic expansions
\begin{equation}\label{eq:assumptions}
    a(\tau) = \frac{\tilde{\gamma} e^{-H_{\rm I} \tau}}{2H_{\rm I}} + \mathcal{O}(e^{H_{\rm I} \tau})\,, \quad a(t) = \frac{\gamma e^{H t}}{2H} + \mathcal{O}(e^{-H t})\,,
\end{equation}
where $\tilde{\gamma}, \gamma$ are two constants. Thus, the Euclidean and Lorentzian Ricci scalars approach
\begin{equation}
 \mathcal R=-12H_{\rm I}^2+\mathcal{O}(e^{2H_{\rm I}\tau}),\qquad
 \mathcal R=12H^2+\mathcal{O}(e^{-2Ht}).
\end{equation}

\paragraph{Near the EAdS boundary, $\eta_E \to 0$.}\label{par:EAdSboundary}
In the limit $\eta_E\to0$, at fixed $k_n$,~\eqref{eq:assumptions} implies
\begin{equation}\label{eq:generic_behavior_EAdS}
    U_E(\eta_E) = \frac{2}{\eta_E^2} + \mathcal{O}\left(1\right)\,.
\end{equation}
For pure EAdS space, $U_E^{\rm EAdS}(\eta_E) = 2/\sinh^2(\eta_E)+1$. Since we are only interested in keeping the leading terms as $\eta_E \to 0$, we can approximate the solutions either by the modes solving the ``flat-space'' equation
\begin{equation}
    \frac{{\rm d}^2v_n}{{\rm d}\eta_E^2}-\left[k_n^2+\frac{2}{\eta_E^2}\right]v_n=0\,,
\end{equation}
which are $\hat{v}^{\rm EAdS, flat}_{n,\pm} = e^{\pm k_n\eta_E}\left(1\mp\frac{1}{k_n \eta_E}\right)$,
or by the modes solving the ``spherical'' EAdS reference equation
\begin{equation}
    \frac{{\rm d}^2v_n}{{\rm d}\eta_E^2}-\left[k_n^2+\frac{2}{\sinh^2(\eta_E)}+1\right]v_n=0\,,
\end{equation}
which are
\begin{equation}
    \hat{v}^{\rm EAdS}_{n, \pm} = e^{\pm n \eta_E} \left(1\mp\frac{\coth(\eta_E)}{n}\right)\,.
\end{equation}
We denote these solutions with hats: although they reproduce the functional form of the spherical EAdS solutions, $\eta_E$ itself has to be computed with the full wineglass scale factor and not with the pure EAdS one.

As we shall see below in the analogous Lorentzian situation, it is more convenient to use $\hat{v}^{\rm EAdS}_{n, \pm}$ when discussing corrections. The two sets of reference modes differ only by relative corrections of order $k_n^{-2}\,\mathcal{O}(k_n \eta_E)$. In the region $k_n \gg k_n \eta_E \gg 1$, which we will later identify with the overlap region, these corrections are suppressed and both sets reduce to
\begin{equation}\label{eq:overlap_asymptotics_EAds}
    \hat{v}^{\rm EAdS}_{n, \pm} \simeq e^{\pm k_n\eta_E}\left(1\mp\frac{1}{k_n \eta_E}\right)\,.
\end{equation}
The solution that is normalizable at the EAdS boundary ($\eta_E\to0$) is
\begin{equation}
    v^{\rm WG}_n(\eta_E) \propto \hat{v}^{\rm EAdS}_{n, +} + \hat{v}^{\rm EAdS}_{n, -}  = \frac{2}{3} k_n^2 \eta_E^2+\mathcal{O}\left(\eta_E^4\right) \,.
\end{equation}

\paragraph{Intermediate Euclidean region.}
We now look for an approximate solution in the central region, using the WKB approximation. It is standard to introduce $S_n = \frac{1}{v_n}\frac{{\rm d}v_n}{{\rm d}\eta_E}$ to organize the WKB expansion, where $k_n^{-1}$ plays the role of the expansion parameter. $S_n$ solves a Riccati equation without linear term,
\begin{equation}
    \frac{{\rm d}S_n}{{\rm d}\eta_E}+ S_n^2 - U_E = k_n^2\,.
\end{equation}
We then expand $S_n$ as a series, $S_n= \sum^{\infty}_{p=0}k_n^{1-p}S_n^{(p)}$. The order $k_n^2$ identifies the two WKB branches,
\begin{equation}
    \big(S_n^{(0)}\big)^2 = 1\quad \Rightarrow \quad S_n^{(0)} = \pm1\,.
\end{equation}
Solving the next orders, one obtains for example
\begin{equation}\label{eq:Riccati_EUcl}
    S_{n,\pm} = \pm k_n \pm \frac{U_E}{2 k_n}-\frac{1}{4k_n^2}\frac{{\rm d}U_E}{{\rm d}\eta_E} + \mathcal{O}\left(\frac{1}{k_n^{3}}\right)\,.
\end{equation}
Hence, up to order $k_n^{0}$, the two WKB estimates are simply
\begin{equation}
    v_{n,\pm}^{\rm WKB,E} = e^{\pm k_n \eta_E}\,.
\end{equation}
This ansatz is valid provided $k^2_n\gg |U_E|$. To understand this condition, it is useful to rewrite the potential in terms of the Ricci scalar. In a Euclidean FLRW universe,
\begin{equation}\label{eq:Ricci_scalar}
    \mathcal{R} = \frac{6\left(1-a'^2-a a''\right)}{a^2}\,,\qquad\text{so that}\qquad
    U_E = a'^2+aa'' = 1 -\frac{a^2\mathcal{R}}{6}\,.
\end{equation}
Therefore, the leading-order WKB expansion makes sense as long as $k^2_n \gg a^2 |\mathcal{R}|$. In the asymptotic region, the potential is $U_E \simeq 2/\eta^2_E$, and the WKB expansion holds as long as $(k_n \eta_E)^2 \gg1$. There is thus an overlap with the previous region, defined by the condition
\begin{equation}
    1 \ll k_n \eta_E \ll k_n\,.
\end{equation}
It follows from~\eqref{eq:overlap_asymptotics_EAds} that, in this region, the normalizable solution is proportional to $v_{n,+}^{\rm WKB,E}+v_{n,-}^{\rm WKB,E}$. Thus, the solution normalizable at the EAdS boundary which satisfies $\lim_{t \to +\infty}\chi_n(t) =1$ is
\begin{equation}
    v^{\rm WG}_n(\eta_E) = \mathcal{N}_n\cosh(k_n\eta_E)\,,
\end{equation}
where $\mathcal{N}_n$ is undetermined at this stage and is fixed below by the condition $\lim_{t \to +\infty}\chi_n(t) =1$. At the junction, where $a(0)=a_0$ and $a'(0)=0$, one obtains
\begin{equation}
    \chi_n(0) = \frac{ \mathcal{N}_n \cosh\big(k_n\eta_E(0)\big)}{a_0}\,, \qquad \frac{{\rm d}\chi_n}{{\rm d}\tau}(0) = \frac{\mathcal{N}_n k_n\sinh\big(k_n\eta_E(0)\big)}{a_0^2}\,.
\end{equation}

\paragraph{Intermediate Lorentzian region.}
We again use a WKB expansion. The variable $\tilde{S}_n = \frac{1}{v_n}\frac{{\rm d}v_n}{{\rm d}\eta_L}$ satisfies
\begin{equation}
    \frac{{\rm d}\tilde{S}_n}{{\rm d}\eta_L}+\tilde{S}_n^2 = U_L -k_n^2\,.
\end{equation}
We can then solve order by order in $k_n$ exactly as in the Euclidean region, and find
\begin{equation}
    \tilde{S}_{n,\pm} = \pm ik_n \mp \frac{iU_L}{2k_n} + \frac{1}{4k_n^2}\frac{{\rm d}U_L}{{\rm d}\eta_L}+ \mathcal{O}\left(\frac{1}{k_n^3}\right)\,.
\label{eq:higher_order_WKB_lor}
\end{equation}
Hence, up to order $k_n^{0}$, the two WKB estimates are simply
\begin{equation}
    v_{n,\pm}^{\rm WKB,L} = e^{\pm i k_n \eta_L}\,,
\end{equation}
and at the junction, where $\dot a(0)=0$,
\begin{equation}
    \chi^{\rm WKB,L}_{n,\pm}(0) = \frac{e^{\pm i k_n \eta_L(0)}}{a_0}\,, \qquad \frac{{\rm d}\chi^{\rm WKB,L}_{n,\pm}}{{\rm d} t}(0)= \mp\frac{ i k_n\, e^{\pm i k_n \eta_L(0)}}{a_0^{2}}\,.
\end{equation}
Writing
\begin{equation}
    v^{\rm WG}_n = A_{n , +}\,  v_{n,+}^{\rm WKB,L}+A_{n , -}\,  v_{n,-}^{\rm WKB,L}
\end{equation}
and imposing the gluing condition~\eqref{eq:gluing_condition} with $t= -i \tau$, one immediately obtains
\begin{equation}
    A_{n,\pm} = \frac{\mathcal{N}_n}{2}  e^{\mp k_n\eta_{\rm tot}}\,,\qquad \eta_{\rm tot} := \eta_E(0) + i \eta_L(0)\,,
\end{equation}
where $\eta_{\rm tot}$ is the total amount of conformal time accumulated along the complex contour. Here again, we can write the potential in terms of the Ricci scalar,
\begin{equation}
    U_L = \dot a^2+a\ddot a = \frac{a^2 \mathcal{R}}{6}-1\,,
\end{equation}
and the condition for the WKB expansion to hold is again $k_n^2 \gg a^2 \mathcal{R}$. Since $|A_{n,+}/A_{n,-}|=e^{-2k_n\eta_E(0)}$, the suppressed $(+)$ branch carries an exponentially small Euclidean-preparation correction. In this sense the Euclidean region filters the initial state, analogously to the usual $i\epsilon$ vacuum projection.

\paragraph{Asymptotically dS region.}
This parallels the analysis near the EAdS boundary, with $\eta_E$ replaced by $\eta_L$. In the asymptotic dS region, $\eta_L \to 0$, one obtains
\begin{equation}\label{eq:asymptotic_behavior_dS}
    U_L(\eta_L) = \frac{2}{\eta_L^2} + \mathcal{O}(1)\,.
\end{equation}
For pure de Sitter space, $U^{\rm dS}_L (\eta_L) = 2/\sin^2(\eta_L)-1$. Here again, we can use either the ``flat-space'' solutions of $\frac{{\rm d}^2v_n}{{\rm d}\eta_L^2}+\left[k_n^2-\frac{2}{\eta_L^2}\right]v_n=0$,
\begin{equation}
    \hat{v}^{\rm{dS,flat}}_{n,\pm}(\eta_L) = e^{\pm i k_n \eta_L}\left(1 \pm \frac{i}{k_n\eta_L}\right)\,,
\end{equation}
or the solutions in spherical slicing, which solve the mode equation with $U_L$ replaced by $U^{\rm dS}_L$,
\begin{equation}
    \hat{v}_{n,\pm}^{\rm dS}(\eta_L) = e^{\pm i n \eta_L}\left(1 \pm \frac{i \cot(\eta_L)}{n}\right) \,.
\end{equation}
In order to incorporate higher-order corrections later, it is convenient to use $\hat{v}_{n,\pm}^{\rm dS}$. The two sets differ by relative corrections of order $k_n^{-2}\,\mathcal{O}(k_n\eta_L)$, so that in the region $k_n \gg k_n \eta_L \gg 1$ both reduce to
\begin{equation}\label{eq:asymptotics}
    \hat{v}_{n,\pm}^{\rm dS} \simeq e^{\pm i k_n \eta_L}\left(1\pm \frac{i}{k_n \eta_L}\right)\,.
\end{equation}
The identification with the WKB estimates in the overlap region $1 \ll k_n\eta_L \ll k_n$ is then straightforward, and one finds
\begin{equation}\label{eq:general_form}
    \chi_n = A_{n,+}\,\hat{\chi}_{n,+}^{\rm dS}+A_{n,-}\,\hat{\chi}^{\rm dS}_{n,-}\,, \qquad \hat{\chi}^{\rm dS}_{n, \pm} = a^{-1}\hat{v}^{\rm dS}_{n,\pm}\,.
\end{equation}
Here again, we denote them with a hat because the dependence of $\hat{v}_{n,\pm}^{\rm dS}$ on $\eta_L$ exactly reproduces the de Sitter result, while $\eta_L$ has to be computed with the full wineglass scale factor. Using $\eta_L=\frac{2}{\gamma}\,e^{-Ht}\left[1+\mathcal{O}(e^{-2Ht})\right]$, the late-time expansion of the reference modes reads
\begin{equation}\label{eq:chihat_late}
    \frac{in}{H}\,\hat{\chi}^{\rm dS}_{n,\mp} = \pm\left[1+\frac{k_n^2\,\eta_L^2}{2}\mp i \frac{n k_n^2 \eta_L^3}{3}+\mathcal{O}\left(\eta_L^4\right)\right]\,.
\end{equation}
Rearranging the expansion of $\chi_n$ in the form suggested by~\eqref{eq:phistar}, one obtains
\begin{equation}\label{eq:GammaleadingWKB}
    \mathcal{N}_n = \frac{i n}{H \sinh(k_n\eta_{\rm tot})}\,, \qquad \Gamma_n = -i\frac{8 n k_n^2}{3\gamma^3}\coth(k_n\eta_{\rm tot})\,.
\end{equation}
Keeping only the leading WKB result and discarding the non-perturbative corrections, one finds

\begin{equation}
    \label{eq:Ap_recovering_BD_core}
    \lim_{n\to\infty}\frac{\mathcal{P}_{\rm WG}(n;\infty)}{\mathcal{P}_{\rm BD}(n;\infty)}=1\,.
\end{equation}

This result is universal in the sense that it only depends on the assumptions mentioned at the beginning~\eqref{eq:assumptions}. Namely, it does not depend on the matter content which supports the ``wineglass" background as long as its effects on the asymptotic geometry are such that~\eqref{eq:assumptions} holds.

There are two sources of corrections which depend on the matter content supporting the ``wineglass" solutions that can be incorporated. Higher order WKB corrections and corrections to the asymptotic estimates due to the late-time geometry which is different. The aim of the following subsections is to tackle such corrections in the case of a ``wineglass" supported by isotropic electromagnetic radiation energy. Before proceeding, note the useful relation using the general form~\eqref{eq:general_form}
\begin{equation}\label{eq:ratio_general}
    \frac{\mathcal{P}_{\rm WG}(n;\infty)}{\mathcal{P}_{\rm BD}(n;\infty)} = \frac{|1-\varrho_n|^2}{1-|\varrho_n|^2} = 1 - 2 \Re\varrho_n+ \mathcal{O}\big(|\varrho_n|^2\big)\,,\qquad \varrho_n:=\frac{A_{n,+}}{A_{n,-}}\,,
\end{equation}
where $A_{n,\pm}$ are the coefficients in~\eqref{eq:general_form} as $\eta_L\to0$.

\subsection{Higher order WKB corrections}\label{sub:higher_order_WKB}
At this stage, we only assume the assumptions highlighted in~\eqref{eq:assumptions}. Higher-order terms in the formal WKB expansion modify the individual branches without introducing branch mixing at any algebraic order in \(1/k_n\), provided the background is analytic and the corresponding WKB continuation is valid. This statement does not exclude exponentially small contributions beyond all orders, which may arise through Stokes phenomena. To illustrate that, we focus on the Euclidean region. Since $\hat{v}^{\rm EAdS}_{n , \pm}$ solves the mode equation with $U_E^{\rm EAdS}$, its logarithmic derivative matches the expansion~\eqref{eq:Riccati_EUcl} order by order, with $U_E$ replaced by $U_E^{\rm EAdS}$. The difference between the two Riccati variables is therefore
\begin{equation}
    S^{\rm WG}_{n,\pm } - S^{\rm EAdS}_{n,\pm } = \pm \frac{\delta U_E}{2k_n} - \frac{1}{4 k_n^2}\frac{{\rm d}\,\delta U_E}{{\rm d}\eta_E} + \mathcal{O}\left(\frac{1}{k_n^3}\right)\,,
\end{equation}
where, $\delta U_E := U_E - U^{\rm EAdS}_E = \mathcal{O}(\eta^2_E)= k_n^{-2}\mathcal{O}\left(k_n^2 \eta_E^2\right)$.
Thus, in the overlap region, such terms are suppressed. Matching all such coefficients would amount to solving the differential equation exactly. The point is that including all subleading terms never spoil the fact that the true ``wineglass normalizable" mode $v^{WG}_n$ still satisfies $v^{WG}_n \propto v^{\rm WKB, E}_{n,+} + v^{\rm WKB, E}_{n,-}$ in the overlap region: no additional mixing appears. In that sense, the WKB approximation predicts the connection matrices exactly at the perturbative level. The same happens in the Lorentzian region. 

Note that the formal WKB expansion diverges and Borel resummation techniques have to be employed (see~\cite{Iwaki:2025tmq} for a modern introduction). The order at which we can trust the naive formal expansions in the intermediate will depend on the values of $k_n\eta_E,k_n\eta_L$ along the complex contour (see~\cite{Winitzki_2005} for an illustration of such fact in the cosmological context).

A crucial observation is that, provided the scale factor is analytic in the complex $t$-plane, one can check order by order that, under $t=-i\tau$ 
\begin{equation}
    \quad S_{n , \pm} = i \tilde{S}_{n,\mp}\,. 
\end{equation}
The Euclidean branch growing towards the junction is thus mapped to the Lorentzian $(-)$ branch, and vice versa, without admixture.

\subsection{Corrections from the non-analytic junction.}\label{sub:Branch-admixture}
However, in the solution constructed in~\cite{Betzios:2026rbv} and described in Subsection~\ref{subsec:exact_wineglass_background}, the scale factor is $\mathcal{C}^3$ but not $\mathcal{C}^4$ along the contour: $a^2$ and its first three derivatives are continuous at $\tau=t=0$, whereas
\begin{equation}\label{eq:Delta4}
    \Delta_4 := \partial_t^4 (a^2)\big|_{t=0}-\partial_\tau^4 (a^2)\big|_{\tau=0} = 4\left(H^2-H_{\rm II}^2\right)\,.
\end{equation}
For $H_{\rm II}=H$, the Lorentzian scale factor is the exact analytic continuation of Region~{\bf II}. For $H_{\rm II}\neq H$, the non-analyticity induces a branch admixture at the junction. Precisely, using $U_L=\frac12\partial_t^2(a^2)$ and $U_E=\frac12\partial_\tau^2(a^2)$, the difference between the Lorentzian potential and the analytic continuation of the Euclidean potential, $V_c(t) := - U_E(\tau = i t)$, satisfies
\begin{equation}
\begin{aligned}
    \delta V(\eta) := U_{L} - V_c &= \frac{t^2}{4}\,\Delta_4 + \mathcal{O}\left(t^4\right)
    = \frac{a_0^2\,\Delta_4}{4}\,\eta^2 +\mathcal{O}\left(\eta^4\right)\,,
\end{aligned}
\end{equation}
where $\eta(t)=\int_0^{t}\frac{\rm{d}t'}{a(t')}$ measures the forward conformal time from the junction. Hence, the difference between the Lorentzian mode evolution and the analytic continuation of the original denoted $\delta v_{n, \pm}$, at first order of perturbations, satisfies
\begin{equation}
    \frac{{\rm d}^2\delta v_{n, \pm}}{{\rm d}\eta^2} + \left[k_n^2 - U^{\rm dS}_L\right]\delta v_{n, \pm} = \delta V(\eta) v^{\rm WKB,L}_{n, \pm}\,.
\end{equation}
We thus have the mode equation with an inhomogeneous term sourced by the discrepancy at $0$. We use variation of parameters and we look for a branch admixture of the type
\begin{equation}
    \delta v_{n,-} = B_{n,+}(\eta) \hat{v}^{\rm dS}_{n,+} + B_{n,-}(\eta) \hat{v}^{\rm dS}_{n,-}\,, \qquad \frac{\rm{d}B_{n,+}}{\rm{d}\eta}\hat{v}^{\rm dS}_{n,+}+\frac{\rm{d}B_{n,-}}{\rm{d}\eta}\hat{v}^{\rm dS}_{n,-}=0\,.
\end{equation}
In addition, the Wronskian of $v^{\rm dS}_{n,\pm}$ reads simply
\begin{equation}
    W_n := \frac{{\rm d} \hat{v}^{\rm dS}_{n,+}}{{\rm d}\eta_L} \hat{v}^{\rm dS}_{n,-}  -\frac{{\rm d} \hat{v}^{\rm dS}_{n,-}}{{\rm d}\eta_L}\hat{v}^{\rm dS}_{n,+} = \frac{2i k_n ^2}{n}\,.
\end{equation}
To leading order in the corrections for the power spectrum, we are only interested in the value $B_{n,+}(\eta)$ which solves
\begin{equation}
    \frac{{\rm d}B_{n,+}}{{\rm d}\eta} = -\frac{\hat{v}^{\rm dS}_{n,-} v^{\rm WKB,L}_{n,-}}{W_n}  \delta V(\eta)\,, \qquad B_{n,+}(0) =0\,.
\end{equation}
To evaluate it at leading order, we take the leading WKB ansatz, $\hat{v}^{\rm dS}_{n,-}\simeq v^{\rm WKB,L}_{n,-} =e^{-ik_n\eta_L} = e^{ik_n \eta }\,e^{-ik_n \eta_L(0)}$. The junction contribution is extracted by localizing $\delta V$ smoothly near $\eta=0$, integrating the resulting oscillatory integral, and retaining its endpoint asymptotics. Equivalently, use an Abel factor $e^{-\epsilon\eta}$ before taking $\epsilon \to 0$~\cite{MVBerry_1972} to find
\begin{equation}
    B_{n,+} \simeq \frac{a_0^2\,\Delta_4}{32\,k^4_n}\,e^{-2ik_n \eta_L(0)}\,.
\end{equation}
From the previous part, we saw that up to non-perturbative corrections, only the $(-)$ branch remains in the Lorentzian section. The junction-induced admixture modifies the late-time mode through the WKB matching relations derived above. Incorporating these corrections (and neglecting the non-perturbative corrections), the late-time mode function is modified to
\begin{equation}
    \chi_n \propto (1+ B_{n,-})\hat{\chi}^{\rm dS}_{n,-}+B_{n,+}\hat{\chi}^{\rm dS}_{n,+}\,.
\end{equation}
Consequently, the power spectrum receives corrections of the order $n^{-4}$ due to this effect,
\begin{equation}
    \frac{P_{\rm WG}^{\rm junction}(n;\infty)}{\mathcal{P}_{\rm BD}(n; \infty) } = 1 - 2\Re [B_{n,+}] + \mathcal{O}\left(\frac{1}{n^{5}}\right) = 1-\frac{a_0^2 \Delta_4}{16 n^4}\cos\left(2k_n \eta_L(0)\right) + \mathcal{O}\left(\frac{1}{n^{5}}\right)\,.
\end{equation}

\subsection{Corrections from the late-time de Sitter geometry}
\label{sub:late_time_corrections}
The actual Lorentzian branch differs from pure de Sitter space because of the radiation sector. We now calculate its contribution independently of the exponentially small Euclidean effect and the junction reflection. At first order, the junction corrections and radiation corrections can then be added as we shall see.
 Integrating the Friedmann equation in~\eqref{eq:eoms_Lor} near future infinity gives 
\begin{equation}
    \delta U_{\rm rad} := U^{\rm WG}_L - U^{\rm dS}_L = -\frac{2H^2 \tilde{\rho}^{L}_{\rm rad}}{5}\eta_L^2 + \mathcal{O}(\eta_L^4)\,.
\end{equation}
Starting from the branch $\hat{v}^{\rm dS}_{n,-}$, we apply the same method as before looking for a branch admixture of the form
\begin{equation}
    \delta v_{n,-} = \tilde{B}_{n,+}(\eta_L) \hat{v}^{\rm dS}_{n,+} + \tilde{B}_{n,-}(\eta_L) \hat{v}^{\rm dS}_{n,-}\,,\qquad  \frac{\rm{d}\tilde{B}_{n,+}}{\rm{d}\eta}\hat{v}^{\rm dS}_{n,+}+\frac{\rm{d}\tilde{B}_{n,-}}{\rm{d}\eta}\hat{v}^{\rm dS}_{n,-}=0\,.
\end{equation}
The equation for $\tilde{B}_{n,+}$ is now
\begin{equation}
    \frac{\rm{d}\tilde{B}_{n,+}}{\rm{d}\eta_L}  = \frac{(\hat{v}^{\rm dS}_{n,-})^2}{W_n}\,\delta U_{\rm rad} = -\frac{(\hat{v}^{\rm dS}_{n,-})^2}{W_n} \frac{2H^2 \tilde{\rho}^L_{\rm rad}}{5}\eta_L^2\,.
\end{equation}
The condition $\tilde {B}_{n,+}=0$ is imposed in the adiabatic matching region $k_n^{-1}\ll\eta_{L}\ll1$. The leading large-$k_n$ contribution can be extracted from the asymptotic region near future infinity. Introducing $x=k_n\eta_L$, the relevant endpoint contribution arises for $x=O(1)$. We therefore retain the terms proportional to $1/x$ in the de Sitter reference modes and evaluate the resulting oscillatory integral using an adiabatic regularization prescription. Precisely, using~\eqref{eq:asymptotics}, we have
\begin{equation}
    \frac{{\rm d}\tilde{B}_{n,+}}{{\rm d} x} = -\frac{2H^2 \tilde{\rho}^L_{\rm rad}}{5 W_n k_n^3}\,e^{-2ix}(x-i)^2\,.
\end{equation}
Hence,
\begin{equation}
    \tilde{B}_{n,+} \simeq \lim_{\epsilon\to 0} \int_{0}^{+\infty} \frac{2H^2 \tilde{\rho}^L_{\rm rad}}{5 W_n k_n^3}\,e^{-2ix}(x-i)^2  e^{-\epsilon x} {\rm d}x
    =  \frac{H^2 \tilde{\rho}^L_{\rm rad}}{4k_n^4}\,.
    \label{eq:Bn+}
\end{equation}
Consequently, the power spectrum receives corrections of the order $n^{-4}$ due to this effect\footnote{Corrections of this type in the Euclidean anti-de Sitter geometry can also be incorporated. However, they will not affect the power spectrum perturbatively because such corrections will always be dressed by exponentially suppressed factors.},
\begin{equation}
\frac{P_{\rm WG}^{\rm radiation}(n;\infty)}{\mathcal{P}_{\rm BD}(n; \infty) } = 1 - 2\Re [\tilde{B}_{n,+}] + \mathcal{O}\left(\frac{1}{n^{6}}\right) = 1-\frac{H^2 \tilde{\rho}^L_{\rm rad}}{2 n^4} + \mathcal{O}\left(\frac{1}{n^{6}}\right)\,.
\end{equation}

\paragraph{Combining the contributions.}\label{par:final_contributions_error}
The junction reflection and late-time radiation effects contribute additively at first order in the small branch admixtures. Keeping the leading phase explicitly,
\begin{equation}\label{eq:combined}
\begin{aligned}
 \frac{\mathcal{P}_{\rm WG}(n;\infty)}{\mathcal{P}_{\rm BD}(n;\infty)}
 =1-\frac{1}{n^4}\left[\frac{H^2\tilde{\rho}_{\rm rad}^{L}}{2}
 +\frac{a_0^2\Delta_4}{16}\cos\bigl(2k_n\eta_L(0)\bigr)\right]
 +O(n^{-5})+O(e^{-2k_n\eta_E(0)})\,,
 \end{aligned}
\end{equation}
with $\Delta_4$ given in~\eqref{eq:Delta4}. The non-oscillatory term is the radiation contribution; the oscillatory term is generated by the non-analytic junction. For the analytic background of Subsection~\ref{subsec:exact_wineglass_background}, $H^2\tilde{\rho}^L_{\rm rad}=3/16$ and $a_0^2=3/(4H^2)$, so that
\begin{equation}\label{eq:combined_explicit}
 \frac{\mathcal{P}_{\rm WG}(n;\infty)}{\mathcal{P}_{\rm BD}(n;\infty)}
 =1-\frac{3}{32 n^4}\left[1+2\left(1-\frac{H_{\rm II}^2}{H^2}\right)\cos\left(2k_n\eta_L(0)\right)\right]+\mathcal{O}\left(n^{-5}\right)\,,
\end{equation}
with $\eta_L(0)=\frac{2}{\sqrt{3}} K \left(\tfrac13\right)\simeq 2.0022$, where $K(m)$ is the complete elliptic integral of the first kind.

Finally, to evaluate the relative error captured by $\mathcal{O}(n^{-5})$, we write the computed corrections at order $n^{-4}$ of the form $A_{\rm junc} + A_{\rm rad}$ and evaluate the relative error to be 
\begin{equation}\label{eq:relative_error}
    \delta \mathcal{P}_{\text{error}} (n) = \frac{|A_{\rm junc}| + |A_{\rm rad}|}{n^5} \approx \frac{0.14578125}{n^5}\,.
\end{equation}

\section{Numerical procedure}
\label{app:numerics}
In order to obtain the power spectrum, the formula~\eqref{eq:power_spectrum_1} shows that it suffices to extract the late time behaviour of the Riccati variable $\mathcal{W}_n$ solving~\eqref{eq:Riccati_W} in order to obtain the power spectrum. The steps are the following
\begin{itemize}
    \item Step \textbf{1}: Impose the boundary condition at the Euclidean endpoint of the contour.
    \item Step \textbf{2}: Obtain the value of the Riccati variable at the gluing point $t=\tau=0$ by numerically integrating the equation of motion in euclidean time $\tau = i t$ up to $\tau=0$.
    \item Step \textbf{3}: Use this value at initial condition to run the equation of motion in Lorentzian time.
    \item Step \textbf{4}: Extract the late-time behavior $t \gg \frac{1}{H} $ to obtain the power spectrum.
\end{itemize}
The numerical procedure described above is implemented in Python. The source code, together with documentation and instructions for reproducing the numerical results is publicly available at
\url{https://github.com/PaulGh44/Cosmological-correlators}. The code can also be adapted to other pre-inflationary models by specifying the corresponding background scale factor.

\section{Minisuperspace Wheeler-DeWitt wavefunction in Einstein-scalar theory}\label{app:WDW}
Consider a Einstein gravity with a minimally coupled scalar field
\begin{equation}
    \mathcal{S}_L = \int \mathrm{d}^4 x \sqrt{-g} \left(\frac{\mathcal{R}}{2\kappa}-\frac{1}{2}\left(\partial_\mu\phi\right)^2 -V(\phi)\right)\,.
\end{equation}
We consider truncating the quantum gravity theory to minisuperspace metrics
\begin{equation}
    \mathrm{d}s^2 = -N^2(t)\mathrm{d}t^2 + a^2(t)\mathrm{d}\Omega_3^2\,,\quad \phi =\phi(t)\,,
\end{equation}
where $N$ denotes the lapse function incorporating the possibility of time-reparametrization. After computing the Ricci scalar curvature and performing basic algebra the Lorentzian action is found to be
\begin{equation}
    \mathcal{S}_L = 2\pi^2 \int \mathrm{d}t \left\{\frac{3}{\kappa}\left[aN -\frac{a \dot{a}^2}{N} \right]+\frac{a^3 \dot{\phi}^2}{2N}-Na^3 V(\phi)\right\}\,.
\end{equation}
The conformal mode problem is visible in that the kinetic term of the scale factor comes with the opposite sign to that of the scalar field kinetic term. To simplify the notation, we introduce $\tilde{\phi}=\sqrt{\kappa/3} \phi,\,\tilde{V}(\tilde{\phi}) = \kappa V(\phi)/3$ so that
\begin{equation}
    \mathcal{S}_L = \frac{6\pi^2}{\kappa}\int \mathrm{d}t \left[aN -\frac{a \dot{a}^2}{N} +\frac{a^3 \dot{\tilde{\phi}}^2}{2N}-Na^3 \tilde{V}(\tilde{\phi})\right]\,.
\end{equation}
We now define the symplectic structure and derive the corresponding Hamiltonian. The ``position" variables are taken to be $(a,\tilde{\phi})$ and the corresponding conjugate momenta are found to be
\begin{equation}
    \pi_a :=\frac{\delta \mathcal{S}_L}{\delta \dot{a}}= -\frac{6\pi^2}{\kappa}\frac{2\dot{a}a}{N}\,, \quad \pi_{\tilde{\phi}}:=\frac{\delta \mathcal{S}_L}{\delta \dot{\tilde{\phi}}} = \frac{6\pi^2}{\kappa}\frac{a^3\dot{\tilde{\phi}}}{N}\,.
\end{equation}
Performing the Legendre transform of the Lagrangian associated to $\mathcal{S}_L$, the Hamiltonian is found to be
\begin{equation}
    \mathcal{H} = N\frac{\kappa}{6\pi^2}\left[-\frac{\pi_a^2}{4a}+\frac{\pi_{\tilde{\phi}}^2}{2a^3} - \left(\frac{6\pi^2}{\kappa}\right)^2 \left(a-a^3\tilde{V}(\tilde{\phi})\right)\right]\,.
\end{equation}
The lapse function appears as a Lagrange multiplier thus encapsulating the gauge invariance. Canonical quantization proceeds by turning the ``position" variables and conjugate momenta to operators on the Hilbert space and the Poisson brackets are turned into commutators with a factor of $i$. In ``position" space, the action of the conjugate momenta becomes simply $-i\frac{\partial}{\partial q}$ for each position variable $q$. The Wheeler-DeWitt constraint is the statement that physical states $\Psi(\tilde{\phi},a)$ should be annihilated by the Hamiltonian, generator of time-reparametrization. At this stage an operator-ordering ambiguity arises, since the scale factor $a$ does not commute with its conjugate momentum. In the case where the minisuperspace is one dimensional (in absence of $\phi$), this operator-ordering ambiguity is in one to one correspondence with the path-integral choice of measure and so on the inner product structure for which the Hamiltonian is Hermitian. For further discussions and resolutions of this subtle point, see~\cite{Kaimakkamis:2024lkb,Franken:2025unn}. In what follows, we will simply discard these subtleties since we are interesting in the semi-classical WKB-wavefunction and the semi-classical WKB wavefunction is insensitive to normal ordering ambiguities~\cite{Vilenkin:1987kf}. A simple example is the case where $\pi_a$ directly acts on the wavefunction
\begin{equation}\label{eq:WdWfinal}
    \left[\frac{\partial^2}{\partial a^2}-\frac{2}{a^2}\frac{\partial^2}{\partial \tilde{\phi}^2}-\left(\frac{12\pi^2}{\kappa}a\right)^2 \left(1-a^2\tilde{V}(\tilde{\phi})\right)\right]\Psi(\tilde{\phi},a)=0\,.
\end{equation}
We may further assume that the potential is slowly varying $\tilde{V}(\tilde{\phi}) \approx H^2$. We thus neglect derivatives with respect to $\tilde{\phi}$ at first obtaining a one-dimensional minisuperspace Wheeler-DeWitt equation
\begin{equation}
    \left[\frac{\partial^2}{\partial a^2}-\left(\frac{12\pi^2}{\kappa}a\right)^2 \left(1-a^2 H^2\right)\right]\Psi(a)=0\,.
\end{equation}
The effective potential of the equation is $U(a) = \left(\frac{12\pi^2}{\kappa}a\right)^2 \left(1-a^2H^2\right)$. There are two regions. If $aH>1$, the potential is negative and this corresponds to the classically allowed region. The two WKB estimates are therefore
\begin{equation}
    \Psi^{(1)}_{\pm}(a) = \exp\left[\pm i\int_{H^{-1}}^a \mathrm{d} \tilde{a}\sqrt{-U(\tilde{a})}\right] = \exp\left[\pm i\frac{4\pi^2}{\kappa H^2}\left((aH)^2-1\right)^{3/2}\right]\,.
\end{equation}
In the classically forbidden region $aH<1$, the two WKB estimates are 
\begin{equation}
    \Psi^{(2)}_{\pm}(a) = \exp\left[\pm\int_{a}^{H^{-1}} \mathrm{d}\tilde{a}\sqrt{U(\tilde{a})}~ \mp i\frac{\pi}{4}\right] = \exp\left[\pm\frac{4\pi^2}{\kappa H^2}(1-a^2H^2)^{3/2}~ \mp i\frac{\pi}{4}\right]\,.
\end{equation}
Now, we discuss the different proposals for the choice of the WKB wavefunction. The Hartle-Hawking proposal selects the growing branch in the classically forbidden region ($aH<1$)
\begin{equation}
    \Psi_{HH}(a) \propto \Psi_-^{(2)}(a)=\exp\left[-\frac{4\pi^2}{\kappa H^2}(1-a^2H^2)^{3/2}+i\frac{\pi}{4}\right]\,.
\end{equation}
The WKB connection formulae then give in the classically allowed region
\begin{equation}
     \Psi_{HH}(a)\propto\cos\left[\frac{4\pi^2}{\kappa H^2}\left((aH)^2-1\right)^{3/2}-\frac{\pi}{4}\right]\,.
\end{equation}
The tunneling proposal consists in selecting only outgoing modes in the classically allowed region
\begin{equation}
    \Psi_{T}(a)  \propto \exp\left[-\frac{4\pi^2}{\kappa H^2}i\left((aH)^2-1\right)^{3/2}\right]\,.
\end{equation}
In the classically forbidden region, the tunneling wavefunction is then found to be 
\begin{equation}
    \Psi_{T}(a)  \propto \Psi_+^{(2)}(a)-\frac{1}{2}\Psi_-^{(2)}(a)\,.
\end{equation}
Below the Planck scale, the second term is negligible and the tunneling wavefunction is dominated by $\Psi_+^{(2)}(a)$ in the level of approximation we are working with.

The overall normalization may be discussed by re-establishing the dependence on $\tilde{\phi}$~\cite{Halliwell:1989myn}. We first illustrate such procedure for the Hartle-Hawking wavefunction. Observe that neglecting such a dependence is only valid for non-vanishing $a$ as the coefficient in front of the $\tilde{\phi}$ second-derivative explodes. We write the wavefunction (in the classically forbidden region) as
\begin{equation}
    \Psi_{\rm HH}(a,\tilde{\phi}) = A(\tilde{\phi})\exp\left[-\frac{4\pi^2}{\kappa \tilde{V}(\tilde{\phi})}\left(1-a^2 \tilde{V}(\tilde{\phi})\right)^{3/2}\right]\,.
\end{equation}
Taking the derivative with respect to $\tilde{\phi}$ and then taking the $a\to 0$ limit, we obtain that the condition $\partial_{\tilde{\phi}}\Psi_{HH}(0,\tilde{\phi})=0$ imposes\footnote{The neglected terms in the second derivative will be of order $\mathcal{O}(a^2)$ so that the limit $a \to 0$ is actually $0$ for the potential problematic term in~\eqref{eq:WdWfinal}.}
\begin{equation}
    \frac{\mathrm{d}A}{\mathrm{d}\tilde{\phi}}+A(\tilde{\phi})\frac{4\pi^2}{\kappa\tilde{V}^2(\tilde{\phi})}\frac{\mathrm{d}\tilde{V}}{\mathrm{d}\tilde{\phi}} =0 \Rightarrow A(\tilde{\phi}) \propto \exp\left[\frac{4\pi^2}{\kappa \tilde{V}(\tilde{\phi})}\right] \,.
\end{equation}
Hence, the Hartle-Hawking WKB wavefunction in the classically allowed region reads
\begin{equation}
    \Psi_{\rm HH}(a,\tilde{\phi}) \propto \exp\left[\frac{4\pi^2}{\kappa \tilde{V}}\right]\cos\left[\frac{4\pi^2}{\kappa \tilde{V}}(a^2 \tilde{V}-1)^{3/2}-\frac{\pi}{4}\right]\,.
\end{equation}
Similarly, for the tunneling wavefunction, applying the same procedure, one easily finds
\begin{equation}
    \Psi_{T}(a,\tilde{\phi})  \propto \exp\left[-\frac{4\pi^2}{\kappa \tilde{V}}\left(1+i\left(a^2\tilde{V}-1\right)^{3/2}\right)\right]\,.
\end{equation}

\bibliographystyle{JHEP}
\bibliography{biblio}

\end{document}